%% file: main.tex
\documentclass[aps,prx,reprint,superscriptaddress,longbibliography,nofootinbib]{revtex4-2}
\usepackage{amsmath,amssymb,amsthm,bm,graphicx,booktabs}
\usepackage{color}
\usepackage[hidelinks]{hyperref}
\newtheoremstyle{mainresult}{7pt plus 2pt minus 2pt}{6pt plus 2pt minus 2pt}%
  {\itshape}{}{\bfseries}{}{\newline}%
  {\thmname{#1}\thmnumber{ #2}\thmnote{.\enspace\normalfont #3}}
\theoremstyle{mainresult}
\newtheorem{theorem}{Theorem}
\newtheorem{corollary}{Corollary}
\theoremstyle{plain}
\newtheorem{lemma}{Lemma}
\newtheorem{proposition}{Proposition}

\newcommand{\Tr}{\operatorname{Tr}}
\newcommand{\Var}{\operatorname{Var}}
\newcommand{\E}{\mathbb E}

\newcommand{\ip}[2]{\langle #1,#2\rangle}
\newcounter{algorithm}
\newtheorem{auxthm}{Theorem}

\newcommand{\proofroute}[2]{\noindent #1\par
\noindent\textit{Key step.}\enspace #2\par\smallskip}
\begin{document}
\input{sections/00_title_abstract}
\maketitle
\linespread{0.988}\selectfont
\input{sections/01_introduction}
\input{sections/02_problem}
\input{sections/04_algorithm}
% Use a compact gap below the full-width results figures and tables.
\newlength{\savedfloatgap}
\setlength{\savedfloatgap}{\dbltextfloatsep}
\setlength{\dbltextfloatsep}{12pt plus 2pt minus 3pt}
\input{sections/05_guarantees}
\input{sections/05_spectrum}
\input{sections/05_limits}
\input{sections/06_numerics}
\input{sections/07_discussion}
\input{sections/09_acknowledgments}
\onecolumngrid
\clearpage
\setlength{\dbltextfloatsep}{\savedfloatgap}
\linespread{1}\selectfont
\input{appendix_guide}
\clearpage
\twocolumngrid
\appendix
\input{appendix_scores}
\input{appendix_mechanism}
\input{appendix_methods}
\input{appendix_upper}
\input{appendix_lower}
\input{appendix_coherence}
\bibliography{references}
\end{document}

%% file: sections/00_title_abstract.tex
\title{Adaptive Quantum Prediction from Precollected Classical Shadows}
\author{Yu Wang}
\affiliation{Hetao Institute of Mathematics and Interdisciplinary Sciences, Shenzhen, Guangdong 518017, China}
\author{Keren Li}
\email{likr@szu.edu.cn}
\affiliation{College of Physics and Optoelectronic Engineering, Shenzhen University, Shenzhen 518060, China}
\affiliation{Quantum Science Center of Guangdong-Hong Kong-Macao Greater Bay Area (Guangdong), Shenzhen 518045, China}
\date{20 December 2026}
\hypersetup{pdfauthor={Yu Wang and Keren Li},pdftitle={Adaptive Quantum Prediction from Precollected Classical Shadows}}

\begin{abstract}
New questions may arise long after a quantum experiment ends, when
only the measurement records remain. How many expectation values
can we reliably estimate if earlier answers guide the choice of
each new observable? For example, choosing the
direction of strongest apparent coherence can lead us to overestimate
its strength if we reuse the same records.
We measure copies of an unknown $n$-qubit state
independently in uniformly random global Clifford bases before the
first question. For $M$ adaptively chosen Hermitian observables of
Frobenius norm at most one, $\widetilde O(\epsilon^{-3}\log(2M))$
copies suffice to estimate all $M$ expectation values to accuracy
$\epsilon$ with probability at least $2/3$. This improves the previous
dimension-independent adaptive upper bound from quartic to cubic
in $1/\epsilon$, up to logarithms.
We check predictions without releasing empirical means. When a
correction is needed, the check determines its sign and the observable
supplies its direction. For estimating the population of a rank-$r$ subspace,
a nonlinear predictor reduces the $r^{3/2}$ cost of direct normalization
to a nearly linear dependence on $r$. Although selection can invalidate
a particular estimator, it leaves the class of observables accessible
at cubic cost unchanged. For these Clifford records, a family of
Hermitian contractions admits a uniform, dimension-independent cubic
bound for each fixed query if and only if it admits one jointly
for $M$ adaptive queries with an extra factor $\log(2M)$.
Both bounds hold precisely when the $k$th largest singular value of
the traceless part of each observable is $\widetilde O(k^{-1/3})$
uniformly over the family.
\end{abstract}

%% file: sections/01_introduction.tex
\section{Introduction}

The value of an experiment often extends beyond the questions that
motivated it. Astronomers make new discoveries by revisiting old
observations~\cite{lorimer2007burst,oryan2025archive}. Randomized
measurement records collected to study R\'enyi entropies in a
trapped-ion experiment were later used to detect mixed-state
entanglement~\cite{brydges2019randomized,elben2020mixed}. In a quantum
experiment, however, the measured systems may be gone by the time a
new question arises, leaving only the records. How should we measure
today to keep as much freedom as possible for tomorrow's questions?

Quantum state tomography gives the most direct answer. Reconstruct
the state and choose the observable
afterwards~\cite{haffner2005scalable,haah2017tomography,odonnell2016tomography}.
But this freedom has a cost that no choice of postprocessing can avoid.
Answering \emph{every} observable in the Frobenius unit ball
simultaneously at fixed small error requires a number of copies
that grows at least linearly with the Hilbert-space dimension $d$,
even with nonlinear estimators and collective measurements (Appendix~\ref{app:uniform-public}). Classical shadows
can avoid this cost by covering a list of observables~\cite{huang2020,elben2023toolbox},
as in recent experiments~\cite{struchalin2021experimental,zhang2021experimental,fischer2026qse}.
For uniformly bounded shadow norms, the copy count at fixed accuracy
and confidence grows only logarithmically with the length of the
list~\cite{huang2020}. We can choose the list after the experiment,
provided we choose it independently of the records.

In practice, we often decide what to ask next after seeing an answer.
Suppose we estimate many coherence components, pick the direction
in which the coherence appears strongest, and ask how strong it really
is. A theory could have proposed exactly the same observable
independently. But the fluctuations that drew our
attention to this direction can enter the estimate a second
time~\cite{dwork2015holdout,russo2020overfit,huang2026}. The follow-up
can be far off even though every earlier answer was accurate
(Sec.~\ref{sec:numerics}). Even in a state with no coherence,
ten errors of magnitude $0.04$ can add up to an apparent
coherence of $0.04\sqrt{10}>0.1$ along a unit direction
(Sec.~\ref{sec:archive-access}). We could protect a finite list of
possible follow-ups, but then we pay for the entire list.
\emph{Can we answer the $M$ questions we actually ask from the same
records, without measuring fresh copies as we go?}

Adaptive data analysis offers a way forward. Limiting the influence
of any one observation on the answers we release helps prevent later
questions from overfitting the fluctuations in the
data~\cite{dwork2015holdout,dwork2015stoc,bassily2021stability,feldman2017,feldman2018}.
Huang et al.~\cite{huang2026} brought this idea to classical shadows.
For Hermitian observables of Frobenius norm at most one, they showed
that the copy count can be independent of dimension and logarithmic
in $M$. Their predictor projects eigenvectors onto a learned subspace
that expands after each mistake. Their general bound for the uniform
POVM scales as $\epsilon^{-4}$ at accuracy $\epsilon$. Related mistake-driven
updates appear in online learning of quantum states~\cite{aaronson2018online,yang2020online} and in Huh's analysis
of dense distributions~\cite{huh2026}.

Consider what we learn when a prediction fails. In the coherence
search, the analyst has already told us which direction to probe.
We check a proposed answer against the records without releasing
the empirical mean. If a correction is needed, the check supplies
its sign and the question supplies its direction. Each verified correction brings the predictor
closer to the state, so fewer than $4/\epsilon^2$ corrections suffice
however many questions we ask. A shared noisy
threshold~\cite{dwork2014,dwork2015holdout} keeps the checks stable
under reuse~\cite{feldman2017}. This gives a cubic bound for both
global Clifford measurements and the uniform POVM
(Theorem~\ref{thm:clifford} and Sec.~\ref{sec:learning-comparison}).

\emph{What makes one observable more costly to predict than another?}
A ground-state fidelity and a ground-space population are
both probabilities. Yet normalizing a rank-$r$ projector to fit
the Frobenius unit ball raises the leading copy bound by
$r^{3/2}$. Rank affects both the score variance and the length
of a correction. A nonlinear predictor changes the geometry of
the corrections while keeping the same verifier. The cost is
then nearly linear in $r$ for ground spaces and code spaces~\cite{chen2025subspace}
(Theorem~\ref{thm:rank}).

\begin{figure}[t]
\centering
\includegraphics[width=\columnwidth]{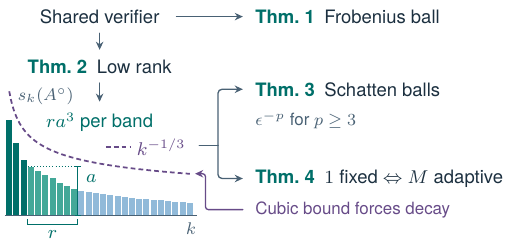}
\caption{\textbf{From low rank to spectral decay.}
A band of $r$ singular values in $(a/2,a]$ contributes $ra^3$
(Thm.~\ref{thm:rank}) to both upper bounds. Only the leading
$\epsilon$-dependence is shown for Thm.~\ref{thm:spectrum}.
For global Clifford records, a uniform cubic single-query bound
forces $s_k(A^\circ)\le Ck^{-1/3}$ up to logarithms (dashed).
The adaptive bound in Thm.~\ref{thm:one-many} includes $\log(2M)$.}
\label{fig:overview}
\end{figure}

For a rank-$r$ projector of weight $a$, an error $\epsilon/a$ in
its population contributes only $\epsilon$ to the answer. The
leading cost scales as $r(a/\epsilon)^3$, so halving the weight
allows eight times the rank. Applying this argument to each
spectral band (Fig.~\ref{fig:overview}) gives a precision
exponent of $p$ for Schatten balls with $p\ge3$. In high dimension,
even fixed lists require this exponent before saturation (Theorem~\ref{thm:spectrum}
and Table~\ref{tab:main-results}).

\emph{Does adaptivity restrict the class of observables we can
predict at cubic cost?} For global Clifford measurements, the
answer is no. Selection can invalidate a particular estimator,
as in the coherence search. But whenever a family of Hermitian
contractions admits a uniform, dimension-independent cubic bound
for each fixed query, a protected procedure can answer $M$ adaptive
queries jointly with an extra factor $\log(2M)$, up to logarithms
in $1/\epsilon$ (Theorem~\ref{thm:one-many}).

The link is the spectrum. Even for a single question, a uniform
cubic bound forces the $k$th largest singular value of the traceless
part to decay at least as fast as $k^{-1/3}$ up to logarithms.
Otherwise two states can give different answers yet leave nearly
indistinguishable records. The same constraint bounds the rank
of each spectral band, so we can allocate records to all bands
before seeing any queries.
Whether the Frobenius ball itself admits a quadratic adaptive bound
with logarithmic dependence on $M$ remains open (Sec.~\ref{sec:limits}).

\begin{table*}[t]
\caption{Copy costs before saturation, with a common factor $\log(2M)$ omitted.
The fixed-list rates are tight for preassigned single-copy measurements
(Appendix~\ref{app:spectral-rates}). Adaptive entries are upper bounds, for
the uniform POVM in Ref.~\cite{huang2026} and global Clifford records here.
Our first two bounds also hold for the uniform POVM.
We take $M,d\ge4$, $\epsilon\le1/8$, success probability $2/3$, and
omit logarithms in $1/\epsilon$ and $r$. The last row assumes fixed $p$
and $d\ge4\lfloor(4\epsilon)^{-p}\rfloor$.}
\label{tab:main-results}
\centering
\begin{ruledtabular}
\begin{tabular*}{\textwidth}{@{\extracolsep{\fill}}lcccr@{}}
Observable class & Fixed list & Adaptive~\cite{huang2026} & Adaptive (this work) & Result\\
\hline
\noalign{\vskip 3pt}
Frobenius unit ball & $\epsilon^{-2}$ & $\epsilon^{-4}$ & $\epsilon^{-3}$ & Theorem~\ref{thm:clifford}\\[3pt]
Rank at most $r$, $\|A\|_\infty\le1$ & $r\epsilon^{-2}$ & $r^2\epsilon^{-3}$ & $r\epsilon^{-3}$ & Theorem~\ref{thm:rank}\\[3pt]
Strong or weak Schatten ball, $p\ge3$ & $\epsilon^{-p}$ & --- & $\epsilon^{-p}$ & Theorem~\ref{thm:spectrum}\\
\noalign{\vskip 3pt}
\end{tabular*}
\end{ruledtabular}
\end{table*}

%% file: sections/02_problem.tex
\section{What a fixed archive can answer}
\label{sec:records-prediction}

\subsection{An archive for future questions}

Consider an unknown $n$-qubit state $\rho$, with $d=2^n$.
We measure $N$ independent copies separately. On copy $k$
we record the setting $\mathcal M_k$ and outcome $b_k$.
The \emph{archive} $\mathcal D=((\mathcal M_k,b_k))_{k=1}^N$ is
all that remains. Every later question must be answered
from $\mathcal D$.

We can tailor the measurements to a question we know
today. The archive may then be ideal for that question
yet tell us little about others. Or we can choose a
measurement ensemble with no particular question in
mind. The archive remains useful for questions that arise
later, though any one of them may cost more copies.
Tomography takes this approach to its limit. Reconstruct
the state and we can choose any observable afterwards.
Classical shadows offer a less expensive compromise.
Their usual guarantee covers a list of a given size chosen
independently of the records.

Here we apply an independent, uniformly random global
Clifford $U_k$ to each copy and measure in the computational
basis. The setting is specified by $U_k$ and the archive
consists of pairs $(U_k,b_k)$. Other ensembles can change the score
variance~\cite{ippoliti2023depth,wang2024mub,zhang2024minimal},
average performance~\cite{innocenti2023frames,bertoni2024shallow},
or processing cost~\cite{hearth2024number,wang2025qudit}.
Joint measurements on a few copies can also exploit query
structure~\cite{king2025triply}. We return to the role of this
choice in Sec.~\ref{sec:one-many}.

\subsection{A coherence search}
\label{sec:coherence-search}

Suppose the two largest estimated populations in the
computational basis occur at $x$ and $y$. To probe coherence
between these two states, we estimate the real component
\begin{equation}
 O_{xy}=\frac{|x\rangle\langle y|+|y\rangle\langle x|}{\sqrt 2},
 \qquad \Tr(\rho O_{xy})=\sqrt 2\,\mathrm{Re}\,\rho_{xy}.
 \label{eq:coherence}
\end{equation}
This distinguishes an equal mixture of $|x\rangle$ and
$|y\rangle$ from their in-phase superposition. The populations
are identical, but the expectations are $0$ and $1/\sqrt2$,
respectively. Classical shadows can directly estimate a fixed
list of off-diagonal density matrix elements~\cite{wang2025direct}.
Here the estimated populations select the pair but do not
determine its coherence. On four qubits a fixed list could
cover all 16 populations and all 120 pairs. We would like
to pay only for the 17 questions actually asked.

\textit{Allowed questions.}
We consider Hermitian observables in the Frobenius unit
ball $\mathcal F$,
\begin{equation}
 O=O^\dagger,\qquad \|O\|_F^2=\Tr(O^2)\leq1.
 \label{eq:observable-normalization}
\end{equation}
This class includes pure-state fidelities, individual
coherence components such as $O_{xy}$ and, after rescaling,
subspace populations and sums of coherences
(Sec.~\ref{sec:rank}). A~Pauli string $P$ has $\|P\|_F=\sqrt d$,
even when it acts on just one qubit. Estimating
$\Tr(\rho P)$ to error $\delta$ through $P/\sqrt d$ requires
accuracy $\delta/\sqrt d$ in the ball. This costs a factor $d^{3/2}$
in Theorem~\ref{thm:clifford}, up to logarithms. Some
dependence on $d$ is unavoidable for this archive. Resetting
the first qubit of the maximally mixed state to $|0\rangle$
changes its probability of outcome zero from $1/2$ to $1$.
Yet the two preparations give different outcome distributions
in only a fraction $1/(d+1)$ of global Clifford bases
(Sec.~\ref{sec:one-many}).

\subsection{Why a fixed list is insufficient}
\label{sec:archive-access}

Fix a list $O_1,\ldots,O_M$ in $\mathcal F$ independently of
$\mathcal D$. With $O(\epsilon^{-2}\log(2M/\sigma))$ copies,
the median of block means estimates each $\Tr(\rho O_i)$
to error $\epsilon$ with failure probability at most
$\sigma/M$~\cite{aaronson2018shadow,huang2020}. A union bound
gives joint accuracy with probability at least $1-\sigma$.
The key is that the bound applies to each \emph{fixed}
observable.

A follow-up $O_{\ell+1}=f_\ell(a_1,\ldots,a_\ell)$ can depend
on $\mathcal D$ even if every earlier answer was accurate.
The error bound for a fixed $O$ need not hold conditional on
selecting $O$. A union bound would have to cover the full
range of $f_\ell$. In the search above, the seventeenth
question alone has 120 possible choices.

A second search shows how selection can amplify errors.
Here the analyst uses only the reported coherences to
choose a linear combination of them.

Let $O_1,\ldots,O_L$ be Frobenius-orthonormal coherence
observables with empirical means $\widehat\mu_i$ on the same
archive and errors $e_i=\widehat\mu_i-\Tr(\rho O_i)$.
For a real unit vector $w$, the observable
$O(w)=\sum_i w_i O_i$ has unit Frobenius norm. By linearity,
its empirical mean is $w^\top\widehat\mu$, with absolute error
\[
 |w^\top e|\le\|e\|_2\le\sqrt L\,\|e\|_\infty .
\]
If the true coherences vanish, the reported means \emph{are}
the errors. Choosing $w=\widehat\mu/\|\widehat\mu\|_2$ for
$\widehat\mu\ne0$ attains the first bound. Ten errors of
magnitude $0.04$ each meet the tolerance $\epsilon=0.1$ but
together give $0.04\sqrt{10}>0.1$ (Appendix~\ref{app:aligned-errors}).
This calculation holds on each archive, regardless of
correlations among the errors.
Section~\ref{sec:numerics} quantifies this effect on four qubits.

With equal magnitudes, the signs alone determine $w$.
A fixed list covering all sign choices contains $2^L$
combinations ($2^{10}$ here). We ask for just one.

The analyst can already compute $w^\top\widehat\mu$ from the
first $L$ answers. Why ask again? Linearity gives the empirical
mean of $O(w)$, but the accuracy guarantee for the first
$L$ answers need not carry over to it. The analyst submits
$O(w)$ to obtain a guarantee for that direction.

Direct access to the raw records makes matters worse.
For $\rho=I/d$ and $N<d$, an analyst can choose a
unit-Frobenius observable whose true expectation is zero
yet whose shadow estimate from \emph{each} individual record
exceeds one [Eq.~\eqref{eq:score} and Appendix~\ref{app:raw-selection}]. Guaranteeing accuracy
in all directions at once would entail state reconstruction
\cite{haah2017tomography,odonnell2016tomography,chen2023adaptivity,scharnhorst2025tomography}.
Even a nonlinear evaluator then needs $\Omega(d/\epsilon^2)$
copies at small error and constant confidence
(Appendix~\ref{app:uniform-public}).

We need to consult the records without letting later
questions track their fluctuations. We therefore keep
the records behind an interface and check each proposed
answer \emph{before} it can influence the next question.

\begin{figure*}[t]
\centering
\includegraphics[width=.99\textwidth]{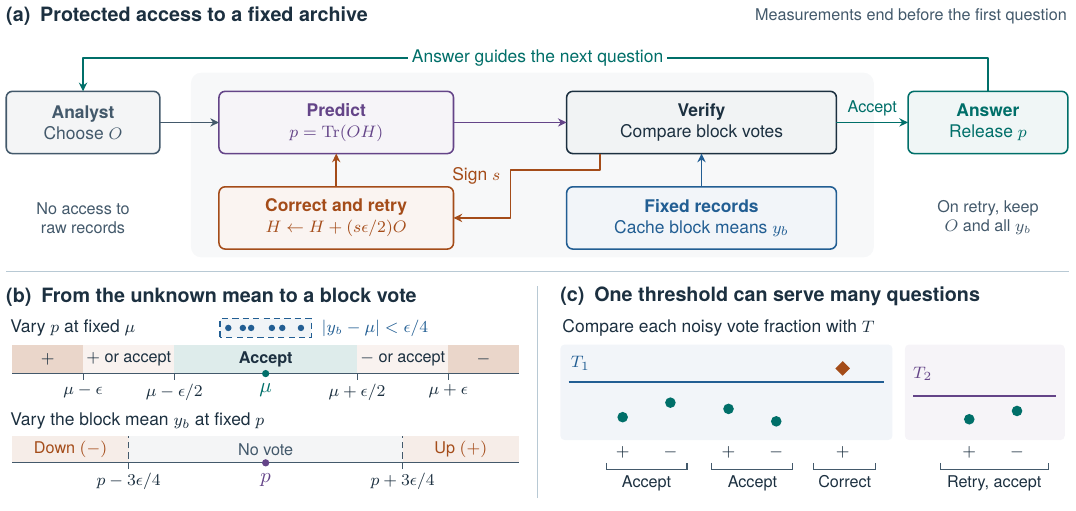}
\caption{\textbf{Checking predictions against a fixed archive.}
(a) Only an accepted prediction $p$ or a terminal failure leaves
the mechanism. A retry reuses $O$ and the block means $y_b$.
(b) The upper axis shows safe decisions as $p$ varies at fixed
$\mu$. Blue dots lie within $\epsilon/4$ of $\mu$. The lower axis
shows how $y_b$ determines the vote at fixed $p$.
(c) Two low comparisons (circles) release $p$. The high comparison
(diamond) triggers an upward correction and a retry with a new
threshold $T_2$ (Algorithm~\ref{alg:tail-test}).}
\label{fig:adaptive_mechanism}
\end{figure*}

\subsection{The guarantee we seek}
\label{sec:main-result}

We formalize this as a \emph{protected interaction}
[Fig.~\ref{fig:adaptive_mechanism}(a)] with three requirements.
\begin{enumerate}
\item The analyst sees only released answers $a_\ell$ or a
terminal failure symbol. The records and internal
statistics remain private.
\item For fixed $\rho$, the analyst's randomness and auxiliary
information are jointly independent of the archive
and the mechanism's random coins.
\item For \emph{every} such strategy, a single success event
must cover all answers along the realized interaction.
\end{enumerate}
Before measurement, we fix the budget $M$, error
$\epsilon$, and failure probability $\sigma$. Questions begin
after the last measurement. The analyst may use arbitrary
classical computation to choose $O_\ell\in\mathcal F$ measurably
from its inputs and all previous questions and answers.
For every state $\rho$ and strategy $\mathcal A$, we require
\begin{equation}
 \Pr_{\rho,\mathcal A}\!\left[
 \max_{\ell\le M}|a_\ell-\Tr(\rho O_\ell)|\le\epsilon
 \right]\ge1-\sigma.
 \label{eq:adaptive-quantifiers}
\end{equation}
The probability includes the measurements and both
parties' randomness. An abort counts as failure. The
success event may depend on the strategy. In particular,
we need accuracy for the questions actually asked on this
run. We do not require the same archive to give accurate
answers along every path the analyst could have taken.

%% file: sections/04_algorithm.tex
\section{Learning from prediction errors}
\label{sec:mechanism}
\label{sec:guarantees}

\textit{Why a sign needs a margin.}
Return to the coherence search. If all true coherences
vanish, predicting zero for every component avoids the
selection bias. But the mechanism does not know whether
they vanish. It needs a rule for deciding when to trust
a prediction and when to correct it. Releasing the
empirical value would again let the analyst align a
follow-up with the fluctuations in the data.

A sign alone would tell us which way to move. But if
the error were arbitrarily small, a fixed step could take us
past the target. We therefore ask the check either to
accept the prediction or to certify both the sign and a
lower bound on the error. For a prediction $p$ of
$\mu=\Tr(\rho O)$, every check throughout the interaction
must satisfy
\begin{align}
 \mathsf{ACCEPT}&\ \Longrightarrow\ |p-\mu|<\epsilon,\notag\\
 \mathsf{SIGN}(s)&\ \Longrightarrow\ s(\mu-p)>\epsilon/2,
 \quad s\in\{-1,+1\}.
 \label{eq:direction}
\end{align}
The sign stays inside the mechanism. Only an accepted
prediction is released. When
$\epsilon/2<|p-\mu|<\epsilon$, accepting and correcting in the
right direction are both safe. This overlap leaves room
for sampling error.

\subsection{A sign from the check, \mbox{a direction from the query}}
\label{sec:proof-idea}

The margin determines how far we can safely move along the
query direction. Starting from $H=0$, we predict $p=\Tr(OH)$.
In the real inner product space of Hermitian matrices, the
prediction error is
\[
 \mu-p=\Tr[O(\rho-H)]=\langle O,\rho-H\rangle_F .
\]
For $\|O\|_F=1$, this is the component of $\rho-H$ along
$O$. If the check certifies $s(\mu-p)>\epsilon/2$, the target
lies more than $\epsilon/2$ ahead of us along $sO$. We
can take a step of length $\epsilon/2$ in that direction
without overshooting its projection.

Let $D(H)=\|H-\rho\|_F^2$. After this step,
\begin{align}
 D\left(H+\frac{\epsilon}{2}sO\right)
 &=D(H)-\epsilon s(\mu-p)
   +\frac{\epsilon^2}{4}\|O\|_F^2
   \notag\\
 &<D(H)-\frac{\epsilon^2}{4}.
 \label{eq:potential-decrease}
\end{align}
Each certified step thus reduces $D$ by more than
$\epsilon^2/4$. For $0<\|O\|_F<1$, the step is shorter
and the component along $sO/\|O\|_F$ is larger.
If $O=0$, then $p=\mu$ and no sign can be certified.
As $D(0)=\Tr(\rho^2)\le1$, fewer than $4/\epsilon^2$ such
corrections can occur, however often the analyst changes
direction. The predictor needs only the sign and the margin.
It need never learn the part of $\rho-H$ orthogonal to $O$.

This gives the update rule
\begin{equation}
 H\longleftarrow H+\frac{s\epsilon}{2}O.
 \label{eq:quantum-update}
\end{equation}
We check the new prediction for the same question
before releasing it. Even a repeated question is checked
again. The predictor need not be a density matrix.

A step along a population projector leaves the prediction
for $O_{xy}$ in Eq.~\eqref{eq:coherence} unchanged. A step
along $O_{xy}$ affects every later question that overlaps it.
Indeed, after $j$ corrections along observables $O^{(a)}$
with coefficients $\alpha_a=\pm\epsilon/2$, we have
\begin{equation}
 H_j=\sum_{a=1}^j\alpha_a O^{(a)},\quad
 \Tr(OH_j)=\sum_{a=1}^j\alpha_a\Tr(OO^{(a)}).
 \label{eq:learned-expansion}
\end{equation}

\subsection{One vote per block}
\label{sec:block-means}

To check $p$ without knowing $\mu$, we compare it with estimates
from disjoint blocks of records. For outcome $x$ after applying $U$, let
$P=U^\dagger|x\rangle\langle x|U$. The Clifford snapshot
and the score for $O$ are
\begin{equation}
 S=(d+1)P-I,\qquad \E_\rho S=\rho,
 \label{eq:snapshot}
\end{equation}
\begin{equation}
 z_O(P)=\Tr(OS)=(d+1)\Tr(OP)-\Tr O.
 \label{eq:score}
\end{equation}
A single score can be as large as $d$ for a fidelity.
Yet the three-design property of stabilizer
states~\cite{zhu2017} gives, for each fixed $O$
(Appendix~\ref{app:quantum-moments}),
\begin{equation}
 \E_\rho z_O=\mu,\qquad \Var_\rho z_O\le2\|O\|_F^2 .
 \label{eq:score-guarantee}
\end{equation}

For $O\in\mathcal F$, this variance bound is independent
of dimension. We divide the $N=mt$ records into $m$
blocks of size $t$. We fix the partition before the first
query, independently of the data. For each query, block
$B_b$ supplies a mean
\[
 y_b=\Tr(O\bar S_b),\qquad \bar S_b=\frac1t\sum_{k\in B_b}S_k,
 \quad b=1,\ldots,m .
\]
We cache the $y_b$ and reuse them on a retry. However
extreme a single score may be, changing that record can
affect at most one block's vote in any given test.

Each block votes using only its own $y_b$ and the current
prediction $p$ [Fig.~\ref{fig:adaptive_mechanism}(b)]. An
upward correction requires $\mu-p>\epsilon/2$ and becomes
mandatory at $\mu-p\ge\epsilon$. We place the voting cutoff
halfway between these two values, at $3\epsilon/4$. This
leaves $\epsilon/4$ on either side for the error in $y_b$.
The fractions voting in each direction are
\begin{equation}
 \widehat q_s=\frac1m\sum_{b=1}^m
 \mathbf1\{s(y_b-p)>3\epsilon/4\},\quad s=\pm1.
 \label{eq:two-tails}
\end{equation}

For example, take $\epsilon=0.2$, $\|O\|_F=1$, and $p=0$.
A block with $y_b=0.22$ votes upward since $0.22>0.15$.
If the check certifies an upward correction, $p$ rises to
$0.10$. The same block now abstains because
$0.22-0.10<0.15$. Both decisions use just the observed
block mean and the current prediction.

For fixed $O$, let $\bar z_O$ be the mean score on a fresh,
independent block. Its variance is at most $2/t$, so
Chebyshev's inequality gives
\begin{equation}
 \Pr\{|\bar z_O-\mu|\ge\epsilon/4\}\le\frac{32}{t\epsilon^2}
 \le\frac18,\qquad t\ge\frac{256}{\epsilon^2}.
 \label{eq:block-concentration}
\end{equation}
For fixed $O$ and $p$, write $q_s=\Pr\{s(\bar z_O-p)>3\epsilon/4\}$
for the probability that a fresh block votes in direction
$s$. Whenever $|\bar z_O-\mu|<\epsilon/4$, the observed gap lies
within $\epsilon/4$ of the true gap. Thus
\[
 \begin{aligned}
 s(\mu-p)\le\epsilon/2 &\ \Longrightarrow\ q_s\le1/8,\\
 s(\mu-p)\ge\epsilon   &\ \Longrightarrow\ q_s\ge7/8 .
 \end{aligned}
\]
For a list independent of the archive, a majority of
accurate blocks per question suffices. A concentration
bound and a union bound give $O(\log(2M/\sigma))$
blocks~\cite{huang2020}. A question chosen from earlier
answers, however, may favor precisely those blocks that
overestimated its signal. How close is their vote fraction
$\widehat q_s$ to the fresh-block probability $q_s$?

\subsection{From a fresh block to a reused archive}
\label{sec:verification-intuition}

\subsubsection{Stability under a shared threshold}

We add fresh Laplace noise to each vote fraction and
compare it with a shared noisy threshold $T$ near $1/2$
[Fig.~\ref{fig:adaptive_mechanism}(c)]. We test upward
first, then downward only if the first comparison is low.
Two lows release $p$ and retain the threshold. A high
comparison calls for a correction in the indicated direction
and a retry with a new threshold. All comparisons sharing
one threshold form an \emph{epoch}.

We want to control how much replacing one block can
change the probability of any sequence of comparison
outcomes. This is differential privacy at the block level.
For a privacy parameter $e_0$ per epoch, the Laplace
scales are $2/(me_0)$ for the threshold and $4/(me_0)$
for each test. A comparison is high when the noisy vote
fraction is at least $T$.

Fix the analyst's independent inputs and a path of
comparison bits. The bits determine every test along the
path, so replacing one block changes each vote fraction
by at most $1/m$. Raising the shared threshold by $1/m$
preserves \emph{all} low comparisons with the same test
noises. For the final high, if any, the fraction could fall
by $1/m$ as the threshold rises by $1/m$. Raising just
that test noise by $2/m$ preserves the high as well. Each
shift costs a likelihood ratio of at most $\exp(e_0/2)$.
Together they bound the privacy loss of the entire epoch
by $e_0$, regardless of the number of comparisons
(Appendix~\ref{app:ver-privacy}).

\textit{The number of blocks.}\label{sec:sample-complexity}
Allow at most $K$ epochs and $Q$ comparisons. For a
fixed privacy budget, adding losses would require
$e_0=O(1/K)$. Advanced composition~\cite{feldman2017}
bounds the loss with high probability by a term of order
$Ke_0^2$ plus a fluctuation of order $e_0\sqrt{K\log(512/\sigma)}$.
We can therefore take
\begin{equation}
 e_0=\frac{1}{80\sqrt{K\log(512/\sigma)}} .
 \label{eq:epoch-stability}
\end{equation}
With this choice, the full comparison transcript is
$(1/20,\sigma/512)$-differentially private under replacement
of one block [Eq.~\eqref{eq:ver-composition-bound}].

The noise scales as $1/(me_0)$, where $1/e_0$ grows as
$\sqrt K$ at fixed confidence. A union bound over at most
$Q+K$ Laplace draws keeps every noise magnitude below
$1/16$ with probability at least $1-\sigma/2$ using
\begin{equation}
 m=O\!\left(
   \sqrt{K\log(8/\sigma)}\,\log\frac{Q+K}{\sigma}
 \right).
 \label{eq:block-count-main}
\end{equation}

\subsubsection{From stability to accurate answers}

Fix the analyst's independent inputs. By induction, earlier
comparison bits determine all corrections and released
answers so far, hence the next test $(O,p,s)$. The vote
predicates in Eq.~\eqref{eq:two-tails} inherit the transcript's
privacy guarantee.

The block count for noise control also suffices for the
Feldman--Steinke transfer theorem~\cite{feldman2017}
[Eq.~\eqref{eq:ver-block-count}]. Applied jointly to the predicates
and their complements, it gives $|\widehat q_s-q_s|\le1/8$
for all tests with probability at least $1-\sigma/2$
(Appendix~\ref{app:ver-population}).
With probability at least $1-\sigma$, both bounds hold.
The noisy vote fraction minus $T$ then differs from
$q_s-1/2$ by at most $1/8+1/16+1/16=1/4$.

\textit{One high.} A high comparison implies
$q_s\ge1/4>1/8$. Hence $s(\mu-p)>\epsilon/2$, certifying
both the sign and the margin.

\textit{Two lows.} Two low comparisons imply
$q_s<3/4<7/8$ for both signs. Hence $|p-\mu|<\epsilon$,
and we can release $p$. This proves both implications
in Eq.~\eqref{eq:direction} throughout the interaction.

\textit{An apparent circularity.}
The correction bound assumes reliable checks, yet
reliable checks require a bound on the number of epochs.
We therefore impose hard limits on every run. Set
$K=\lfloor4/\epsilon^2\rfloor+1$ and $Q=2(M+K)$.
Stop on the $K$th high, before updating, or before
comparison $Q+1$ (Algorithms~\ref{alg:prediction}
and~\ref{alg:tail-test} in Appendix~\ref{app:verification}).
Both arguments apply to this capped procedure. On the event
just proved, even the $K$th high would certify a step.
By Eq.~\eqref{eq:potential-decrease} that step would make
$D$ negative. At most $M$ acceptances and fewer than
$K$ corrections use fewer than $Q$ comparisons. Neither
limit can therefore interrupt the interaction
(Appendix~\ref{app:ver-potential}).

\subsection{The cubic copy bound}
\label{sec:copy-bounds}

The variance bound in Eq.~\eqref{eq:block-concentration}
sets the block size $t=O(\epsilon^{-2})$. The number of
blocks in Eq.~\eqref{eq:block-count-main} grows as
$\sqrt K$ up to logarithms. Since $K$ is of order
$\epsilon^{-2}$, this contributes one more power of
$1/\epsilon$. At fixed confidence, suppressing logarithms
in $M$ and $1/\epsilon$, we obtain
\begin{equation}
 \begin{aligned}
 N&=\underbrace{t}_{\text{records per block}}\,
     \underbrace{m}_{\text{number of blocks}}\\
  &=O(\epsilon^{-2})\,\widetilde O(\epsilon^{-1})
    =\widetilde O(\epsilon^{-3}) .
 \end{aligned}
 \label{eq:three-costs}
\end{equation}

\begin{samepage}
\begin{theorem}[Adaptive prediction from Clifford records]
\label{thm:clifford}
For $n\geq 1$, $M\geq 1$, $0<\epsilon<1$, and
$0<\sigma<1$, a protected classical mechanism satisfies
Eq.~\eqref{eq:adaptive-quantifiers} for every $n$-qubit state and
every allowed analyst adaptively submitting Hermitian observables
with $\|O_\ell\|_F\le1$, using
\begin{equation}
N
=
O\left(
\epsilon^{-3}
\sqrt{\log\frac{8}{\sigma}}\,
\log\frac{M+1+\epsilon^{-2}}{\sigma}
\right)
\label{eq:clifford-copies}
\end{equation}
independent global Clifford shadow records acquired
before adaptive prediction begins. The implicit constant
is universal. The predictor makes fewer than
\begin{equation}
K=\left\lfloor\frac{4}{\epsilon^2}\right\rfloor+1
\label{eq:quantum-correction-cap}
\end{equation}
signed corrections throughout the interaction.
\end{theorem}
\end{samepage}

Appendix~\ref{app:verification} gives the calibration and
proof, including the treatment of terminal comparisons.

\textit{Short interactions.}\phantomsection\label{sec:tradeoffs}
A stable median can answer each query without a predictor.
Applying Feldman and Steinke's result~\cite{feldman2017}
to Clifford block means gives
\begin{equation}
N_{\mathrm{med}}
=
O\left(
\epsilon^{-2}
\sqrt{M\log\frac{8}{\sigma}}\,
\log\frac{8M(1+\epsilon^{-1})}{\sigma}
\right).
\label{eq:median-alternative-main}
\end{equation}
For $M\ll\epsilon^{-2}$, replacing $1/\epsilon$ by $\sqrt M$
in the leading block count can save records
(Appendix~\ref{app:stable-median-alternative}). We can choose
the cheaper bound before measuring. For long interactions
at fixed small error and constant confidence,
Theorem~\ref{thm:clifford} gives the optimal logarithmic
growth in $M$ up to saturation (Sec.~\ref{sec:query-saturation}).

%% file: sections/05_guarantees.tex
\section{Why the precision exponent falls from four to three}
\label{sec:learning-comparison}

\begin{figure}[tb]
\centering
\includegraphics[width=.985\columnwidth]{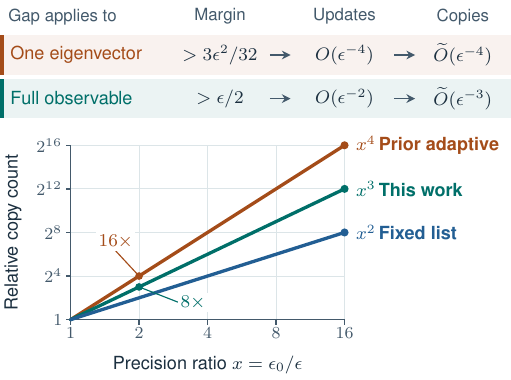}
\caption{\textbf{How a prediction error sets the copy bound.}
The gap for one eigenvector bounds subspace expansions
for the uniform POVM~\cite{huang2026}. The gap for the full
observable bounds signed corrections for Clifford records
(Theorem~\ref{thm:clifford}). Curves show leading copy bounds
on the Frobenius ball relative to their values at
$\epsilon_0$, at fixed confidence and $M\gg\epsilon^{-2}$.
Both axes are logarithmic. Logarithmic factors are omitted.}
\label{fig:theory}
\end{figure}

Huang et al.~\cite{huang2026} already achieved logarithmic
dependence on $M$. For the Frobenius unit ball, halving the
tolerated error multiplies the leading term in their adaptive
upper bound by sixteen and ours by eight (Fig.~\ref{fig:theory}).
Both methods check a prediction for the whole observable.
What can each predictor learn when that check fails?

Our check certifies an error of order $\epsilon$ on the
whole observable. In the analysis of Huang et al., the
corresponding guarantee for an individual eigenvector can
be as small as order $\epsilon^2$. To see why, write
$O=\sum_i w_i|\psi_i\rangle\langle\psi_i|$. Their
Algorithm~8 truncates the spectrum, projects the retained
eigenvectors onto a learned subspace and adds them to the
subspace after a mistake. Since $\sum_i w_i^2\le1$,
\[
 \sum_{i:|w_i|>\epsilon/2}|w_i|
 \le \frac{2}{\epsilon}\sum_i w_i^2\le\frac{2}{\epsilon}.
\]
Let $b$ be the largest absolute change in
$\langle\psi_i|\rho|\psi_i\rangle$ upon projecting a retained
$|\psi_i\rangle$ onto the learned subspace. The weighted
sum changes by at most $2b/\epsilon$. A change exceeding
$3\epsilon/16$ thus implies $b>3\epsilon^2/32$
[Ref.~\cite{huang2026}, Eq.~(E19)].

The rank-one mistake bound scales as the inverse square
of this guaranteed gap~\cite{huang2026}.
It allows $L=O(\epsilon^{-4})$ subspace expansions.
Their threshold search checks the \emph{whole} sum at
accuracy of order $\epsilon$. Up to logarithms it uses
$O(\epsilon^{-2}\sqrt L)=O(\epsilon^{-4})$ copies [Ref.~\cite{huang2026}, Eq.~(E27)].

Our update uses the full gap along $O$ directly.
Equation~\eqref{eq:potential-decrease} allows only
$O(\epsilon^{-2})$ corrections, so the square root now
contributes just one power of $1/\epsilon$. The same
cubic bound holds with the uniform POVM, which gives
the same score variance (Appendix~\ref{app:quantum-moments}).

Two ingredients set the cubic bound. The variance of the
score fixes the block size, and the geometry of the queries
fixes the correction budget (Appendix~\ref{app:general-hilbert}).
For the population of a subspace, the rank enters both.
If we keep the measurements and the score, the variance
is fixed. The predictor's geometry is ours to choose.

% Float for Sec. V. Place ahead of the section so the illustration accompanies the example.
\begin{figure*}[t]
\centering
\includegraphics[width=.99\textwidth]{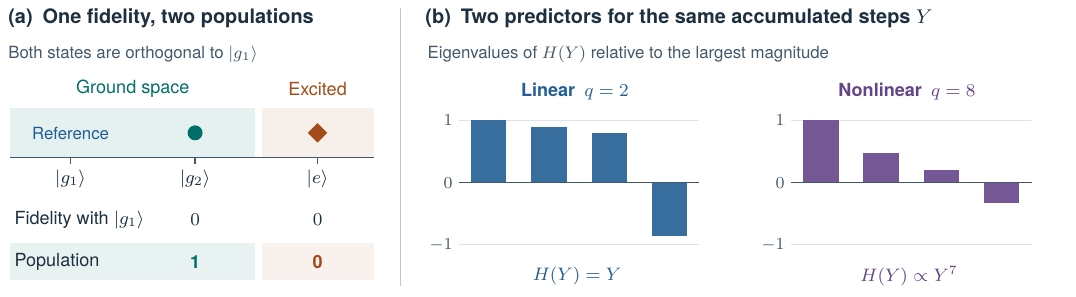}
\caption{\textbf{From one ground state to a subspace.}
(a) The circle and diamond mark two preparations that have
zero fidelity with $|g_1\rangle$. Only $|g_2\rangle$ lies in
the ground space. (b) For the same $Y$ with spectrum $(1,0.9,0.8,-0.85)$, the
bars show the eigenvalues of $H(Y)$ divided by their largest
magnitude. Changing $q$ from 2 to 8 raises the relative values
to the seventh power. For a rank-16 projector this change
reduces $\|P\|_{S_q}^2$ from 16 to 2 and $C=(q-1)\|P\|_{S_q}^2$
from 16 to 14.}
\label{fig:rank-spectrum}
\end{figure*}

%% file: sections/05_spectrum.tex
\section{From one fidelity to a subspace population}
\label{sec:spectrum}

\subsection{Why rank enters twice}
\label{sec:scope}
\label{sec:rank}

If we know the target pure state, we can tailor the measurements
to its fidelity~\cite{flammia2011direct,dasilva2011practical}.
With classical shadows we can specify the target even after
measurement~\cite{huang2020,struchalin2021experimental}.
Suppose the fidelity with a candidate ground state
$|g_1\rangle$ is zero. If the ground space is degenerate,
an orthogonal ground state $|g_2\rangle$ and an excited
state $|e\rangle$ give the same answer. Yet their ground-space
populations are one and zero, respectively
[Fig.~\ref{fig:rank-spectrum}(a)].

The natural follow-up asks for the population of the
entire ground space. Let $P$ project onto this space of
dimension $r$. We want $\Tr(\rho P)$ to the same accuracy
$\epsilon$ as the first fidelity. It is still a single
probability in $[0,1]$, whatever the rank. But
$\|P\|_F^2=r$, so to use Theorem~\ref{thm:clifford} we
must ask about $P/\sqrt r$. Multiplying the answer by
$\sqrt r$ also multiplies its error by $\sqrt r$. We therefore
need accuracy $\epsilon/\sqrt r$ in the ball, raising the
leading cost to $(\sqrt r/\epsilon)^3$.

The factor $r^{3/2}$ has two sources.

\textit{Variance.} The score for $P$ has variance at most
$2r$ by Eq.~\eqref{eq:score-guarantee}. A block of order
$r/\epsilon^2$ records thus suffices.

\textit{Geometry.} A step $\eta sP$ has squared Frobenius
length $r\eta^2$. For a certified sign $s$, the same
expansion as in Eq.~\eqref{eq:potential-decrease} gives
\[
 D(H+\eta sP)-D(H)<-\eta\epsilon+r\eta^2 .
\]
Choosing $\eta=\epsilon/(2r)$ decreases $D$ by more than
$\epsilon^2/(4r)$ and allows $O(r/\epsilon^2)$ corrections.
The block count grows as the square root of this budget
[Eq.~\eqref{eq:block-count-main}]. Up to logarithms,
\[
 \underbrace{\frac{r}{\epsilon^2}}_{\text{records per block}}
 \ \times\
 \underbrace{\frac{\sqrt r}{\epsilon}}_{\text{blocks}}
 =\frac{r^{3/2}}{\epsilon^3}.
\]

The second factor depends on how we update the predictor.
For $P=\sum_{i=1}^r|g_i\rangle\langle g_i|$, the step
costs $r\eta^2$ in squared length even if the state occupies
just one $|g_i\rangle$. Yet these $r$ directions share a
single unit of probability,
\[
 \Tr(\rho P)=\sum_{i=1}^r\langle g_i|\rho|g_i\rangle\le1 .
\]
The operator norm reflects this constraint, since
$\|P\|_\infty=1$. A geometry closer to this norm could
reduce the correction budget while leaving the measurements
and voting rule unchanged.

\begin{theorem}[Low-rank prediction]
\label{thm:rank}
Let $1\le r\le d$, $0<\epsilon,\sigma<1$, and $M\ge1$.
For the protected interaction of Sec.~\ref{sec:main-result}, now
allow all Hermitian $A$ of rank at most $r$ with
$\|A\|_\infty\le1$. Independent global Clifford records suffice
for joint accuracy~\eqref{eq:adaptive-quantifiers} with
\begin{equation}
 N=\widetilde O\!\left(r\epsilon^{-3}\log(2M)\right).
 \label{eq:lowrank}
\end{equation}
The suppressed factors are logarithmic in $2r$, $2/\epsilon$ and
$2/\sigma$.
\end{theorem}

Theorem~4 of Ref.~\cite{huang2026} gives a factor $r^2$
under the uniform POVM. For the full class above, fixed
lists already require linear dependence on $r$ in the worst
case at fixed small error before saturation
[Eq.~\eqref{eq:rank-fixed}]. Our rank dependence is then
tight up to logarithms. For a projector of rank above $d/2$,
we can ask about $I-P$ and subtract the answer from one.

\begin{samepage}
\textit{Coherence sums.} For $r$ disjoint
pairs of basis states $(x_i,y_i)$, the observable
\[
 A=\sum_{i=1}^r\bigl(|x_i\rangle\langle y_i|
                    +|y_i\rangle\langle x_i|\bigr)
\]
has eigenvalues $+1$ and $-1$ on each pair. Its expectation
is $2\operatorname{Re}\sum_i\rho_{x_i y_i}$. One rank-$2r$ query thus tests
the sum without dividing by $\sqrt{2r}$.
\end{samepage}

% Float for Sec. VI.
\begin{figure*}[t]
\centering
\includegraphics[width=.99\textwidth]{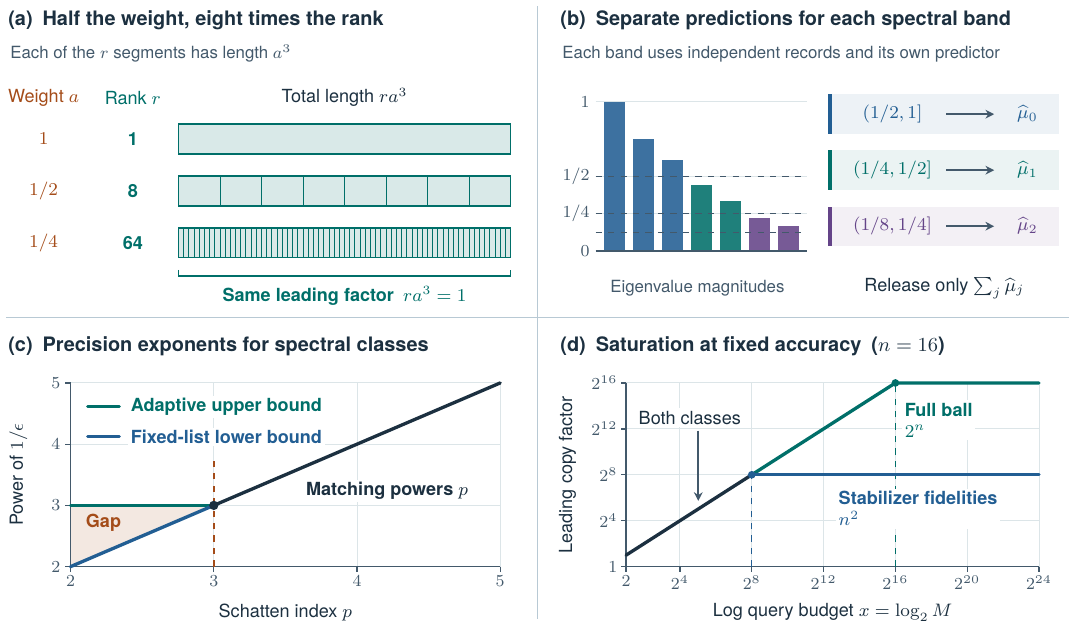}
\caption{\textbf{From a weighted subspace to the limits of reuse.}
(a) Halving the weight $a$ lets eight times as many eigenvectors
fit the same budget $ra^3$. (b) Eigenvalue magnitudes determine
band membership. Each band retains the signs and contributes an
estimate $\widehat\mu_j$ to the released sum.
(c) The adaptive upper bound on $\mathcal W_p$ [Eq.~\eqref{eq:weak-upper}]
and fixed-list lower bound on $\mathcal B_p$ [Eq.~\eqref{eq:finite-spectral} for $p>2$,
Appendix~\ref{app:spectral-rates} for $p=2$] have matching precision exponents
for $p\ge3$ when $d\ge4\lfloor(4\epsilon)^{-p}\rfloor$ and
$\log M\le d\epsilon^{-p}$. The shaded gap concerns bounds with
logarithmic dependence on $M$. For fixed $M$,
Eq.~\eqref{eq:median-alternative-main} gives a quadratic bound on
$\mathcal F$. (d) At fixed small error and constant confidence,
fixed lists and adaptive queries have the same worst-case orders
in Corollary~\ref{cor:query-scaling}. Both axes are logarithmic.
Dashed lines mark saturation. Panels (a), (c) and (d) omit
constants and logarithmic corrections.}
\label{fig:spectral-limits}
\end{figure*}

\subsection{Changing the geometry while keeping the votes}

Let $Y$ be the running sum of signed steps. For the linear
predictor the slope of $\tfrac12\|Y\|_F^2-\Tr(\rho Y)$
along $A$ equals the prediction error. The verified sign
therefore tells us which way to step. To preserve this
property when replacing the quadratic by a smooth function
$\Phi$, observe that
\[
 D_A[\Phi(Y)-\Tr(\rho Y)]=\Tr[A\nabla\Phi(Y)]-\Tr(A\rho).
\]
The prediction $h=\Tr[A H(Y)]$ now plays the role of $p$
in Sec.~\ref{sec:mechanism}. Setting $H(Y)=\nabla\Phi(Y)$
makes the slope exactly $h-\Tr(A\rho)$. A certified
underestimate still calls for a step along $A$, an
overestimate for a step along $-A$. The votes are unchanged.

We would like to use half the squared operator norm.
But along $\mathrm{diag}(1+u,1-u)$ the norm is $1+|u|$,
so even its square has a corner at $u=0$. We approach
it smoothly with the Schatten norms
$\|Y\|_{S_q}=(\Tr|Y|^q)^{1/q}$, taking
\begin{equation}
 H(Y)=\nabla\Phi(Y),\qquad \Phi(Y)=\tfrac12\|Y\|_{S_q}^2 .
 \label{eq:rank-readout}
\end{equation}
At $q=2$ we recover $H(Y)=Y$. For even $q>2$,
$H(0)=0$ and $H(Y)=Y^{q-1}/\|Y\|_{S_q}^{q-2}$ for $Y\ne0$.
This gives more relative weight to the largest accumulated
corrections in magnitude [Fig.~\ref{fig:rank-spectrum}(b)].

A rank-$r$ projector has squared length $r^{2/q}$.
Larger $q$ reduces this length but increases curvature.
Since $\Phi$ is $(q-1)$-smooth in the Schatten-$q$ norm
[Eq.~\eqref{eq:matrix-smooth}], the quadratic remainder for
a step $\eta s A$ is at most $C\eta^2/2$, with
$C=(q-1)r^{2/q}$. For $r=16$, raising $q$
from 2 to 8 cuts the squared length from 16 to 2 but
reduces $C$ only from 16 to 14. At $r=1024$, raising $q$
from 2 to 16 reduces $C$ from 1024 to about $35.7$.

Taking $\eta=\epsilon/(2C)$ decreases $\Phi(Y)-\Tr(\rho Y)$
by more than $\epsilon^2/(8C)$ per correction, even for
noncommuting directions (Appendix~\ref{app:spectral-rank}).
This potential starts at zero and is bounded below by
$-1/2$ since $\Tr(\rho Y)\le\|Y\|_\infty\le\|Y\|_{S_q}$.
Hence there are fewer than $4C/\epsilon^2$ corrections.
Setting $q=2\lceil\log(2r)\rceil$ keeps $r^{2/q}\le e$
and reduces the budget to $O(\epsilon^{-2}\log(2r))$.
The leading factors become
\[
 \underbrace{\frac{r}{\epsilon^2}}_{\text{records per block}}
 \ \times\
 \underbrace{\frac{\sqrt{\log(2r)}}{\epsilon}}_{\text{blocks}} .
\]
The linear factor in $r$ now comes entirely from the
variance bound. The saving concerns copies. Computing
$H(Y)$ can require more than the pairwise squared overlaps
used in the linear implementation (Appendix~\ref{app:spectral-rank}).

%% file: sections/05_limits.tex
\section{Spectral limits of adaptive reuse}
\label{sec:spectral-limits}

For a given measurement, can a family be easy one question
at a time yet become hard when each answer guides the next?
At cubic cost, a single spectral condition governs both tasks
for global Clifford records. To see where it comes from,
start with a subspace whose population enters the answer
with a small weight.

\subsection{The rank--weight tradeoff}

Compare a fidelity with half the population of an
eight-dimensional subspace [Fig.~\ref{fig:spectral-limits}(a)].
At accuracy $\epsilon<1/4$ we can estimate the latter
population to $2\epsilon$ and halve the answer. Doubling
the tolerance saves a factor of eight in the cubic bound,
just enough to pay for eight times the rank, up to logarithms.
Halving the weight again allows rank 64 at the same leading
cost.

More generally, let $A=aP$ with $P$ a rank-$r$ projector
and $0<a\le1$. For $a\le\epsilon$, returning zero suffices.
Otherwise, estimating the population to error $\epsilon/a$
by Theorem~\ref{thm:rank} gives
\begin{equation}
 N=\widetilde O\!\left(ra^3\epsilon^{-3}\log(2M)\right).
 \label{eq:weighted-cost}
\end{equation}
At $a=r^{-1/3}$ the product $ra^3$ stays at one while
$\|A\|_F=r^{1/6}$ grows. This suggests a rule for a general
spectrum. At each scale $a$ allow up to $a^{-3}$ singular
values of magnitude at least $a$. Setting $a$ equal to the
$k$th largest singular value gives $k\,s_k(A)^3\le1$,
or $s_k(A)\le k^{-1/3}$.

\subsection{From one subspace to a general spectrum}
\label{sec:decay}

To vary the decay rate, define the strong and weak Schatten
balls for fixed $2\le p<\infty$ by
\begin{align}
 \mathcal B_p&=\{A=A^\dagger:\textstyle\sum_k s_k(A)^p\le1\},\notag\\
 \mathcal W_p&=\{A=A^\dagger:s_k(A)\le k^{-1/p}\ \forall k\}.
 \label{eq:spectral-classes}
\end{align}
We have $\mathcal B_2=\mathcal F$. Since
$k\,s_k^p\le\sum_{i\le k}s_i^p$, we also have
$\mathcal B_p\subseteq\mathcal W_p$. The spectrum
$s_k=k^{-1/3}$ meets the weak bound at every scale, yet
$\sum_k s_k^3=\sum_{k=1}^d 1/k$ grows logarithmically
with $d$ and exceeds one for $d>1$.

Group the eigenvalues with magnitudes in $(a/2,a]$ into a
band, retaining their signs [Fig.~\ref{fig:spectral-limits}(b)].
For $A\in\mathcal W_p$ the band has rank at most $(2/a)^p$.
Divide the band by $a$ to obtain a contraction. Applying
Theorem~\ref{thm:rank} at accuracy $\delta/a<1$ and scaling
back gives band error $\delta$ at leading cost
\[
 \underbrace{(2/a)^p}_{\text{rank bound}}\,
 \times\,
 \underbrace{(a/\delta)^3}_{\text{precision cost}}
 =2^pa^{3-p}\delta^{-3}.
\]
At $p=3$ the rank and precision factors cancel at every
scale. For $p>3$ the smallest retained scale dominates.
For $p<3$ the sum of the weights $a^{3-p}$ stays bounded
as the cutoff decreases [Eq.~\eqref{eq:band-sum}].

Keep $J=\lceil\log_2(2/\epsilon)\rceil$ bands with
$a=1,1/2,\ldots,2^{1-J}$. The tail has operator norm at most
$2^{-J}\le\epsilon/2$, so $\delta=\epsilon/(2J)$ per band
suffices. Each band has independent records and its own
predictor and verifier. We release only the sum.

For one band, fix the analyst's randomness and the other
bands' records and random coins. These inputs are
independent of the chosen band's data. The other bands'
\emph{answers} can depend on those data through earlier sums.
Given its past replies, we can replay the other bands
from their fixed inputs and recover each new query. Its
guarantee thus applies. Taking failure probability
$\sigma/J$ per band gives joint success probability at least
$1-\sigma$ by a union bound (Appendix~\ref{app:spectral-bands}).

\subsection{Spectral decay and the query budget}
\label{sec:spectral-budget}

To see whether slower spectral decay rules out cubic cost,
we first consider the easier task of answering a fixed list.
We allow any
single-copy POVMs chosen before the queries, knowing only
the class, independently of the state and outcomes. Shared
randomness is allowed. Let $N_{\rm fix}$ and $N_{\rm ad}$
denote the minimum copy counts sufficient for all states
and, respectively, all fixed lists or all protected adaptive
strategies.

\begin{theorem}[Spectral decay and query budget]
\label{thm:spectrum}
For preassigned single-copy measurements, take success
probability $2/3$, $M\ge4$, $d=2^n\ge4$, and
$0<\epsilon\le1/8$. For fixed $2\le p<\infty$,
\begin{equation}
 N_{\rm ad}(\mathcal W_p)
 \le\widetilde O_p\!\left(
  \epsilon^{-\max\{3,p\}}\log(2M)\right).
 \label{eq:weak-upper}
\end{equation}
For $p\ge3$ and $d\ge4\lfloor(4\epsilon)^{-p}\rfloor$, let
\begin{equation}
 \Lambda_p=\epsilon^{-p}\min\{\log M,d\epsilon^{-p}\}.
 \label{eq:spectral-cost}
\end{equation}
For either $\mathcal C=\mathcal B_p$ or $\mathcal W_p$,
\begin{equation}
 N_{\rm fix}(\mathcal C)=\Theta_p(\Lambda_p),\qquad
 N_{\rm ad}(\mathcal C)=\widetilde\Theta_p(\Lambda_p).
 \label{eq:spectral-rate}
\end{equation}
Tildes here allow powers of $\log(2/\epsilon)$ only.
All upper bounds use independent global Clifford records.
\end{theorem}

\textit{One band forces the precision exponent.}
Take rank-$r$ projectors with pairwise overlaps
$\Tr(P_iP_j)<r/2$, where $r=\lfloor(4\epsilon)^{-p}\rfloor$.
Each $4\epsilon P_i$ lies in $\mathcal B_p$ since
$r(4\epsilon)^p\le1$. On the state $P_j/r$ the $j$th
expectation is $4\epsilon$ and every other one is below
$2\epsilon$. At accuracy $\epsilon$, the largest reported
answer therefore identifies $j$.

After a common random Clifford rotation of list and
state, each preassigned measurement reveals only $O(1/r)$
information about $j$ on average~\cite{huang2020}.
Decoding requires order $\log M$ information until
$\log M$ reaches the packing scale $dr$. Thus we need
$\Omega(r\min\{\log M,dr\})$ records, giving the scale
in Eq.~\eqref{eq:spectral-cost}. At saturation a uniform
estimate on a pure-state net supplies the upper bound
(Appendices~\ref{app:spectral-info} and~\ref{app:spectral-rates}).

At $p=3$ the hard observables have Frobenius norm
$4\epsilon\sqrt r$ of order $\epsilon^{-1/2}$. They fall
outside the unit ball for small $\epsilon$. The matching
cubic exponent leaves the gap on $\mathcal F$ open
[Fig.~\ref{fig:spectral-limits}(c)].

\subsection{A single-query criterion for \mbox{adaptive reuse at cubic cost}}
\label{sec:one-many}

The packing argument relies on a large family of projectors.
An experiment may call for just one observable per dimension
and none of those projectors. For uniform global Clifford
measurements, we can test the limits of the archive using
that observable alone. We look for two states that give
different answers but nearly indistinguishable records.

\textit{A test on the first qubit.}
For the two preparations in Sec.~\ref{sec:coherence-search}, let $d=2r$
and let $P=(I+Z_1)/2$ project onto first-qubit outcome zero.
The states
\[
 \rho_0=I/d,\qquad \rho_1=P/r=(I+Z_1)/d
\]
give this outcome with probabilities $1/2$ and $1$.
On two fresh copies, decide $\rho_1$ if both direct
measurements give zero, and $\rho_0$ otherwise. The error
is $1/4$ under $\rho_0$ and zero under $\rho_1$.

In a global Clifford basis the outcome $b$ is uniform for
$\rho_0$. For $\rho_1$ its conditional probability is
\[
 \frac{1+\langle b|U Z_1 U^\dagger|b\rangle}{d}.
\]
A uniform Clifford maps $Z_1$ uniformly onto the $d^2-1$
nonidentity Pauli strings up to sign. Only $d-1$ are diagonal.
The others have zero diagonal, giving identical outcome
distributions for both states. An informative basis occurs with
probability $(d-1)/(d^2-1)=1/(d+1)$.

Let $E$ be the event that at least one of the $N$ strings
is diagonal. Its probability is at most $N/(d+1)$ under
either hypothesis. On $E^c$ the record laws coincide, so
with equal priors the best success probability is $1/2$.
Even granting perfect success on $E$, we obtain
\[
 \Pr(\mathrm{success})\le\tfrac12\Pr(E^c)+\Pr(E)
 \le\tfrac12+\frac{N}{2(d+1)}.
\]
Reaching $2/3$ requires $N\ge(d+1)/3$.

\textit{The rank--weight tradeoff revisited.}
Weighting $P$ by $a\in(0,1]$ changes the two answers to
$a/2$ and $a$. At error $\epsilon=a/8$ they remain
distinguishable. The record laws stay the same. Hence
even this one query needs $\Omega(r)$ records. For a family
of such queries to admit a uniform cubic bound we must have
\[
 \underbrace{\frac{2r+1}{3}}_{\text{binary decision}}
 \ \le\ N\ \le\
 \underbrace{C a^{-3}[\log(16/a)]^c}_{\text{cubic budget at error }a/8}.
\]
Here $C$ and $c$ are independent of $r$ and $a$.
Multiplying by $a^3$ recovers the product $ra^3$ in
Eq.~\eqref{eq:weighted-cost}. There it measured the cost
of prediction. Here it must stay bounded up to logarithms
because the measurements rarely distinguish the two states.

For $a=r^{-1/p}$ the query lies in $\mathcal B_p$ and the
lower bound is $\Omega(\epsilon^{-p})$. Conversely, for $M$
adaptive queries of this rank and weight, estimating each
population to error $1/8$ using Theorem~\ref{thm:rank} takes
$\widetilde O(r\log(2M))$ copies in total.

\textit{Removing the identity component.}
A literal count of large singular values fails for $A=I$.
All $d$ singular values equal one, yet the answer costs no records. Even
$0.9I+0.1|\psi\rangle\langle\psi|$ has full rank while the
only unknown is a fidelity. Comparing a state with $I/d$
automatically removes the known contribution. Write
\[
 A^\circ=A-\frac{\Tr A}{d}I,\qquad
 \Tr(\rho A)=\frac{\Tr A}{d}+\Tr(\rho A^\circ).
\]

Suppose $k$ eigenvalues of $A^\circ$ have magnitude at
least $a>0$. At least half share a sign. Let $P$ project
onto the span of these same-sign eigenvectors, of rank
$r\ge k/2$. The state $P/r$ averages their eigenvalues, so
its answer to $A$ differs from that for $I/d$ by at least
$a$. The signs prevent cancellation. Crucially, $P$ is used
only to prepare the second state. The analyst asks just
$A$, even if the class contains no projectors.

This test limits the rank at each scale, the same quantity
that determines the cost of a band. A fixed query can have
its own success event. For adaptive queries, one event must
cover all answers along the realized path.
\par\pagebreak[1]
\begin{samepage}
\begin{theorem}[One question and adaptive reuse]
\label{thm:one-many}
Consider any family of Hermitian query classes $\mathcal C_d$
with $\|A\|_\infty\le1$, using independent uniform global Clifford
measurements before queries. At success probability $2/3$, the
following statements are equivalent, uniformly in $d=2^n$ and
$0<\epsilon\le1/8$.
\begin{enumerate}
\item For each $d,\epsilon$, one measurement plan and one
answering rule, both chosen before the query is known,
suffice with $\widetilde O(\epsilon^{-3})$ copies for every
state and every fixed query. The success event may depend
on the state and the query.
\item There exist constants $C,c\ge0$ such that, for every
$A\in\mathcal C_d$ and $1\le k\le d$,
\begin{equation}
 k\,s_k(A^\circ)^3\le C[\log(2k)]^c .
 \label{eq:envelope}
\end{equation}
\item For every $M\ge1$, a protected mechanism answers $M$
adaptive queries jointly using
$\widetilde O(\epsilon^{-3}\log(2M))$ copies.
\end{enumerate}
The hidden logarithms involve only $2/\epsilon$. Constants may
depend on the family. For families closed under Clifford conjugation,
the same equivalence holds when optimizing over all preassigned
single-copy measurements chosen before seeing any query, as
in Sec.~\ref{sec:spectral-budget}.
\end{theorem}
\end{samepage}

\textit{One question forces spectral decay.}
Take $b=s_k(A^\circ)>0$ and use the same-sign subspace
at scale $a=b$. For the uniform state on that subspace,
the single-record Kullback--Leibler divergence relative
to the law for $I/d$ is at most $1/r\le2/k$. Error
$b/16$ distinguishes the states. Success probability
$2/3$ requires total variation distance at least $1/3$,
hence divergence at least $2/9$ by Pinsker's inequality.
Divergence adds over copies, so $N\ge k/9$
[Eq.~\eqref{eq:one-query-lower}]. The cubic upper
bound at that error is at most a constant times
$b^{-3}$ times logarithms in $2/b$. If $b\le k^{-1/3}$,
then $kb^3\le1$ already. Otherwise $\log(2/b)=O(\log(2k))$.
In both cases we obtain Eq.~\eqref{eq:envelope}.

\textit{Spectral decay permits adaptive reuse.}
Centering can double the operator norm. Since
$\|A^\circ\|_\infty\le2$, apply the band construction to
$A^\circ/2$ at error $\epsilon/2$, double the answer and
restore $\Tr(A)/d$.
Equation~\eqref{eq:envelope} bounds each band rank by the
$p=3$ estimate times logarithmic factors. In particular, those bounds depend only on the class
and the scale. We can allocate records to all bands before
seeing any questions, even though the subspaces within a
band may change after every answer.
Taking $M=1$ closes the argument.
Appendix~\ref{app:envelope-upper} derives the band budgets.
Appendix~\ref{app:spectral-envelope} proves necessity, including
the extension to Clifford-invariant families.

\textit{The role of the measurements.} For the class $\{tZ_1:|t|\le1\}$, measuring the first qubit directly
allows one estimate to answer all of them. The centered
singular values of $Z_1$ are all one, so this same class
fails the cubic criterion for global Clifford records.

Recall the coherence search of Sec.~\ref{sec:archive-access}.
Selection can invalidate the estimate along a direction
even when that direction belongs to the allowed class.
Theorem~\ref{thm:one-many} concerns what the records make possible.
The single-query guarantee supplies a bound on the spectrum.
We use that bound to construct a new answering rule.

\textit{Beyond cubic cost.}
For any fixed finite $\gamma\ge3$, the same equivalence
holds with $\epsilon^{-3}$ replaced by $\epsilon^{-\gamma}$
and $k\,s_k(A^\circ)^3$ by $k\,s_k(A^\circ)^\gamma$
(Appendices~\ref{app:envelope-upper} and~\ref{app:spectral-envelope}).
For $2\le\gamma<3$ the construction still pays the cubic
cost on the largest retained scale. Extending the equivalence
below three remains open.

% Float for Sec. VII.
\begin{figure*}[t]
\centering
\includegraphics[width=.98\textwidth]{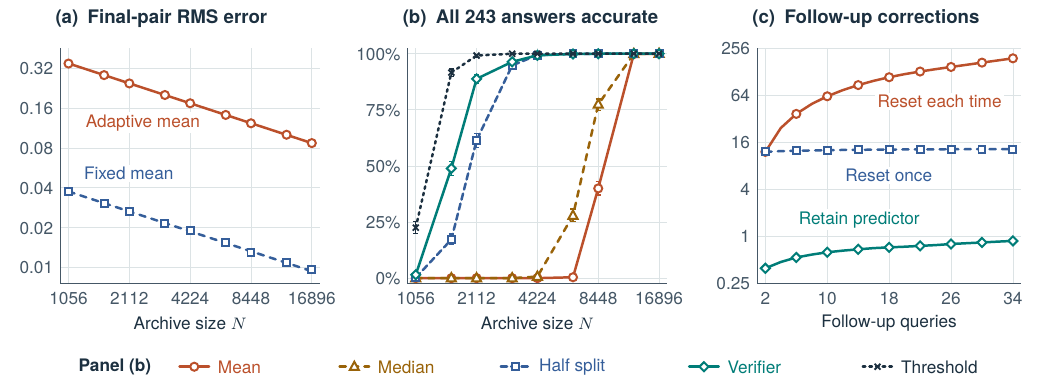}
\caption{\textbf{Selecting a direction and reusing a predictor.}
(a) Root-mean-square (RMS) error over the two contrasts on a
diagonal state. Curves give the exact RMS errors for empirical means
from Eq.~\eqref{eq:pair-exact}. Points are simulations.
(b) On a state with a nonzero coherence, success requires
all 243 errors to be at most $0.1$. Each method selects $W$ from
its own answers. The median uses ordinary block means. The half
split reserves half the records for the final pair. Thresholding
sets empirical means of magnitude at most $3\epsilon/4$ to zero.
Whiskers give pointwise 95\% Wilson intervals, often smaller than
the symbols. (c) Mean cumulative corrections during an extended
scan of the selected plane at $N=4224$. The three runs share the
prefix and differ only in when they clear the predictor. Each point
uses 1000 trials. The verifier uses exploratory parameters outside
the sufficient conditions of Theorem~\ref{thm:clifford}.}
\label{fig:coherence}
\end{figure*}

\subsection{When the copy cost saturates}
\label{sec:query-saturation}

Now fix the accuracy and confidence and let $M$ grow.
For the Frobenius ball, $O(n)$ copies suffice for $2^n$
adaptive questions. Some fixed lists of $2^n$ stabilizer
fidelities already need $\Omega(n)$ copies. The two classes
differ in how long this logarithmic growth in $M$ persists.

\begin{corollary}[Copy cost at fixed accuracy]
\label{cor:query-scaling}
Let $n\ge2$, $M\ge4$, and fix $0<\epsilon\le1/4$ and
$0<\sigma\le1/3$ as constants. For preassigned single-copy
POVMs as in Sec.~\ref{sec:spectral-budget} and each task
$i\in\{\mathrm{fix},\mathrm{ad}\}$,
\begin{align}
 N_i(\mathcal F)&=\Theta\!\bigl(\min\{\log M,2^n\}\bigr),\notag\\
 N_i(\mathcal S)&=\Theta\!\bigl(\min\{\log M,n^2\}\bigr),
 \label{eq:query-scaling}
\end{align}
where $\mathcal F$ is the class in Eq.~\eqref{eq:observable-normalization}
and $\mathcal S$ consists of all pure stabilizer projectors. Repetitions
are allowed. Both upper bounds use global Clifford records.
\end{corollary}

\begin{proof}
An adaptive analyst can ignore the answers, so
$N_{\rm fix}\le N_{\rm ad}$. The information bound in
Appendix~\ref{app:fano-lower} applied to the packings in
Appendix~\ref{app:query-scaling} gives the fixed-list lower
bounds. For the adaptive upper bounds, take the smaller
of the archive in Theorem~\ref{thm:clifford} and one
that gives simultaneous accuracy on the entire class
(Appendix~\ref{app:query-scaling}).
\end{proof}

For each class the two worst-case costs agree up to
constants. Once the archive covers the entire class, the
cost stops growing at order $n^2$ for stabilizer fidelities
and $2^n$ for the Frobenius ball [Fig.~\ref{fig:spectral-limits}(d)].
Two estimators using the same archive can nevertheless
respond quite differently to the same adaptive strategy.

%% file: sections/06_numerics.tex
\section{An adaptive search for coherence}
\label{sec:numerics}

We simulate a four-qubit search to separate three effects.
Selection can amplify noise, the chosen direction can reveal
a genuine coherence, and a correction can help answer later
questions. We study one analyst at tolerance $\epsilon=0.1$.
The verifier uses $m=33$ and $e_0=4$ in
Algorithms~\ref{alg:prediction} and~\ref{alg:tail-test}, outside
the sufficient conditions of Theorem~\ref{thm:clifford}.
The comparisons are specific to this search.

\subsection{Noise along the selected direction}

The analyst asks for the population of $|0\rangle$, using
$P_0=|0\rangle\langle0|$, and for all 240 Frobenius-orthonormal
coherence components $B_j$. From the reported coherence vector $a$,
the analyst selects the direction $W$ of largest apparent coherence
and probes it with two contrasts,
\begin{equation}
 W=\sum_j w_j B_j,\quad w=\frac{a}{\|a\|_2},\quad
 O_\pm=\frac{P_0\pm W}{\sqrt2}.
 \label{eq:contrast}
\end{equation}
If $a=0$, set $W=B_1$. Each method selects $W$ from its
own answers. The contrasts are orthogonal with unit Frobenius
norm. An error in the population can mask a coherence error
in one contrast only by reinforcing it in the other.
This adapts the classical selection argument~\cite{dwork2015stoc}
to global Clifford records. Reference~\cite{huang2026} studies
a majority-based attack on local Pauli shadows.

First take a diagonal state with population $1/2$ in
$|0\rangle$ and the remaining weight uniform. Both contrasts
have expectation $1/(2\sqrt2)$ for every direction. Yet
the empirical means differ by $\sqrt2\|a\|_2$ after selection.
At $N=4224$, the root-mean-square error over the two contrasts
rises from $0.019$ for fixed $W=B_1$ to $0.174$ for the
selected $W$ [Fig.~\ref{fig:coherence}(a)]. These values follow
from Eq.~\eqref{eq:pair-exact} without assuming independent
errors across observables.

\subsection{True coherence along the selected direction}

Two methods can achieve almost identical rates of joint
accuracy yet lead the analyst to very different signals.
We transfer weight $0.2$ from the uniform mixture on the
other 15 basis states to $(|1\rangle+|2\rangle)/\sqrt2$.
Let $\mu_j=\Tr(\rho B_j)$. For empirical means,
$w^\top e$ measures the error along the chosen direction
(Sec.~\ref{sec:archive-access}).
The signal in that direction is another projection,
\[
 \Tr(\rho W)=w^\top\mu=\|\mu\|_2\cos\theta ,
\]
where $\theta$ is the angle between $w$ and $\mu$.
An accurate estimate along a nearly perpendicular direction
can miss most of the coherence. We evaluate each $W$ on
the simulated state, which the analyst never sees.
Only the real coherence between $|1\rangle$ and $|2\rangle$
is nonzero, so $\|\mu\|_2=0.2/\sqrt2$.

At $N=4224$, the half split answered all 243 questions
accurately in 994 of 1000 trials. The linear verifier did
so in 993 [Fig.~\ref{fig:coherence}(b)]. Yet the mean true coherence
found by the split was $0.053$, compared with $0.135$ for
the verifier. The split uses the known timing of the
selection to reserve independent data for the follow-ups.
Only half the records then guide the choice of direction.

On this sparse state, setting empirical means of magnitude
at most $3\epsilon/4$ to zero gave 1000 successful trials
and a mean signal of $0.141$, close to the maximum.
The unmodified empirical mean and the ordinary median
of means each answered the first 241 questions accurately
in every trial. With the follow-ups included, the mean
succeeded in none and the median in seven.

Increasing the weight to $0.5$ on the same pair gave
joint success rates of $86.8\%$ for the verifier, $99.3\%$
for the split and $92.2\%$ for thresholding
(Table~\ref{tab:coherence-controls}). In 105 of the verifier's
132 failed trials, an error already exceeded the tolerance
before the two follow-ups.

\subsection{Reusing corrections across related questions}

By the time the analyst selects $W$, the linear predictor
already assigns it a value. The first 241 observables are
orthonormal, so a correction to one leaves the others
unchanged. Hence $\Tr(HW)=w^\top a$ after the scan of
the individual coherences. This gives us a prediction for
every direction in the plane of $P_0$ and $W$. Each new
prediction must still pass verification.

To measure how much this starting point helps, we return
to weight $0.2$ and probe 34 directions in that plane,
starting with $O_\pm$. Three runs share the records, first
241 answers, selected plane and tester state at that point.
They differ only in when they clear $H$.

Retaining $H$ required an average of $0.88$ additional
corrections over the entire scan. Clearing it once before
the scan raised this count to $13.17$, and clearing it before
every follow-up raised it to $191.14$
[Fig.~\ref{fig:coherence}(c)]. The corresponding fractions of
trials accurate on all 275 answers were $94.0\%$, $77.5\%$
and $41.9\%$. All three runs used the same $4224$ records.

By Eq.~\eqref{eq:learned-expansion}, a correction along
one direction changes the prediction for every overlapping
direction. Clearing the predictor erases that contribution.
The predictor may then need many more corrections to
relearn the same two components
(Appendix~\ref{app:reuse-scan}).

%% file: sections/07_discussion.tex
\section{Discussion and outlook}
\label{sec:limits}

\begin{table*}[t]
\caption{Classical resources for the linear predictor, including retries.
All three implementations use $N=tm$ Clifford measurements before the
first question and require no further quantum access. Costs count exact
arithmetic operations and ideal noise draws. For the implicit predictor
$C_s,C_G$ are the costs of a score and a query inner product, and
$S_O$ is the number of bits per stored query.}
\label{tab:resources}
\centering
\begin{ruledtabular}
\small
\begin{tabular}{@{}lll@{}}
Implementation & Storage & Worst-case online cost per query \\ \hline
Raw records, implicit $H$ & $O(Nn^2+KS_O)$ bits and $O(m+K)$ words
& $O(NC_s+KC_G+Km)$ \\
Dense blocks, fixed step & $O(md^2+d^2+m)$ numbers
& $O(md^2+(m+K)\log(m+1))$\\
Dense blocks, scaled step & $O(md^2+d^2+m)$ numbers
& $O(md^2+(m+\epsilon^{-1})\log(m+1))$\\
\end{tabular}
\end{ruledtabular}
\end{table*}

An answer to a scientific question often serves two
purposes. It tells us about the system under study and
helps us decide what to ask next. In the weak-signal
example of Sec.~\ref{sec:numerics}, the split and the verifier
gave nearly identical rates of joint accuracy, yet the
directions selected from their answers differed markedly
in how closely they aligned with the true coherence.

The question the analyst chooses also guides the predictor.
It supplies a direction along which a verified correction
improves the prediction. This one step can help answer many
later questions [Fig.~\ref{fig:coherence}(c)]. How often the
predictor needs to change depends on the geometry of those
directions. For a rank-$r$ projector, changing that geometry
removes a factor of order $\sqrt r$ from the copy bound,
up to logarithms, with no change to the measurements.

The same rank dependence tells us how far the measurements
can take us. If the centered spectrum carries too many
directions of appreciable weight, even one question can
exceed the cubic budget for global Clifford records.
Conversely, the rank limits imposed by the single-question
tests let us build a protected predictor for every band.
In this sense, the freedom to follow up costs a logarithmic
factor in our bound and leaves the admissible class
unchanged (Theorem~\ref{thm:one-many}).

At fixed accuracy and confidence, how can $O(n)$ global
Clifford records suffice for $2^n$ adaptive questions when
estimating just the first-qubit probability can require
exponentially many? The linear bound applies
to the Frobenius unit ball (Corollary~\ref{cor:query-scaling}).
The projector $P$ for first-qubit outcome zero has
Frobenius norm $\sqrt{d/2}$. Rescaling $P$ to fit the ball
also rescales the tolerance. To recover the probability
to error $\epsilon$, we must estimate the normalized
observable to error $\epsilon/\sqrt{d/2}$, which shrinks
exponentially with $n$.

Now keep both the class and the precision fixed. For an error
tolerance of $1/32$ or less and success probability $2/3$,
a number of copies linear in $n$ still suffices for $2^n$
adaptive questions in the ball. Simultaneous accuracy
over that same ball requires exponentially many copies
even with collective measurements
(Appendix~\ref{app:uniform-public}).

If we are free to ask any question in the ball and to
change direction after every answer, why is this so much
less demanding than knowing all the answers at once?

The analyst sees only the answers we release. For
each strategy, the probability guarantee covers all
answers along the path actually taken. The success event
can differ from one strategy to another
[Eq.~\eqref{eq:adaptive-quantifiers}]. Simultaneous accuracy
requires that on a single event the error stay within
tolerance for every observable in the ball, even those
never queried. The challenge for adaptive prediction is
to keep earlier answers from steering the analyst toward
just those directions where the records are misleading.

\textit{Resources and limitations.}
All quantum measurements here precede the first
question. For a specified collection of observables,
collective measurements give dimension-independent bounds
quadratic in inverse accuracy and polylogarithmic in
the collection size~\cite{jeronimo2026,grewal2026shadow}.
Online shadow tomography allows quantum access during
the interaction~\cite{chenonline2026}. Chen, Gong, and
Zhou~\cite{chengongzhou2026} characterize the cost of estimating a
specified collection at high precision with few-copy
measurements.

\input{sections/06_computation}

For $2^{20}$ questions, error $0.1$ and joint success
probability at least $95\%$, our conservative calibration
gives a sufficient sample size of about 146 billion copies
[Eq.~\eqref{eq:ver-block-count}]. Here the need to control
the verification noise sets the number of blocks. The simulations
probe a specific search well below this sufficient sample size.

Prior knowledge of the questions may also help. Projecting
the state onto the span of the queries preserves all their
expectation values. The linear predictor stays in this span,
so Eq.~\eqref{eq:potential-decrease} holds with the projected
state as the target even if we identify the span only in
hindsight. If we know a small span in advance, we can
also tailor the measurements to it. One possibility is to
look for local or shallow circuits that keep the score
variance low enough for adaptive reuse (Appendix~\ref{app:general-hilbert}).

\textit{The precision cost of adaptivity.}
On the Frobenius unit ball, fixed lists admit quadratic
dependence on inverse accuracy, whereas our adaptive
upper bound is cubic. The lower bounds in
Appendices~\ref{app:fano-lower} and~\ref{app:confidence-lower}
already require quadratic dependence for suitable fixed
lists and even for a single question at high confidence.
Theorem~\ref{thm:spectrum} gives matching exponents for
Schatten classes with $p\ge 3$ in sufficiently high
dimension. This leaves the gap on the unit ball open
because the weighted projectors that force cubic cost
have growing Frobenius norms as the tolerance decreases.
Can we recover quadratic dependence on the unit ball
while retaining logarithmic growth in the number of
adaptive questions?

More generally, does the equivalence between fixed and
adaptive questions in Sec.~\ref{sec:one-many} persist for
precision exponents $2\le\gamma<3$?

\textit{One more question.}
We began with ten small errors that added up to an
apparent coherence where none existed. Now suppose every
reported coherence is zero. How much coherence could we
have missed?

On the same four qubits, put half the population in
$|0\rangle$ and distribute the other half equally over
$|1\rangle,\ldots,|15\rangle$. Prepare the latter half
either as an incoherent mixture or as an equal superposition
with a common phase. In the superposition case, each of the
105 real coherences among these fifteen levels is only
$\sqrt{2}/30\simeq0.047$. At $\epsilon=0.1$ this is below
the margin for a correction. In the search of Sec.~\ref{sec:numerics}, the linear
predictor starts each component at zero. On the event of
reliable checks it must therefore return zero for all 240
components in \emph{both} preparations
(Appendix~\ref{app:collective-coherence}).

The 240 answers alone cannot distinguish the two preparations.
A colleague now suggests that the fifteen amplitudes might share
a common phase. To test this hypothesis, we use our last query
to ask for the normalized sum
\[
 W_*=\frac{1}{\sqrt{105}}\sum_{1\le x<y\le15} O_{xy}.
\]
This observable has unit Frobenius norm. Its expectation
is zero for the mixture and $\tfrac12\sqrt{14/15}\simeq0.483$
for the coherent preparation.
Combining the 105 reported values gives zero in both cases.
When asked about $W_*$, the predictor checks the sum against the
same records and must correct its zero prediction for the coherent
state. The gap exceeds $2\epsilon$, so one accurate answer
distinguishes the preparations. The records retain a signal
that the individual answers conceal.

In the first search the errors added up. Here the
signal adds up. We can decide to study coherence when
we design the experiment. The idea of which components
to combine may come years later.

An experiment may have ended, yet the course of the
investigation can remain open.

%% file: sections/06_computation.tex
\phantomsection\label{sec:computation}%
The linear predictor stores corrections and computes
overlaps. For sums of polynomially many stabilizer
projectors, each query takes time polynomial in $n$,
$1/\epsilon$, $\log(2M)$ and $\log(1/\sigma)$
(Appendix~\ref{app:implementation}). For dense observables,
averaging the snapshots in each block in advance reduces
the online cost, including retries (Table~\ref{tab:resources} and
Proposition~\ref{thm:dense-online}). The nonlinear
predictor generally needs more than pairwise squared
overlaps.

%% file: sections/09_acknowledgments.tex
\begin{samepage}
\begin{acknowledgments}
Y.~W. acknowledges support from the National Natural Science
Foundation of China (Grant Nos.~42330707 and 42530108).
K.~L. acknowledges support from the National Natural Science
Foundation of China (Grant No.~62571343), the Guangdong
Provincial Quantum Science Strategic Initiative
(Grant No.~GDZX2503005), and the Guangdong Basic and Applied
Basic Research Foundation (Grant No.~2026A1515011661).
\end{acknowledgments}
\end{samepage}

%% file: appendix_guide.tex
\section*{Guide to the proofs}
\begingroup
\setlength{\parindent}{0pt}
\newcommand{\dest}[1]{\hyperref[#1]{\ref*{#1}}}
\newcommand{\entry}[3]{\dest{#1} & \hyperref[#1]{#2} & #3 & \hyperref[#1]{\pageref*{#1}}\\[1pt]}
\newcommand{\blocktitle}[1]{\par\medskip\textbf{#1}\par\smallskip}
\small
\renewcommand{\arraystretch}{1.05}
\begin{tabular*}{\textwidth}{@{\extracolsep{\fill}}lllr@{}}
\toprule
Appendix & Derivation & Main text & Page\\
\midrule
\entry{app:quantum-moments}{Mean, variance and sharpness for a single record}{Eq.~\eqref{eq:score-guarantee}}
\addlinespace[4pt]
\entry{app:general-hilbert}{Finite-variance prediction theorem}{Theorem~\ref{thm:clifford}}
\entry{app:ver-mechanism}{Parameter choices and numerical calibration}{Theorem~\ref{thm:clifford}}
 & \quad\hyperref[alg:prediction]{Algorithms~\ref*{alg:prediction} and~\ref*{alg:tail-test} for Clifford records} & Fig.~\ref{fig:adaptive_mechanism} & \hyperref[alg:prediction]{\pageref*{alg:prediction}}\\[1pt]
\entry{app:ver-privacy}{Privacy of the comparison transcript}{Sec.~\ref{sec:verification-intuition}}
\entry{app:ver-population}{From stored votes to fresh-block probabilities}{Sec.~\ref{sec:verification-intuition}}
\entry{app:ver-potential}{Certified corrections and termination}{Theorem~\ref{thm:clifford}}
\entry{app:reference-l2}{Why the variance under the observation law matters}{Sec.~\ref{sec:block-means}}
\addlinespace[4pt]
\entry{app:stable-median-alternative}{Stable medians for short interactions}{Eq.~\eqref{eq:median-alternative-main}}
\entry{app:implicit}{Implicit prediction and stabilizer overlaps}{Table~\ref{tab:resources}}
\entry{app:preaggregation}{Dense blocks and scaled updates}{Table~\ref{tab:resources}}
\addlinespace[4pt]
\entry{app:spectral-rank}{Low rank and the curvature of the predictor}{Theorem~\ref{thm:rank}}
\entry{app:spectral-bands}{Upper bound from independent spectral bands}{Theorem~\ref{thm:spectrum}}
\entry{app:envelope-upper}{Sufficiency of the centered spectral bound}{Theorem~\ref{thm:one-many}}
\addlinespace[4pt]
\entry{app:spectral-info}{Information per copy and subspace packing}{Theorem~\ref{thm:spectrum}}
\entry{app:fano-lower}{Rank-one lower bound with explicit constants}{Corollary~\ref{cor:query-scaling}}
\entry{app:query-scaling}{Saturation for the Frobenius ball and stabilizer fidelities}{Corollary~\ref{cor:query-scaling}}
\entry{app:spectral-rates}{Fixed lists, finite dimension and matching rates}{Theorem~\ref{thm:spectrum}}
\entry{app:spectral-envelope}{Necessity of the spectral bound from one question}{Theorem~\ref{thm:one-many}}
\entry{app:confidence-lower}{Confidence for a single question}{Sec.~\ref{sec:limits}}
\entry{app:uniform-public}{Simultaneous accuracy and state reconstruction}{Sec.~\ref{sec:limits}}
\addlinespace[4pt]
\entry{app:aligned-errors}{Ten accurate answers and a failed follow-up}{Sec.~\ref{sec:archive-access}}
\entry{app:raw-selection}{A query constructed from the raw records}{Sec.~\ref{sec:archive-access}}
\entry{app:contrast-errors}{Exact error along the selected direction}{Fig.~\ref{fig:coherence}(a)}
\entry{app:numerics}{Four-qubit simulation and controls}{Fig.~\ref{fig:coherence}(b)}
\entry{app:reuse-scan}{Reusing corrections in the selected plane}{Fig.~\ref{fig:coherence}(c)}
\entry{app:collective-coherence}{A coherent sum after 240 zero answers}{Sec.~\ref{sec:limits}}
\bottomrule
\end{tabular*}

\blocktitle{Three routes through the proofs}
\begin{tabular*}{\textwidth}{@{\extracolsep{\fill}}ll@{}}
$\dest{app:quantum-moments}\longrightarrow\dest{app:verification}\longrightarrow\dest{app:spectral-rank}\longrightarrow\dest{app:spectral-bands}\longrightarrow\dest{app:envelope-upper}$
 & Certified updates control each spectral band (Theorem~\ref{thm:one-many}, sufficiency).\\[3pt]
$\dest{app:quantum-moments}\longrightarrow\dest{app:spectral-envelope}$
 & A single question forces spectral decay (Theorem~\ref{thm:one-many}, necessity).\\[3pt]
$\dest{app:aligned-errors}\longrightarrow\dest{app:contrast-errors}\longrightarrow\dest{app:numerics}\longrightarrow\dest{app:collective-coherence}$
 & Small errors can mimic coherence, and small coherences can add up to a large signal.
\end{tabular*}

\blocktitle{Notation across sections}
\begin{tabular*}{\textwidth}{@{\extracolsep{\fill}}ll@{}}
\toprule
Symbols & Meaning\\
\midrule
$d=2^n,\ \rho,\ \mathcal D$ & Dimension, unknown state and archive of $N$ independent records\\
$M,\epsilon,\sigma$ & Query budget, additive error and upper bound on the probability of any failure\\
$S_k,\ \bar S_b,\ y_b$ & Snapshot, average snapshot in block $b$ and its score for the current query\\
$\mu,\ p,\ a_\ell$ & True expectation, internal prediction and released answer to question $\ell$\\
$q_s,\ \widehat q_s$ & Vote probability on a fresh block and fraction on the stored blocks for sign $s$\\
$t,m,K,Q$ & Records per block, blocks, high-comparison cap and test cap (Appendix~\ref{app:ver-mechanism})\\
$H,\ Y,\ q$ & Predictor, accumulated steps and Schatten exponent for the nonlinear update\\
$r,a,\ p$ (Sec.~\ref{sec:spectral-limits}) & Subspace rank, spectral weight and decay exponent for a query class\\
$A^\circ,\ s_k(A^\circ)$ & Traceless part of $A$ and its $k$th largest singular value\\
\bottomrule
\end{tabular*}
\endgroup

%% file: appendix_scores.tex
\section{Mean and variance of a shadow score}
\label{app:quantum-moments}
\proofroute
{We prove Eq.~\eqref{eq:score-guarantee}, the statistical input to Theorems~\ref{thm:clifford} and~\ref{thm:rank}.}
{Weight the design by the Born probability. The mean then uses two copies of the projector and the variance uses three.}

Let $\xi$ be a probability distribution on rank-one projectors $P$ in
$\mathbb C^d$.  A projective two-design obeys
\begin{equation}
 \mathbb E_{\xi} P=\frac{I}{d},\qquad
 \mathbb E_{\xi} P^{\otimes2}=\frac{I+F}{d(d+1)},
 \label{eq:design-two}
\end{equation}
where $F$ interchanges the two tensor factors.  It defines the POVM
$dP\,d\xi(P)$.  The record distribution for a state $\rho$ has density
\begin{equation}
 w_\rho(P):=\frac{dp_\rho}{d\xi}(P)=d\operatorname{Tr}(\rho P).
 \label{eq:likelihood-quantum}
\end{equation}
Thus $\xi$ is precisely the record law for the maximally mixed state.
Redundant records, such as a Clifford unitary together with its measurement
outcome, give the same formulas after replacing $P$ by the associated
stabilizer projector.  Uniform multiqubit Clifford measurements induce a
projective three-design~\cite{zhu2017}; the following calculation therefore
applies to the standard global Clifford shadow~\cite{huang2020}.

For a Hermitian observable $O$, define
\begin{equation}
 z_O(P)=(d+1)\operatorname{Tr}(OP)-\operatorname{Tr}O,
 \qquad
 O_0=O-\frac{\operatorname{Tr}O}{d}I.
 \label{eq:score-definition-appendix}
\end{equation}

\begin{lemma}[Exact moments and sharp uniform variance]
\label{lem:sharp-quantum-variance}
For a projective two-design,
\begin{equation}
 \mathbb E_{p_\rho}z_O=\operatorname{Tr}(\rho O).
 \label{eq:score-unbiased}
\end{equation}
If $\xi$ is a projective three-design, put
$c_d=(d+1)/(d+2)$, $a=\operatorname{Tr}(\rho O_0)$, and
$u=\operatorname{Tr}(\rho O_0^2)$.  Then
\begin{equation}
 \operatorname{Var}_{p_\rho}z_O
 =c_d\bigl[\operatorname{Tr}(O_0^2)+2u\bigr]-a^2
 \le 2c_d\operatorname{Tr}(O_0^2)
 \le 2\|O\|_F^2.
 \label{eq:sharp-variance}
\end{equation}
For every $d\ge2$, the constant $2c_d$ in the first variance inequality
is attained by an observable of unit Frobenius norm and a quantum state.
\end{lemma}

\begin{proof}
Contracting Eq.~\eqref{eq:design-two} with $\rho\otimes O$ yields
\[
 \mathbb E_{\xi}\operatorname{Tr}(\rho P)\operatorname{Tr}(OP)
 =\frac{\operatorname{Tr}O+\operatorname{Tr}(\rho O)}{d(d+1)}.
\]
Multiplying by $d(d+1)$ and subtracting $\Tr O$ gives
Eq.~\eqref{eq:score-unbiased}. Since
$z_O-\Tr O/d=(d+1)\Tr(O_0P)$, we may center $O$ without
changing its score variance.

For the variance, the required third moment is
\begin{equation}
 \mathbb E_{\xi} P^{\otimes3}
 =\frac{\sum_{\pi\in S_3}V_\pi}{d(d+1)(d+2)}.
 \label{eq:design-three}
\end{equation}
Contract with $\rho\otimes O_0\otimes O_0$. Each cycle
of a permutation contributes the trace of the product
around that cycle. The identity and the swaps $(12)$
and $(13)$ all leave an $O_0$ alone, so their terms
vanish. The swap $(23)$ gives $\Tr\rho\,\Tr(O_0^2)$,
and the two three-cycles each give $\Tr(\rho O_0^2)$.
Weighting by $d\Tr(\rho P)$ and including the score
factor $(d+1)^2$ leaves the coefficient
$d(d+1)^2/[d(d+1)(d+2)]=c_d$. Consequently
\[
 \mathbb E_{p_\rho}\bigl[(d+1)\operatorname{Tr}(O_0P)\bigr]^2
 =c_d\bigl[\operatorname{Tr}(O_0^2)+2u\bigr].
\]
Subtracting the squared mean gives the equality in
Eq.~\eqref{eq:sharp-variance}.

The squared mean contributes the term $-a^2$. Keeping it allows us
to bound $2u-a^2$ by the spectral spread of $O_0$ and obtain the
constant used to calibrate a measurement block.
If $O_0=0$, the score is constant.
Otherwise let $\lambda_-$ and $\lambda_+$ be its smallest and largest
eigenvalues.  They are distinct, and every eigenvalue $\lambda$ satisfies
$(\lambda-\lambda_-)(\lambda-\lambda_+)\leq0$, or
\[
 \lambda^2\le(\lambda_++\lambda_-)\lambda-\lambda_+\lambda_-.
\]
Taking its expectation in $\rho$ and completing a square gives
\begin{align*}
 2u-a^2
 &\le \lambda_+^2+\lambda_-^2
       -\bigl(a-\lambda_+-\lambda_-\bigr)^2\\
 &\le \operatorname{Tr}(O_0^2).
\end{align*}
As $0<c_d<1$,
\begin{align*}
 c_d\operatorname{Tr}(O_0^2)+2c_du-a^2
 &=c_d\operatorname{Tr}(O_0^2)+c_d(2u-a^2)\\
 &\quad -(1-c_d)a^2\\
 &\le2c_d\operatorname{Tr}(O_0^2).
\end{align*}
To see sharpness, choose orthonormal vectors $|0\rangle,|1\rangle$ and
\[
 O_0=\frac{|0\rangle\langle0|-|1\rangle\langle1|}{\sqrt2},
 \qquad
 \rho=\frac{|0\rangle\langle0|+|1\rangle\langle1|}{2}.
\]
Then $\operatorname{Tr}(O_0^2)=1$, $a=0$, and $u=1/2$.
\end{proof}

%% file: appendix_mechanism.tex
\section{Protected prediction and proof of Theorem~\ref{thm:clifford}}
\label{app:verification}
\proofroute
{We first prove a finite-variance result, then use Lemma~\ref{lem:sharp-quantum-variance} for Clifford records.}
{Cap every run before proving privacy. Transfer each selected test to a fresh block. On the resulting event, geometric progress rules out either cap.}

\subsection{A finite-variance prediction theorem}
\label{app:general-hilbert}\label{sec:hilbert}
In the quantum application, the query $u$ is $O$, the target $\theta$ is $\rho$,
and the predictor $h$ is $H$. The two bounds $v$ and $L$ below separate
the cost of measuring a query from the cost of learning its answer.

\begin{auxthm}[Protected Hilbert prediction]
\label{thm:hilbert}
Let $\|\theta-h_0\|\le R$ in a real Hilbert space with known
center $h_0$. Suppose the observations are independent draws
from $P$. For each allowed query $\|u\|\le L$, a known score satisfies
\begin{equation}
 \E_P S_u(X)=\ip{\theta}{u}=: \mu_u,\qquad \Var_P S_u(X)\le v .
 \label{eq:general-score}
\end{equation}
Under the access conditions of Sec.~\ref{sec:main-result}
and the uniformity and measurability assumptions below, a protected mechanism answers
$M\ge1$ adaptive queries jointly with error at most $\epsilon>0$
and probability at least $1-\sigma$ ($0<\sigma<1$) using
\begin{align}
 N=O\Bigg[&\left(1+\frac v{\epsilon^2}\right)
 \sqrt{\left(1+\frac{R^2L^2}{\epsilon^2}\right)\log\frac8\sigma}\notag\\[-2pt]
 &\hspace{8mm}\times
 \log\frac{M+1+R^2L^2/\epsilon^2}{\sigma}\Bigg]
 \label{eq:hilbert-count}
\end{align}
precollected observations. For $\epsilon\ge RL$ the center alone suffices.
\end{auxthm}

In Theorem~\ref{thm:hilbert}, the variance bound holds uniformly
over the parameter and query classes under the actual observation
law $P$. The center $h_0$ is independent of the observations.
The score must be computable without knowing $\theta$.
We assume joint measurability of the supplied score map, query
rules and oracle operations. The score map need not be linear
in the query and the query family need not be closed under negation.
For instance, for $X\sim\mathcal N(\theta,I)$ in finite dimension,
$\langle X,u\rangle$ is unbounded for $u\ne0$ but its variance
is $\|u\|^2\le L^2$.

\subsection{Calibration and prediction rule}
\label{app:ver-mechanism}
The cases $R=0$, $L=0$, or $\epsilon\geq RL$ are handled by returning
$\langle h_0,u\rangle$ without collecting observations, since the error
is bounded by $\|\theta-h_0\|\|u\|\leq RL$.
Otherwise choose all parameters before collecting the $N=tm$ observations.
For $0<\epsilon<RL$ the parameters are
\begin{equation}
\begin{array}{@{}ll@{}}
\text{Records per block} & t=\max\{1,\lceil128v/\epsilon^2\rceil\}\\[2pt]
\text{High-comparison cap} & K=\lfloor4R^2L^2/\epsilon^2\rfloor+1\\[2pt]
\text{Test cap} & Q=2(M+K)
\end{array}
\label{eq:ver-discrete-parameters}
\end{equation}
and, writing $A_\sigma=\log(512/\sigma)$,
\begin{equation}
\begin{array}{@{}ll@{}}
\text{Privacy per epoch} & e_0=1/(80\sqrt{K A_\sigma})\\[2pt]
\text{Step size} & \eta=\epsilon/(2L^2).
\end{array}
\label{eq:ver-continuous-parameters}
\end{equation}
The first term below controls transfer to fresh blocks. The second controls the largest noise draw.
\begin{equation}
 m=\left\lceil\max\left\{
 2560\log\frac{8Q}{\sigma},\quad
 \frac{64}{e_0}\log\frac{2(Q+K)}{\sigma}
 \right\}\right\rceil.
 \label{eq:ver-block-count}
\end{equation}
Thus $N=tm$ observations are acquired before interaction begins.
These sufficient constants are conservative.
For the Clifford example in Sec.~\ref{sec:limits} with $M=2^{20}$,
$\epsilon=0.1$ and $\sigma=0.05$, we obtain $t=25\,600$ and
$K=401$. The two terms in Eq.~\eqref{eq:ver-block-count}
round up to $50\,258$ and $5\,684\,539$ blocks, respectively.
The noise bound thus sets $N=145\,524\,198\,400$.

For a block $z=(x_1,\ldots,x_t)$ write
\begin{equation}
 \bar z_u(z)=\frac1t\sum_{i=1}^{t}S_u(x_i).
 \label{eq:ver-block-score}
\end{equation}
All logarithms are natural.  A Laplace random variable of scale $b$
has density $e^{-|x|/b}/(2b)$.

The verifier operates in epochs.  At the start of an epoch, draw a
threshold
\begin{equation}
 T=\frac12+\operatorname{Lap}\!\left(\frac{2}{me_0}\right).
 \label{eq:ver-threshold-noise}
\end{equation}
For a submitted predicate $f:\mathcal X^t\to\{0,1\}$, compute its
frequency $\widehat P f$ among the $m$ blocks, draw an independent
\begin{equation}
 \nu\sim\operatorname{Lap}\!\left(\frac{4}{me_0}\right),
 \label{eq:ver-query-noise}
\end{equation}
and return $\mathsf{HIGH}$ if $\widehat P f+\nu\geq T$, and
$\mathsf{LOW}$ otherwise.  A $\mathsf{HIGH}$ ends the epoch.  Begin a
new epoch unless it would follow the $K$th $\mathsf{HIGH}$, in which
case the entire mechanism stops.  The mechanism also stops before a
call beyond $Q$.  Frequencies, random thresholds, and individual noises
are never released.

\textit{General prediction rule.}
Initialize $h=h_0$. For each query $u$, cache all $m$ scores
$\bar z_u(z_b)$ and repeat the following steps until release or abort.
\begin{enumerate}
 \item Compute $p=\langle h,u\rangle$ and test
 \begin{equation}
  f_+(z)=\mathbf 1\{\bar z_u(z)>p+3\epsilon/4\}.
  \label{eq:ver-positive-tail}
 \end{equation}
 If the response is $\mathsf{HIGH}$, set $h\leftarrow h+\eta u$
 and repeat the same external query.
 \item Otherwise test
 \begin{equation}
  f_-(z)=\mathbf 1\{\bar z_u(z)<p-3\epsilon/4\}.
  \label{eq:ver-negative-tail}
 \end{equation}
 If the response is $\mathsf{HIGH}$, set $h\leftarrow h-\eta u$
 and repeat the same external query.
 \item If both responses are $\mathsf{LOW}$, release $p$ and advance
 to the next external query.
\end{enumerate}
If a response would be the $K$th $\mathsf{HIGH}$, stop with a distinguished
failure symbol \emph{before} the associated update. These guards
apply on every execution, even when a comparison is inaccurate.
Algorithms~\ref{alg:prediction} and~\ref{alg:tail-test} give the
Clifford specialization with $R=L=1$, $v=2$ and $h_0=0$.

\input{algorithms}
\subsection{Privacy of the comparison transcript}
\label{app:ver-privacy}

The next subsection needs the stability of the entire transcript.
Here we bound the cost of one epoch, including its negative
comparisons, and compose that bound over at most $K$ epochs.
The shared threshold is what lets the bound depend on $K$.

We use replacement adjacency at the block level: neighboring datasets
differ in one complete block.  Each predicate frequency then has
sensitivity $\Delta=1/m$.  An epoch is an instance of AboveThreshold~\cite{dwork2014}.

The key to bounding privacy independently of the number of negative
comparisons is that all of them use the same threshold. We compare the
probability of a fixed transcript on two neighboring archives by shifting
this single threshold in the integral for its probability. This shift is
only a proof device; the mechanism itself is unchanged.

Fix the analyst's independent randomness, the transcript prefix before
the epoch, and a possible epoch transcript $\tau$ of $r$ consecutive
$\mathsf{LOW}$ responses followed by a $\mathsf{HIGH}$. These choices
fix the tested predicates along this path, even for an adaptive analyst.
Write $q_i$ and $q'_i$ for their empirical frequencies on neighboring
archives $S$ and $S'$, so $|q_i-q'_i|\leq\Delta$ for every $i$.
Let $b_T=2\Delta/e_0$ and $b_\nu=4\Delta/e_0$ be the threshold and
comparison noise scales, $g_T$ the threshold-offset density, and
$F_\nu$ and $\overline F_\nu$ the comparison-noise lower and upper
tail probabilities, respectively. With $T=1/2+z$, independence of the
comparison noises gives
\begin{align*}
 \Pr_S(\tau)=\int_{\mathbb R}&g_T(z)
 \prod_{i=1}^r F_\nu(1/2+z-q_i)\\
 &\times\overline F_\nu(1/2+z-q_{r+1})\,dz.
\end{align*}
The formula for $S'$ uses the same noise laws and replaces $q_i$ by
$q'_i$.

In that integral for $S'$, use the change of variable $z'=z+\Delta$.
For each preceding negative comparison,
\[
 1/2+z+\Delta-q'_i\geq 1/2+z-q_i.
\]
Monotonicity of $F_\nu$ implies that every such factor in the shifted
integrand is at least its counterpart on $S$. Thus none of the $r$
negative responses incurs a separate multiplicative loss.

The two remaining factors have explicit bounds. The Laplace density
and the triangle inequality give
\[
 g_T(z+\Delta)\geq e^{-\Delta/b_T}g_T(z).
\]
For the final positive comparison put $a=1/2+z-q_{r+1}$.
Its shifted threshold for $\nu$ is $a+c$, where
$c=\Delta+q_{r+1}-q'_{r+1}\in[0,2\Delta]$. For a Laplace density
$g_\nu$, the inequality $g_\nu(x+c)\geq e^{-c/b_\nu}g_\nu(x)$
implies, by integration over $x\geq a$,
\[
 \overline F_\nu(a+c)\geq e^{-c/b_\nu}\overline F_\nu(a).
\]
Combining these bounds in the integrals yields
\begin{align*}
 \Pr_{S'}(\tau)&\geq
 e^{-\Delta/b_T-2\Delta/b_\nu}\Pr_S(\tau)\\
 &=e^{-e_0}\Pr_S(\tau).
\end{align*}
The two exponents are each $e_0/2$. Interchanging the archives gives
the reverse inequality, and summing over possible transcripts gives
pure $e_0$-differential privacy for one epoch.
For a terminal all-$\mathsf{LOW}$ epoch, omit the final upper-tail factor.
For analysis, the transcript includes the last internal comparison bit
even if a guard prevents the corresponding update; the externally
released failure symbol and stopping decision are postprocessing of
this transcript.

Every nonterminal $\mathsf{HIGH}$ consumes one unit of the global
correction budget and starts a new epoch. The terminal $\mathsf{HIGH}$
starts no new epoch, so there are at most $K$ epochs, including any
final incomplete epoch. Pad any shorter run to $K$ epochs with
data-independent null outputs. The conditional privacy bound above applies
for every fixed earlier transcript. This permits adaptive composition
across epochs, rather than charging privacy separately for all $Q$
comparisons. The adaptive composition bound stated in Theorem 2.4 of
Ref.~\cite{feldman2017} gives privacy
\begin{equation}
 \left(\frac12Ke_0^2+e_0\sqrt{2K\log(1/\sigma_p)},\ \sigma_p\right)
 \label{eq:ver-composition}
\end{equation}
for any $\sigma_p>0$.  Choose $\sigma_p=\sigma/512$.  By
Eq.~\eqref{eq:ver-continuous-parameters}, the first coordinate is
\begin{equation}
 \frac{(1/20)^2}{32A_\sigma}+\frac{\sqrt2}{4}\frac1{20}
 <\frac1{20}.
 \label{eq:ver-composition-bound}
\end{equation}
The comparison transcript is therefore
$(1/20,\sigma/512)$-differentially private. Queries, predictions,
updates, stopping decisions, and released answers inherit this property
by postprocessing. The guarantee applies to this transcript, including
its comparison bits, while the blocks, scores, frequencies, and noise
values remain internal.

\subsection{Population validity of adaptive tail tests}
\label{app:ver-population}

We use stability to bound the first error below and Laplace
tails to bound the other two. All three bounds must hold on
every comparison along the realized path.

\begin{center}
\small
\begin{tabular}{@{}lr@{}}
\toprule
Contribution to a comparison & Bound\\
\midrule
Stored fraction versus fresh probability & $1/8$\\
Noise on the stored fraction & $1/16$\\
Noise on the shared threshold & $1/16$\\
\midrule
Total deviation from a test at $1/2$ & $1/4$\\
\bottomrule
\end{tabular}
\end{center}
This leaves a gap of $1/8$ on each side between the
decision limits $1/4,3/4$ and the fresh-block bounds $1/8,7/8$.

\textit{Population transfer.}
For a block statistic $f$, let $Pf$ denote its expectation under an
independent block and $\widehat P f$ its empirical mean over the stored
blocks. Theorem 4.1 of Feldman and Steinke~\cite{feldman2017} states that,
for $\alpha,\beta,\gamma\in(0,1)$, a
\begin{equation}
 \left(e_*,\frac{\alpha\beta}{16}\right)\text{-private mechanism},
 \qquad e_*=\frac12\log(1+\gamma),
 \label{eq:ver-transfer-privacy}
\end{equation}
that outputs $k$ functions $f_j:\mathcal Z\to[0,1]$ from $m$
independent observations satisfies, simultaneously for every output,
\begin{equation}
 \widehat P f_j-Pf_j
 \leq\alpha+\gamma\,\mathbb E|f_j-Pf_j|
 \label{eq:ver-transfer-inequality}
\end{equation}
with probability at least $1-\beta$, provided
$m\geq8(e_*\alpha)^{-1}\log(2k/\beta)$.  Its functions may be selected
by postprocessing the entire private transcript.  Its boundedness assumption concerns the output functions $f_j$;
the original scores may be unbounded.

The proof of this general result is in Appendix~A of
Ref.~\cite{feldman2017}. Here the observations are independent
blocks and the functions are the vote predicates. Given the
analyst's independent randomness, the comparison transcript
determines each tested query, prediction, and direction, so it
also determines the entire list of predicates. Their empirical
frequencies need never be released.

\textit{Application to the adaptive tests.}
The transfer theorem bounds one side of a deviation. Applying it
to a predicate and its complement controls both sides. Include both
for each actual test, then pad with constant functions after stopping
to give a list of exactly $2Q$ functions for the proof. Choose
\begin{gather}
 \alpha=\frac1{16},\quad\gamma=\frac18,
 \quad\beta=\frac\sigma2,\notag\\
 e_*=\frac12\log(9/8)>\frac1{20}.
 \label{eq:ver-transfer-parameters}
\end{gather}
The privacy condition follows from Eq.~\eqref{eq:ver-composition-bound}:
$\alpha\beta/16=\sigma/512$. With $k=2Q$, the sample requirement is
$(128/e_*)\log(8Q/\sigma)$, bounded by the first term of
Eq.~\eqref{eq:ver-block-count} because $128/e_*<2560$.
For a Bernoulli predicate with mean $q$, its mean absolute deviation
is $2q(1-q)\leq1/2$. Hence $\alpha+\gamma/2=1/8$.  Therefore, with probability at least
$1-\sigma/2$,
\begin{equation}
 |\widehat P f-Pf|\leq\frac18
 \quad\hbox{for every actually tested predicate.}
 \label{eq:ver-generalization-event}
\end{equation}
The event is simultaneous over the predicates selected in one
interaction, for each fixed allowed analyst strategy.

It remains to control the noise used by the actual comparisons.
There are at most $Q$ query noises and $K$ threshold noises, all of
scale at most $4/(me_0)$. Since
$\Pr(|\operatorname{Lap}(b)|>x)=e^{-x/b}$, a union bound gives
\[
 (Q+K)\exp(-me_0/64)\leq\sigma/2
\]
for the probability that any noise has magnitude greater than $1/16$,
by the second term of Eq.~\eqref{eq:ver-block-count}.
The union bound is valid for adaptive execution because fresh noises
are independent and the number of draws has a deterministic cap.
Combining the noise and generalization events yields one event of
probability at least $1-\sigma$ on which every comparison obeys
\begin{equation}
 \mathsf{HIGH}\Longrightarrow Pf\geq\frac14,
 \qquad
 \mathsf{LOW}\Longrightarrow Pf<\frac34.
 \label{eq:ver-tail-contract}
\end{equation}
For example, a $\mathsf{HIGH}$ implies
$\widehat P f\geq1/2-2(1/16)=3/8$, and then
$Pf\geq1/4$.  For a $\mathsf{LOW}$ the strict comparison gives
$\widehat P f<1/2+2(1/16)=5/8$, hence $Pf<5/8+1/8=3/4$.

\subsection{Proof of Theorem~\ref{thm:clifford} (correctness and termination)}
\label{app:ver-potential}

For every fixed query, Eq.~\eqref{eq:general-score} gives
$\operatorname{Var}(\bar z_u)\leq v/t$.  On a hypothetical fresh block,
Chebyshev's inequality and Eq.~\eqref{eq:ver-discrete-parameters} imply
\begin{equation}
 \Pr(|\bar z_u-\mu_u|\geq\epsilon/4)
 \leq\frac{16v}{t\epsilon^2}\leq\frac18.
 \label{eq:ver-chebyshev}
\end{equation}
This is a bound on the fresh-block population law. Equation~\eqref{eq:ver-tail-contract}
connects it to the tests selected during data reuse.

For either sign $s$, set $g=s(\mu_u-p)$ and
$g_z=s(\bar z_u(z)-p)$. A block votes for side $s$ when
$g_z>3\epsilon/4$. Let $G=\{|g_z-g|<\epsilon/4\}$.
On $G$ the observed gap is strictly between $g-\epsilon/4$
and $g+\epsilon/4$. Consequently
\[
 \begin{aligned}
 g\le\epsilon/2&\ \Rightarrow\ \{f_s=1\}\subseteq G^c
                  \ \Rightarrow\ Pf_s\le1/8,\\
 g\ge\epsilon&\ \Rightarrow\ G\subseteq\{f_s=1\}
                  \ \Rightarrow\ Pf_s\ge7/8 .
 \end{aligned}
\]
Here the probabilities refer to a fresh block, as in
Eq.~\eqref{eq:ver-chebyshev}. A
$\mathsf{HIGH}$ requires $Pf_s\ge1/4$, ruling out the
first row. For $s=+1$ this proves
\begin{equation}
 \mu_u>p+\epsilon/2.
 \label{eq:ver-positive-direction}
\end{equation}
For $s=-1$ it gives $\mu_u<p-\epsilon/2$. A $\mathsf{LOW}$
requires $Pf_s<3/4$, ruling out the second row. The two
lows then bound $\mu_u-p$ and $p-\mu_u$ separately by
$\epsilon$, giving
\begin{equation}
 |p-\mu_u|<\epsilon.
 \label{eq:ver-answer-accuracy}
\end{equation}

\phantomsection\label{app:projection-step}%
\textit{A signed gap is a geometric certificate.}
For the quantum update put $\kappa=\|O\|_F$. A zero observable
cannot have a certified sign. Otherwise let $E=sO/\kappa$
and decompose the unknown displacement as
$\rho-H=xE+D_\perp$, where $\langle E,D_\perp\rangle_F=0$.
Since $E$ is a unit vector,
\[
 x=\langle E,\rho-H\rangle_F
   =\frac{s}{\kappa}\Tr[O(\rho-H)]=\frac{s(\mu-p)}{\kappa}.
\]
The certificate gives $x>\epsilon/(2\kappa)$. Moving by
$s\epsilon O/2$ subtracts $h_\parallel=\epsilon\kappa/2$
from $x$ and leaves $D_\perp$ unchanged. Since $\kappa\le1$,
$0<h_\parallel<x$. By Pythagoras the decrease in squared
distance is
\[
 x^2-(x-h_\parallel)^2
 =\epsilon s(\mu-p)-\epsilon^2\kappa^2/4
 >\epsilon^2/4 .
\]
The verifier needs no information about $D_\perp$.

\textit{Termination for the general step.}
For a positive correction, Eqs.~\eqref{eq:ver-continuous-parameters}
and \eqref{eq:ver-positive-direction} give
\begin{align}
 \|h+\eta u-\theta\|^2
 &=\|h-\theta\|^2+2\eta(p-\mu_u)+\eta^2\|u\|^2 \nonumber\\
 &<\|h-\theta\|^2-\eta\epsilon+\eta^2L^2 \nonumber\\
 &=\|h-\theta\|^2-\frac{\epsilon^2}{4L^2}.
 \label{eq:ver-potential-drop}
\end{align}
For a negative correction the cross term becomes
$2\eta(\mu_u-p)$ and is again below $-\eta\epsilon$.  The potential starts
at most $R^2$ and is always nonnegative.  Hence $K$ valid corrections
are impossible.  More precisely, if the verifier were about to return
the $K$th $\mathsf{HIGH}$, Eq.~\eqref{eq:ver-positive-direction} or its
negative counterpart would make the \emph{hypothetical} associated
update reduce the squared norm below
$R^2-K\epsilon^2/(4L^2)<0$.  This contradiction proves that the
hard stop, which occurs before that update, is unreachable on the good
event.

Each retry produces one correction, and each completed external query
ends with a pair of comparisons.  With fewer than $K$ corrections, at
most $2(M+K-1)<Q$ tests are needed.  The call cap is likewise
unreachable on the good event.  All $M$ answers therefore satisfy
Eq.~\eqref{eq:ver-answer-accuracy}, with total failure probability at
most $\sigma$.  Finally, substituting
Eqs.~\eqref{eq:ver-discrete-parameters}--\eqref{eq:ver-block-count}
gives Eq.~\eqref{eq:hilbert-count}, completing the proof of
Theorem~\ref{thm:hilbert}.

\begin{proof}[Proof of Theorem~\ref{thm:clifford}]
Equip the real space of Hermitian matrices with the Frobenius
inner product. Take $\theta=\rho$ and $h_0=0$. Then
$\|\rho\|_F^2=\Tr(\rho^2)\le1$, and the query class gives $L=1$.
Lemma~\ref{lem:sharp-quantum-variance} supplies the unbiased score
with $v=2$. With $R=1$, the calibration gives
$t=\lceil256/\epsilon^2\rceil$, $\eta=\epsilon/2$ and the cap
in Eq.~\eqref{eq:quantum-correction-cap}. Substitution in
Eq.~\eqref{eq:hilbert-count} gives Eq.~\eqref{eq:clifford-copies}.
The uniform rank-one POVM has the same first three design
moments, so the same copy bound applies.
\end{proof}

\subsection{Variance under the observation law}
\label{app:reference-l2}

The query-direction update also appears in Huh's analysis of
bounded statistical queries~\cite{huh2026}. Related conditional
release mechanisms test intervals for bounded
functions~\cite{gribelyuk2026}. Applying a range bound directly to
the Clifford score would lose dimension independence. For a fixed
stabilizer fidelity, $P=O$ gives $z_O=(d+1)-1=d$. This is
rare, since Eq.~\eqref{eq:score-guarantee} implies
$\Pr(z_O=d)\le\E_\rho z_O^2/d^2\le3/d^2$.
Bounded variance under the actual measurement law makes the
block mean informative. A norm bound under
a reference law alone cannot guarantee the variance bound.

For a reference law $Q$, write $w=dP/dQ$. A $Q$-centered query $g$
has $\E_Pg=\langle w-1,g\rangle_{L_2(Q)}$, as in the density
formulation of adaptive learning~\cite{huh2026}.
The Hilbert norms control the correction count. The block size,
however, depends on $\Var_Pg$ under the law generating the data.

To see the distinction, let $0<x<1/4$ and take
\[
 Q=(x,1-x),\quad P_0=(0,1),\quad P_1=(\sqrt x,1-\sqrt x).
\]
For $g=(x^{-1/2},0)-\sqrt x\,\mathbf1$, we have
$\E_Q g=0$, $\|g\|_{L_2(Q)}^2=1-x$ and
$\|dP_i/dQ-1\|_{L_2(Q)}^2\le1$ for both laws. Yet their
expectations differ by one and $\Var_{P_1}g=x^{-1/2}-1$.
The total variation distance between the two $N$-sample laws
is $1-(1-\sqrt x)^N\le N\sqrt x$. For any fixed $N$ this tends
to zero, ruling out uniform error below $1/2$ with success
probability $2/3$ under both laws. In the Clifford case,
Lemma~\ref{lem:sharp-quantum-variance} supplies precisely the
additional variance bound.

%% file: algorithms.tex
% Quantum control flow; exact calibration and proofs are at \ref{app:verification}.
% Add \newcounter{algorithm} once in the preamble. No extra package is needed.
% Both blocks below specialize to quantum R=L=1, h0=0 and use the existing
% appendix calibration equation labels. They share one tester instance.
% A figure* container permits full-width placement under REVTeX without
% changing the figure counter, since there is no \caption command here.
\begin{figure*}[t]
\begin{minipage}[t]{0.55\textwidth}
\hrule\vspace{5pt}
\refstepcounter{algorithm}\label{alg:prediction}
\textbf{Algorithm \thealgorithm. Linear prediction from Clifford records}
\par\smallskip
\textit{Input:} $M\ge1$, $0<\epsilon,\sigma<1$.
Use $t,m,K,Q,e_0$ from
Eqs.~\eqref{eq:ver-discrete-parameters}--\eqref{eq:ver-block-count}
with $R=L=1$, $v=2$.
\begin{enumerate}
\item Before the first query, acquire $N=tm$ Clifford records.
Partition them into $m$ blocks, represented by $\bar S_1,\ldots,\bar S_m$.
Set $H=0$ and initialize one shared tester (Algorithm~\ref{alg:tail-test}).
\item For each external query $\ell=1,\ldots,M$:
\renewcommand{\labelenumii}{(\alph{enumii})}
\begin{enumerate}
\item Receive a Hermitian observable $O$ with
$\|O\|_F\leq1$, and keep it fixed until
the current query is answered or aborted.
Cache $y_b=\Tr(O\bar S_b)$. Compute $p=\Tr(OH)$ and $\kappa_O=\Tr(O^2)$.
\item Call $\mathsf{Tail}(y,p,+1)$.
If it returns $\mathsf{HIGH}$, set $s=+1$ and go to (d).
\item Call $\mathsf{Tail}(y,p,-1)$.
If it returns $\mathsf{LOW}$, release $a_\ell=p$ and advance to
the next external query. Otherwise set $s=-1$.
\item Set $H\leftarrow H+s\epsilon O/2$ and
$p\leftarrow p+s\epsilon \kappa_O/2$. Return to (b), retaining the same
$O$ and cached $y$.
\end{enumerate}
\item Any tester abort terminates the entire interaction with the
failure symbol $\bot$. No predictor update follows an abort.
\end{enumerate}
Only $a_\ell$ and a possible terminal $\bot$ are released.
\par\vspace{4pt}\hrule
\end{minipage}\hfill
\begin{minipage}[t]{0.42\textwidth}
\hrule\vspace{5pt}
\refstepcounter{algorithm}\label{alg:tail-test}
\textbf{Algorithm \thealgorithm. Stateful noisy tail test}
\par\smallskip
\textit{Initialize once:} HIGH-event counter $j=0$, test count $c=0$,
and $T=1/2+\operatorname{Lap}(2/(me_0))$.
\par\smallskip
\textit{Call} $\mathsf{Tail}(y,p,s)$, with $s\in\{-1,+1\}$,
using the fixed accuracy $\epsilon$ from Algorithm~\ref{alg:prediction}:
\begin{enumerate}
\item If already aborted or $c=Q$, abort. Otherwise set $c\leftarrow c+1$.
\item Compute
\[
 \widehat q_s=\frac1m\sum_{b=1}^{m}
 \mathbf1\left\{s(y_b-p)>\frac{3\epsilon}{4}\right\}.
\]
Draw a fresh independent $\nu\sim\operatorname{Lap}(4/(me_0))$.
\item If $\widehat q_s+\nu<T$, return $\mathsf{LOW}$, retaining $T$.
\item Set $j\leftarrow j+1$. If $j=K$, abort before any predictor update.
\item Draw a fresh $T=1/2+\operatorname{Lap}(2/(me_0))$ and
return $\mathsf{HIGH}$.
\end{enumerate}
Both signs and all external queries share $j,c,T$.
Every abort is terminal. Cached scores, counts, thresholds, and
noise values stay inside the mechanism.
\par\vspace{4pt}\hrule
\end{minipage}
\end{figure*}

%% file: appendix_methods.tex
\section{Short interactions and classical implementation}
\label{app:implementation}
\proofroute
{We derive Eq.~\eqref{eq:median-alternative-main} and the costs in Table~\ref{tab:resources} using the scores of Appendix~\ref{app:quantum-moments}.}
{For short interactions, estimate a median directly. For the linear predictor, cache either the correction directions or the block averages.}

\subsection{Stable medians for short interactions}
\label{app:stable-median-alternative}

To obtain Eq.~\eqref{eq:median-alternative-main}, apply Theorem~4.3
of Feldman and Steinke~\cite{feldman2017} directly to a rounded
Clifford block estimate. Their theorem requires a finite range
for the block statistic, even though the underlying scores need
not be bounded uniformly in dimension.

For a fixed query, $|\mu|\leq1$. Average
$t=\lceil128/\epsilon^2\rceil$ scores on a fresh block. By
Eq.~\eqref{eq:score-guarantee},
\[
 \Pr\{|\bar z_O-\mu|\geq\epsilon/2\}
 \leq 8/(t\epsilon^2)\leq1/16.
\]
Clip $\bar z_O$ to $[-1,1]$ and round to the nearest of
$r=1+\lceil8/\epsilon\rceil$ equally spaced points including
the endpoints, breaking ties deterministically. Clipping cannot
increase the error and rounding adds at most $\epsilon/8$.
Thus the rounded value $Z$ lies within $5\epsilon/8$ of $\mu$
with probability at least $15/16$.

Every $w$ in the population interquartile interval satisfies
$\Pr(Z\leq w)>1/4$ and $\Pr(Z<w)<3/4$. The two tail bounds
therefore force $|w-\mu|<5\epsilon/8$, even for distributions
with atoms. The cited interactive theorem places all $M$ adaptive
answers in their respective population intervals with probability
at least $1-\sigma$ using
\[
 O\!\left(t\sqrt{M\log(8/\sigma)}\,\log(8Mr/\sigma)\right)
\]
precollected records. Substitution gives the stated bound.
Table~\ref{tab:comparison} collects this bound and those for
longer interactions under the two measurement schemes.

\begin{table*}[t]
 \centering
 \caption{Sufficient copies for $M$ protected adaptive queries.
 All measurements precede the first query. The first row applies
 Feldman and Steinke's stable median~\cite{feldman2017} to Clifford
 block estimates as derived in Appendix~\ref{app:stable-median-alternative}.
 Tildes suppress logarithms in inverse accuracy, inverse failure probability
 and rank where applicable. The dependence on $M$ is shown explicitly.}
 \label{tab:comparison}
 \setlength{\tabcolsep}{4pt}
 \begin{ruledtabular}
 \begin{tabular}{@{}llcll@{}}
 Result & Observable class & Sample complexity & Measurement & Learning mechanism\\ \hline
 \noalign{\vskip 4pt}
 \parbox[c]{0.20\textwidth}{\raggedright Stable medians\newline Eq.~\eqref{eq:median-alternative-main}}
 & \parbox[c]{0.17\textwidth}{\raggedright $\|O\|_F\leq1$}
 & \parbox[c]{0.22\textwidth}{\centering $\widetilde{O}\!\left(\dfrac{\sqrt M\log(2M)}{\epsilon^2}\right)$}
 & \parbox[c]{0.14\textwidth}{\raggedright Global Clifford}
 & \parbox[c]{0.20\textwidth}{\raggedright No learned predictor}\\
 \noalign{\vskip 6pt}
 \parbox[c]{0.20\textwidth}{\raggedright Huang et al.~\cite{huang2026}, general}
 & \parbox[c]{0.17\textwidth}{\raggedright $\|O\|_F\leq1$}
 & \parbox[c]{0.22\textwidth}{\centering $\widetilde{O}\!\left(\dfrac{\log(2M)}{\epsilon^4}\right)$}
 & \parbox[c]{0.14\textwidth}{\raggedright Uniform POVM}
 & \parbox[c]{0.20\textwidth}{\raggedright Dynamic spectral subspace}\\
 \noalign{\vskip 6pt}
 \parbox[c]{0.20\textwidth}{\raggedright Huang et al.~\cite{huang2026}, low rank}
 & \parbox[c]{0.17\textwidth}{\raggedright $\operatorname{rank}(O)\leq r$,\newline $\|O\|_\infty\leq1$}
 & \parbox[c]{0.22\textwidth}{\centering $\widetilde{O}\!\left(\dfrac{r^2\log(2M)}{\epsilon^3}\right)$}
 & \parbox[c]{0.14\textwidth}{\raggedright Uniform POVM}
 & \parbox[c]{0.20\textwidth}{\raggedright Dynamic spectral subspace}\\
 \noalign{\vskip 6pt}
 \hline
 \noalign{\vskip 4pt}
 \parbox[c]{0.20\textwidth}{\raggedright This work\newline (Theorem~\ref{thm:clifford})}
 & \parbox[c]{0.17\textwidth}{\raggedright {$\|O\|_F\leq1$}}
 & \parbox[c]{0.22\textwidth}{\centering {$\widetilde{O}\!\left(\dfrac{\log(2M)}{\epsilon^3}\right)$}}
 & \parbox[c]{0.14\textwidth}{\raggedright Global Clifford}
 & \parbox[c]{0.20\textwidth}{\raggedright Linear predictor}\\
 \noalign{\vskip 6pt}
 \parbox[c]{0.20\textwidth}{\raggedright This work\newline (Theorem~\ref{thm:rank})}
 & \parbox[c]{0.17\textwidth}{\raggedright $\operatorname{rank}(O)\le r$,\newline $\|O\|_\infty\le1$}
 & \parbox[c]{0.22\textwidth}{\centering $\widetilde O\!\left(\dfrac{r\log(2M)}{\epsilon^3}\right)$}
 & \parbox[c]{0.14\textwidth}{\raggedright Global Clifford}
 & \parbox[c]{0.20\textwidth}{\raggedright Nonlinear predictor}\\
 \noalign{\vskip 6pt}
 \parbox[c]{0.20\textwidth}{\raggedright This work\newline (Theorem~\ref{thm:spectrum})}
 & \parbox[c]{0.17\textwidth}{\raggedright $s_k(O)\le k^{-1/p}$,\newline fixed $p\ge2$}
 & \parbox[c]{0.22\textwidth}{\centering $\widetilde O_p\!\left(\dfrac{\log(2M)}{\epsilon^{\max\{3,p\}}}\right)$}
 & \parbox[c]{0.14\textwidth}{\raggedright Global Clifford}
 & \parbox[c]{0.20\textwidth}{\raggedright Independent spectral bands}\\
 \noalign{\vskip 4pt}
 \end{tabular}
 \end{ruledtabular}
\end{table*}

\subsection{Implicit prediction}
\label{app:implicit}
We justify the bounds in Table~\ref{tab:resources}, counting exact
arithmetic, comparisons, oracle calls and ideal noise draws at unit
cost. All computations take place inside the protected mechanism.
The descriptions of submitted observables are fixed on receipt.
The bounds include attempts that end in an abort.

For the linear predictor of Theorem~\ref{thm:clifford}, each correction
$H'=H+\alpha O$ changes a later prediction by
\begin{equation}
 \Tr(O'H')-\Tr(O'H)=\alpha\,\Tr(O'O).
 \label{eq:correction-transfer}
\end{equation}
Thus we need only the signed steps and a way to compute
overlaps.

For stabilizer projectors $O=|\phi\rangle\langle\phi|$
and $P=|\psi\rangle\langle\psi|$, one squared overlap gives both
$\Tr(OP)=|\langle\phi|\psi\rangle|^2$ and the record score
$(d+1)\Tr(OP)-1$.
For the coherence in Eq.~\eqref{eq:coherence},
$O_{xy}=(P_+-P_-)/\sqrt2$, where $P_\pm$ project onto
the stabilizer states $(|x\rangle\pm|y\rangle)/\sqrt2$.
More generally, let each query be supplied as
\[
 O=\sum_{a=1}^{r}c_a|\phi_a\rangle\langle\phi_a|,
 \qquad \|O\|_F\leq1,
\]
with stabilizer states $|\phi_a\rangle$. Here $r$ counts supplied terms and can exceed the matrix
rank. Such a query requires only two
types of overlap. For a measured projector $P=|\psi\rangle\langle\psi|$
and a second query $O'=\sum_b c'_b|\phi'_b\rangle\langle\phi'_b|$,
\begin{align*}
 z_O(P)&=\sum_a c_a\bigl[(d+1)|\langle\phi_a|\psi\rangle|^2-1\bigr],\\
 \Tr(OO')&=\sum_{a,b}c_ac'_b|\langle\phi_a|\phi'_b\rangle|^2.
\end{align*}
With at most $r$ terms per query and $O(n^3)$ operations per
tableau overlap~\cite{aaronson2004}, these give $C_s=O(rn^3)$ and
$C_G=O(r^2n^3)$. Neither operation requires a dense matrix.

For any representation, let $C_s$ be the cost of one score
and $C_G$ that of a query inner product. The initial
prediction uses fewer than $K$ stored directions
[Eq.~\eqref{eq:learned-expansion}]. One more inner product gives
$\|O\|_F^2$. The $N$ record scores yield $m$ block means.
If query $\ell$ requires $j_\ell$ corrections,
the verifier scans the $m$ cached scores at
most twice per attempt. The cost is
\begin{equation}
O\left(NC_s+KC_G+(1+j_\ell)m\right).
\label{eq:query-oracle-time}
\end{equation}

Summing with $\sum_\ell j_\ell<K$ gives the total time and
input storage for $b_{\rm rec}$ bits per record and $S_O$ bits per query,
\begin{equation}
T_{\rm raw}
=O\left(MNC_s+MKC_G+(M+K)m\right),
\label{eq:time}
\end{equation}
\begin{equation}
B_{\rm raw}
=O(Nb_{\rm rec}+KS_O)
\quad\text{bits},
\label{eq:storage}
\end{equation}
with $O(m+K)$ extra real words. For exact real expansion
coefficients, count up to $r$ extra words per stored query
in place of their bit encodings.

A measured stabilizer projector uses $O(n^2)$ tableau bits.
For corrections along the same query, we store the sum of their signed coefficients~\cite{gupta2012,huh2026}.
Substitution into Eq.~\eqref{eq:query-oracle-time} gives
\[
T_{\rm query}
=\widetilde O\left(
\frac{rn^3}{\epsilon^3}
+\frac{r^2n^3}{\epsilon^2}
\right).
\]

The suppressed factors are logarithmic in $M$, $1/\epsilon$
and $1/\sigma$. At fixed accuracy and confidence, $2^n$ adaptive
queries with $r=\operatorname{poly}(n)$ take $O(n)$ copies and
polynomial time per query. For stabilizer fidelities one can
also estimate each requested projector by a median of means
over common blocks. A union bound over at most $2^{O(n^2)}$
targets keeps this procedure polynomial per query even
when $\log M>n^2$.

\subsection{Dense implementation}
\label{app:preaggregation}

A dense input contains $d^2$ entries. Precomputing $\bar S_b$
in $O(Nd^2)$ time reduces the $N$ inner products to $m$,
\begin{equation}
\Tr(O\bar S_b)
=\frac1t\sum_{i\in B_b}\Tr(OS_i).
\label{eq:preaggregation}
\end{equation}

One question could still use most of the correction budget.
A fixed step changes its prediction by only
$s(\epsilon/2)\|O\|_F^2$. If $\|O\|_F\le\epsilon$, zero already
suffices. Otherwise choose a step that always changes the
prediction by $s\epsilon/2$,
\begin{equation}
H\leftarrow H+
s\frac{\epsilon}{2\|O\|_F^2}O.
\label{eq:normalized-update}
\end{equation}

For $\|O\|_F>\epsilon$ the scaled step admits at most
$\lceil2/\epsilon\rceil-1$ corrections per question on the
success event. We prove the resulting bound below.

\begin{proposition}[Dense online implementation]
\label{thm:dense-online} The copy and accuracy guarantees of Theorem~\ref{thm:clifford} admit an implementation counting exact arithmetic operations and unit-cost ideal noise draws, with $O(Nd^2)$ preprocessing, $O(md^2+d^2+m)$ stored numbers, and worst-case online cost per external query
\begin{equation}
O\left(
md^2+m\log(m+1)
+\epsilon^{-1}\log(m+1)
\right).
\label{eq:dense-online}
\end{equation}

Here $m$ is the block count in Eq.~\eqref{eq:block-count-main}. The resulting online bound is $\widetilde O(d^2/\epsilon)$, with logarithmic dependence on $M$ and $1/\sigma$. These bounds include reading the dense query and all its internal retries.
\end{proposition}

\textit{Preprocessing.}
A stabilizer tableau can be expanded into a state vector in
$d\,\operatorname{poly}(n)$ operations~\cite{aaronson2004}.
Forming its outer product and accumulating the snapshot into its
block costs $O(d^2)$, giving $O(Nd^2)$ preprocessing. The $m$
block matrices, predictor and score cache occupy
$O(md^2+d^2+m)$ numbers. By Eq.~\eqref{eq:preaggregation},
the block scores agree pointwise with the raw-record averages.
For the same update rule and random draws, induction over attempts
therefore gives identical comparisons and releases, including
when earlier releases determine later queries.

\textit{Cost of retries.}
For a new query, computing the block scores, prediction and norm
costs $O(md^2)$. Sort the scores in $O(m\log(m+1))$ time.
For the upper tail, count entries strictly above $p+3\epsilon/4$,
skipping all ties. For the lower tail, count entries strictly
below $p-3\epsilon/4$. Each binary search costs $O(\log(m+1))$.
While the signed coefficients accumulate to $c$, the current
prediction is $\Tr(H_{\rm stored}O)+c\|O\|_F^2$.
Apply $cO$ to the matrix only upon acceptance.
For $j_\ell$ corrections, the resulting cost is
\[
 O\bigl(md^2+m\log(m+1)+(1+j_\ell)\log(m+1)\bigr).
\]
Summing over queries and using the global cap yields
\begin{align}
 T_{\rm on}=O\Bigl(&Mm[d^2+\log(m+1)]\notag\\
 &+(M+K)\log(m+1)\Bigr).
 \label{eq:preagg-total-sort}
\end{align}

\textit{Worst-case cost for one query.}
For $\|O\|_F\le\epsilon$, return zero without a test, since
$|\Tr(\rho O)|\le\|O\|_F$. Otherwise put $\kappa_O=\|O\|_F^2$ and
use Eq.~\eqref{eq:normalized-update}. On the common success event,
Eq.~\eqref{eq:direction} gives
\begin{align*}
 D(H')-D(H)
 &=-\frac{\epsilon}{\kappa_O}s(\mu-p)+\frac{\epsilon^2}{4\kappa_O}\\
 &<-\frac{\epsilon^2}{4\kappa_O}\le-\frac{\epsilon^2}{4}.
\end{align*}
Thus the global cap still holds. Since $D(H)\le D(0)\le1$,
the initial error on each query is at most $\|\rho-H\|_F\|O\|_F\le1$. Every certified step
reduces the absolute error by $\epsilon/2$ without crossing the
target. After $\lceil2/\epsilon\rceil-1$ steps the error is at
most $\epsilon/2$, precluding another certified correction.

Stop before the $\lceil2/\epsilon\rceil$th correction on a query,
counting both signs together. Reset only this local counter at
the next query. The scaled update and stopping decision depend
only on the query and the comparison history, so the stability
proof and global counters are unchanged. The stop is unreachable
on the success event and enforces $j_\ell<\lceil2/\epsilon\rceil$
on every execution. Substitution in the per-query cost proves
Proposition~\ref{thm:dense-online}.

%% file: appendix_upper.tex
\section{Spectral upper bounds}\label{app:spectral}
\proofroute
{We use the certified signs from Appendix~\ref{app:verification} to prove Theorem~\ref{thm:rank} and the upper bounds in Theorems~\ref{thm:spectrum} and~\ref{thm:one-many}.}
{First reduce the number of corrections for a subspace. Then allow more error on subspaces that carry less weight.}

Throughout this appendix the order of quantifiers is the one in
Sec.~\ref{sec:main-result}. We choose a mechanism for a given class,
dimension, error, confidence and query budget. For every fixed state
and admissible analyst it must succeed with the stated probability.
Write $\|\cdot\|_\infty$ for operator norm, $\|\cdot\|_1$ for trace
norm, and $s_k$ for singular values in decreasing order.

\subsection{Proof of Theorem~\ref{thm:rank} (low rank)}
\label{app:spectral-rank}

\textit{Verification with a prescribed cap.}
We isolate the part of Appendix~\ref{app:verification} that is
independent of the update. Fix positive integers $K,M$, target
error $\delta>0$ and failure probability $0<\beta<1$. Assume
unbiased scores of variance at most $v$ for each fixed query.
Use the block and noise calibration of
Eqs.~\eqref{eq:ver-discrete-parameters}--\eqref{eq:ver-block-count}
with $(\epsilon,\sigma)=(\delta,\beta)$, the \emph{supplied} $K$,
and $Q=2(M+K)$. Ignore the Hilbert step size in that calibration.
For any measurable predictor determined by the queries, previous
comparison bits and extra inputs independent of the records
and tester randomness, the same two tests at
$h\pm3\delta/4$ give, simultaneously except with probability $\beta$,
\begin{align}
 \text{two lows}&\ \Longrightarrow\ |h-\mu_A|<\delta,\notag\\
 \text{high on side }s&\ \Longrightarrow\ s(\mu_A-h)>\delta/2.
 \label{eq:spectral-sign}
\end{align}
This includes a possible terminal high bit. Indeed, after fixing
the analyst's and predictor's independent inputs, leaving the
tester noise random, a comparison path determines all predicates.
Each fixed vote fraction has sensitivity at most $1/m$.
Use the same threshold throughout each run of low comparisons,
refresh it after a nonterminal high, and stop before the $K$th
update or test $Q+1$. The argument in
Appendices~\ref{app:ver-privacy}--\ref{app:ver-potential} through
Eq.~\eqref{eq:ver-answer-accuracy} therefore applies without change.
In particular, the transfer theorem~\cite{feldman2017} acts on a
list of predicates and complements obtained by postprocessing
the protected transcript and padding to $2Q$ functions. The tests
never inspect unprotected data to choose $h$. This reasoning
precedes any bound on the number of correct updates.

\textit{Algorithm for a band of height $a$.}
Take $1\le r\le d$ and $\|A\|_\infty\le a$ with
$\operatorname{rank}(A)\le r$ for every query. If $a\le\delta$,
return zero. Otherwise set
\begin{align}
 q&=2\lceil\log(2r)\rceil,\qquad v=2ra^2,\notag\\
 C&=(q-1)a^2 r^{2/q},\qquad \eta=\delta/(2C),\notag\\
 K&=\lfloor4C/\delta^2\rfloor+1 .
 \label{eq:spectral-calibration}
\end{align}
The variance bound follows from Eq.~\eqref{eq:sharp-variance}.
Initialize $Y=0$ once. For each query compute the block means
of its scores and form
\begin{align}
 H(Y)&=\|Y\|_{S_q}^{2-q}Y^{q-1}\quad(Y\ne0),\notag\\
 H(0)&=0,\qquad h=\Tr[H(Y)A].
 \label{eq:nonlinear}
\end{align}
As in Algorithm~\ref{alg:prediction}, call Algorithm~\ref{alg:tail-test}
on the positive side first and on the negative side only after a low.
Release $h$ on two lows. After a nonterminal high on side $s$,
set $Y\leftarrow Y+\eta sA$, recompute Eq.~\eqref{eq:nonlinear},
and retry the same query. Only the block means for this query
are cached. The scalar increment in Algorithm~\ref{alg:prediction}
does not apply. For example, from zero with a rank-two projection
and $q=4$, one positive step gives $h=\sqrt2\,\eta$, whereas a
linear increment would give $2\eta$.

\textit{Smoothness on complex Hermitian matrices.}
Write $\Phi(Y)=\tfrac12\|Y\|_{S_q}^2$ as in
Eq.~\eqref{eq:rank-readout}. For a unit-height band and a
rank-$r$ projector, a first step $\eta P$ gives population
prediction $\eta r^{2/q}$, obtained by differentiating
$\Phi(\eta P)=\eta^2r^{2/q}/2$. At $r=16$ and $q=8$, the
squared norm is 2 and the curvature coefficient
$(q-1)r^{2/q}$ is 14, compared with 16 at $q=2$.
The underlying matrix regularization is classical
[Theorems~3 and 11 of Ref.~\cite{kakade2012}]. We give the
argument for our even integer $q$ to make the noncommuting case
explicit. For Hermitian $Y,B$ put $Z=Y+uB$ and $g(u)=\Tr Z^q$.
Differentiating $Z^q$ inserts $B$ at each of $q$ positions.
Cyclicity makes their traces equal even when $B$ and $Z$
do not commute. Since $q$ is even, $g=\|Z\|_{S_q}^q$.
For $Z\ne0$ the chain rule gives
\[
 \begin{aligned}
 g'&=q\Tr(Z^{q-1}B),\\
 \frac{d}{du}\Phi(Z)
 &=\frac1q g^{2/q-1}g'
 =\|Z\|_{S_q}^{2-q}\Tr(Z^{q-1}B).
 \end{aligned}
\]
Thus the gradient is exactly the predictor in
Eq.~\eqref{eq:nonlinear}. A second derivative gives
\begin{align*}
 g''&=q\sum_{k=0}^{q-2}\Tr(Z^k B Z^{q-2-k}B)\\
 &\le q(q-1)\|Z\|_{S_q}^{q-2}\|B\|_{S_q}^2\quad(Z\ne0).
\end{align*}
Apply Schatten H\"older to each term with exponents $q/k,q$,
$q/(q-2-k),q$, taking infinity for a zero denominator. In the
second derivative of $g^{2/q}/2$ we obtain
\[
 \frac{d^2}{du^2}\Phi(Z)=
 \frac{2/q-1}{q}g^{2/q-2}(g')^2+\frac1q g^{2/q-1}g'' .
\]
The first term is nonpositive. In the second,
$g^{2/q-1}=\|Z\|_{S_q}^{2-q}$ cancels the power of
$\|Z\|_{S_q}$ in the bound for $g''$. Thus the curvature
is at most $(q-1)\|B\|_{S_q}^2$. If $Y+u_0B=0$, then
$\Phi(Y+uB)=(u-u_0)^2\|B\|_{S_q}^2/2$, so the bound
holds across zero too. Integrating the curvature against
$1-u$ from zero to one gives
\begin{align}
 \Phi(Y+B)\le{}&\Phi(Y)+\Tr[H(Y)B]\notag\\
 &+\tfrac12(q-1)\|B\|_{S_q}^2 .
 \label{eq:matrix-smooth}
\end{align}

\textit{Progress and cost.}
Set $\Psi(Y)=\Phi(Y)-\Tr(\rho Y)+1/2$. Since $\|\rho\|_1=1$,
$\Psi(Y)\ge(\|Y\|_{S_q}-1)^2/2$ and $\Psi(0)=1/2$.
The bound $\|A\|_{S_q}\le a r^{1/q}$ and
Eqs.~\eqref{eq:spectral-sign} and~\eqref{eq:matrix-smooth} give
\begin{equation}
 \Delta\Psi\le-\eta s(\mu_A-h)+C\eta^2/2
 <-\delta^2/(8C).
 \label{eq:nonlinear-drop}
\end{equation}
Indeed the certified margin saves more than
$\eta\delta/2=\delta^2/(4C)$, while curvature costs at most
$C\eta^2/2=\delta^2/(8C)$. The initial potential is only
$1/2$, so a hypothetical $K$th update would make it negative.
The test cap cannot bind either, since at most $M+K-1$ attempts
are needed on the same event. Thus the procedure answers all
questions. Our choice $q\ge2\log(2r)$ ensures
$r^{2/q}=\exp(2\log r/q)\le e$. Since $a>\delta$,
$t=O(r(a/\delta)^2)$ and $K=O((a/\delta)^2\log(2r))$.
In the product $tm$, the block size supplies two powers
of $a/\delta$ and $\sqrt K$ in the block count supplies
the third. Hence
\begin{align}
 N=O\bigg(&r(a/\delta)^3\sqrt{\log(2r)\log(8/\beta)}
 \notag\\[-2pt]
 &\times\log\frac{M+K}{\beta}\bigg).
 \label{eq:band-cost}
\end{align}
Taking $a=1$, $\delta=\epsilon$, $\beta=\sigma$ proves
Theorem~\ref{thm:rank}.

\textit{Representation.}
For low-rank queries given as real linear combinations of
rank-one projectors, one
may store $Y=VDV^\dagger$ with diagonal $D$ and columns of $V$
taken from corrected queries. With $G=V^\dagger V$, cyclicity yields
\begin{align*}
 \Tr Y^q &=\Tr[(DG)^q],\\
 \Tr(Y^{q-1}A)&=\Tr[D(GD)^{q-2}V^\dagger A V].
\end{align*}
These identities require no inverse. They permit a reduced matrix
calculation if the number of supplied terms is small and consistent
complex inner products and scalar roots are available. Squared
overlaps alone need not specify the entries of $G$. No efficient
spectral decomposition of a general compact input is assumed.

\subsection{Upper bound in Theorem~\ref{thm:spectrum} (spectral bands)}
\label{app:spectral-bands}

Take $J=\lceil\log_2(2/\epsilon)\rceil$, $a_j=2^{-j}$ for
$0\le j<J$, and define $A_j$ by retaining the signed eigenvalues
of $A$ whose magnitudes are in $(a_j/2,a_j]$. A band is an interval of magnitudes, so tied eigenvalues
are always kept or removed together. The resulting matrix
function is Borel measurable and independent of the basis
chosen inside a degenerate eigenspace.
For $A\in\mathcal W_p$,
\begin{align}
 A&=\sum_{j=0}^{J-1}A_j+T,\qquad \|T\|_\infty\le2^{-J}\le\epsilon/2,
 \notag\\
 \operatorname{rank}(A_j)&\le r_j=\min\{d,\lfloor(2/a_j)^p\rfloor\}.
 \label{eq:dyadic-slices}
\end{align}
For each $j$ preallocate an independent group of Clifford records
and independent verifier randomness with $\delta=\epsilon/(2J)$,
$\beta=\sigma/J$ and parameters $a_j,r_j,M$ in
Eq.~\eqref{eq:spectral-calibration}. The cap uses the announced
rank bound even when a particular band has smaller rank. Use
separate predictors and testers, retaining each across all rounds.
In each round form all bands before processing any answer, then
return the sum of the answers. Any abort terminates the interaction
and counts as failure.

Fix the state and a band $j$. Freeze the external analyst's random
tape and the \emph{inputs} of every other band, including all their
records and independent random tapes. These inputs are independent
of band $j$'s records and coins. Given the successive answers of
band $j$, the frozen systems can be replayed to reconstruct all
earlier sums and hence the next query for band $j$. More explicitly,
the first query is fixed before any band replies. After
band $j$ supplies its first answer, compute the other first
answers from their frozen inputs and send the sum to the
analyst. This fixes the second query. Repeating this
procedure constructs every query to band $j$ from its
own preceding replies and independent inputs alone. One can complete a stopped
interaction by dummy zero queries for this argument. Conditioning
on the other bands' realized transcripts or success events would
not give this independence. Average the conditional guarantee and
take a union bound over $j$. The joint error is at most
$J\delta+\|T\|_\infty\le\epsilon$ except with probability $\sigma$.

At constant confidence let $\ell=\log(2/\epsilon)$. Then
$J=O(\ell)$, $\log(2r_j)=O_p(\ell)$ and
$\log((M+K_j)/\beta)=O_p(\ell\log(2M))$, where $K_j$ is
the cap for band $j$. After factoring out $\log(2M)$, all
remaining logarithms are bounded in terms of $\epsilon$ and $p$. Summing Eq.~\eqref{eq:band-cost} gives
\begin{align}
 N&\le C_p\epsilon^{-3}\ell^5\log(2M)
            \sum_{j=0}^{J-1}r_j a_j^3,\notag\\
 \sum_{j=0}^{J-1}r_j a_j^3
 &\le 2^p\sum_{j=0}^{J-1}2^{(p-3)j}
 \le C'_p
 \begin{cases}
 1 & p<3,\\
 \ell & p=3,\\
 \epsilon^{3-p} & p>3 .
 \end{cases}
 \label{eq:band-sum}
\end{align}
To see the three cases, the successive terms of the
upper sum have ratio $2^{p-3}$. Below one the sum stays
bounded. At one there are $J$ equal terms. Above one the
last term determines the order since $2^J<4/\epsilon$.
The factor $\ell^5$ covers $J^3$ from $\delta^{-3}$,
one power of $\ell$ from the square root in
Eq.~\eqref{eq:band-cost}, and one from its final logarithm
after removing $\log(2M)$. This proves Eq.~\eqref{eq:weak-upper}.

\subsection{Sufficiency in Theorem~\ref{thm:one-many}}
\label{app:envelope-upper}
We show that the centered spectral bound implies the adaptive
guarantee. Setting $M=1$ then gives the fixed-query guarantee.
The same argument works with any fixed $\gamma\ge3$ replacing
the exponent three. In this formulation the hypothesis is
$k\,s_k(A^\circ)^\gamma\le C[\log(2k)]^c$ uniformly over the
family, and the desired cost is
$\widetilde O(\epsilon^{-\gamma}\log(2M))$, with logarithms
only in $2/\epsilon$ suppressed. The constants are known
before acquisition. The construction uses global Clifford
measurements and thus also supplies an admissible schedule
if preassigned single-copy measurements may be optimized.

\textit{Choosing rank caps before acquisition.}
The known scalar $m_A=\Tr A/d$ can be restored exactly. Run
the band construction on $A^\circ/2$ at accuracy $\epsilon/2$
and return $m_A$ plus twice the result. The internal queries
need not belong to $\mathcal C_d$ since the mechanism computes
them from $A$. For a band of height $a_j=2^{-j}$ with $u\ge1$
eigenvalues, one has $s_u(A^\circ)>a_j$. The spectral condition
gives
\[
 u\le C\,2^{\gamma j}[\log(2u)]^c .
\]
The bound still contains the unknown rank on the right.
Using $[\log(2u)]^c\le C_c\sqrt u$ and dividing by
$\sqrt u$ gives $\sqrt u\le CC_c2^{\gamma j}$.
Taking logarithms now gives $\log(2u)=O(1+j)$.
Substituting this estimate in the original bound gives
a common integer rank cap
\[
 r_j=\min\{d,\lceil C_2\,2^{\gamma j}(1+j)^c\rceil\}
\]
with a sufficiently large $C_2\ge1$ fixed before acquisition.
Consequently $\log(2r_j)=O(1+j)$ and
$\sum_{j<J} r_j a_j^3=O(J^{c+1}2^{(\gamma-3)J})$ for
$J=\lceil\log_2(4/\epsilon)\rceil$. Indeed each summand is
at most $C_2(1+j)^c 2^{(\gamma-3)j}$ up to rounding, and
$2^J<8/\epsilon$. Hence the sum contributes at most
$\epsilon^{-(\gamma-3)}$ up to logarithms. Multiplying by
the cubic factor in Eq.~\eqref{eq:band-sum} gives
$\widetilde O(\epsilon^{-\gamma}\log(2M))$ copies.
This proves sufficiency, in particular at $\gamma=3$.

%% file: appendix_lower.tex
\section{Information bounds and limits of prediction}
\label{app:limitations}
\proofroute
{We bound the information needed to answer a list of queries (Theorem~\ref{thm:spectrum} and Corollary~\ref{cor:query-scaling}) and derive the spectral condition in Theorem~\ref{thm:one-many} from a single query.}
{Use many states to test the cost of a list. Use just two states to test a single observable. The final two bounds allow collective measurements.}

\subsection{Information per copy and subspace packing}
\label{app:spectral-info}

A fixed list may depend on the distribution of the measurement
schedule but must be independent of its realized seed. The information and packing arguments follow
Lemmas~7 and 8 in the Supplemental Material of
Ref.~\cite{huang2020}.

\textit{Information.} Let $P$ have rank $r$, let $U$ be uniform
Clifford and write $P_U=UPU^\dagger$. Define
$\rho_U=(1-\alpha)I/d+\alpha P_U/r$ with $0<\alpha\le1$.
For any fixed single-copy POVM with effects $E_y$ let
$q_y=\Tr E_y/d$ and $p_{U,y}=\Tr(E_y\rho_U)$. A Clifford
two-design twirl~\cite{zhu2017} gives, with $F$ the swap,
\begin{equation}
 \E_U(P_U/r-I/d)^{\otimes2}
 =\frac{1/r-1/d}{d^2-1}(F-I_{d^2}/d).
 \label{eq:rank-twirl}
\end{equation}
Indeed, the twirl lies in the span of $I_{d^2},F$, with trace
zero and swap trace $1/r-1/d$. Contract with $E_y^{\otimes2}$
and sum after dividing by $q_y$, dropping zero effects, to get
\begin{align}
 \E_U\chi^2(p_U\|q)
 &=\frac{\alpha^2(d/r-1)}{d^2-1}
 \left(\sum_y\frac{\Tr(E_y^2)}{\Tr E_y}-1\right)\notag\\
 &\le \alpha^2\frac{d-r}{r(d+1)}\le\frac{\alpha^2}r .
 \label{eq:rank-chi}
\end{align}
Here $\Tr(E_y^2)\le(\Tr E_y)^2$. For general outcome spaces
take the density of the effects with respect to the trace measure
and replace the sum by an integral.

For the schedule with independent seed $R$, let $Z$ collect
all outcomes. The class, but no list or state, is available
when the schedule is chosen. Condition on $R,U$ and the state
label. The $N$ outcomes are independent, so their relative
entropies against the corresponding maximally mixed laws add.
Using $D_{\rm KL}\le\chi^2$ and averaging over $R,U$, the KL
divergence of the joint laws of $(U,R,Z)$ against the mixed
reference is at most $N\alpha^2/r$. The bound permits revealing
$U$ to the decoder.

The factor $(d-r)/(d+1)$ in Eq.~\eqref{eq:rank-chi}
will be useful when retaining the exact constant at rank one.

\textit{Packing.} For $d\ge4r$ we can choose $S\ge4$ rank-$r$
projections with pairwise $\Tr(P_iP_j)<r/2$ and
$\log S=\Omega(dr)$. Here is a direct proof with conservative
constants. Fix $P$ and take $Q$ spanned by the first $r$ columns
$u_j$ of a Haar basis. Given the preceding columns, $u_j$ is
uniform in dimension $D_j=d-j+1\ge D_0=d-r+1$. The compression
of $P$ to this space is bounded above by a rank-$r$ projection.
Thus $X_j=\langle u_j|P|u_j\rangle$ has conditional moments
at most $(r)_k/(D_j)_k$ of order $k$, using rising factorials.
Indeed the projected squared length is a ratio of sums of
squared complex Gaussian coordinates with the
$\mathrm{Beta}(r,D_j-r)$ law. Expanding the exponential gives
\[
 \E[e^{D_0 X_j/3}\mid u_1,\ldots,u_{j-1}]
 \le \sum_{k\ge0}\frac{(r)_k}{3^k k!}=(3/2)^r .
\]
Iteration and Markov's inequality give
\[
 \Pr\{\Tr(PQ)\ge r/2\}
 \le (3/2)^{r^2}e^{-D_0r/6}\le e^{-dr/48}.
\]
The last step uses $\log(3/2)/4-1/8<-1/48$.
A union bound works for $\lfloor e^{dr/96}\rfloor$ independent
projections. Use four orthogonal projections whenever that
integer is smaller than four.

\textit{Decoding.} Use $L=\min\{S,M\}$ of these projections
and take a uniform label $J$ independent of $R,U$. For label
$j$ use $P=P_j$ in $\rho_U$ and the same list $bUP_iU^\dagger$
for all labels, with $b\alpha=4\epsilon$. Pad the list to $M$ by
repetition. All $L$ expectations share the term $b(1-\alpha)r/d$.
The remaining term $b\alpha\Tr(P_jP_i)/r$ equals $b\alpha$
for $i=j$ and is strictly below $b\alpha/2$ otherwise.
The separation exceeds $2\epsilon$, so the largest of the
first $L$ answers recovers $J$ on joint success.

Write $T=(U,R,Z)$ and let $Q$ be its law with state $I/d$.
The list is determined by $U$. Inserting the marginal
law of $T$ in the likelihood ratio gives
\[
 \frac1L\sum_{j=1}^L D_{\rm KL}(\mathbb P_{T|j}\|Q)
 = I(J;T)+D_{\rm KL}(\mathbb P_T\|Q).
\]
The left side is at most $N\alpha^2/r$, by the information
bound for each $j$. The last term is nonnegative. Conversely,
Fano's inequality for decoding error at most $1/3$ gives
$I(J;T)\ge(2/3)\log L-\log 2$. Since $L\ge4$, we obtain
\begin{equation}
 \tfrac16\log L\le\tfrac23\log L-\log2
 \le I(J;U,R,Z)\le N\alpha^2/r .
 \label{eq:rank-fano}
\end{equation}
The success guarantee applies for every deterministic rotation
and label, hence also for this experiment. Nothing about the
list depends on the realized measurement seed. In particular
the lower bound is $\Omega((r/\alpha^2)\min\{\log M,dr\})$ for
any class containing these scaled projections.

\subsection{The rank-one bound with explicit constants}
\label{app:fano-lower}

We give a fixed-list lower bound for the full class of preassigned
measurements, including fixed two-design POVMs. The idea is to
encode a label in the state and identify it from a list of
expectation values~\cite{huang2020}.

\begin{proposition}[Preassigned single-copy measurements]
\label{prop:nonadaptive-povm-fano}
Let $d=2^n$, $4\le M\le d$, $0<\epsilon\le1/4$, and $0<\sigma\le1/3$.
Choose the single-copy POVMs before receiving the list, independently
of the state and measurement outcomes. They may vary across copies
and share randomness. If a mechanism is jointly $\epsilon$-accurate
with probability at least $1-\sigma$ for every state and every fixed
list of $M$ unit-Frobenius observables, then
\begin{equation}
 N\ge\frac{d+1}{16\epsilon^2(d-1)}
 \bigl[(1-\sigma)\log M-\log2\bigr].
 \label{eq:fano-design-bound}
\end{equation}
\end{proposition}

Dropping the factor $(d+1)/(d-1)$ gives the simpler bound
\begin{equation}
 N\ge\frac{(1-\sigma)\log M-\log2}{16\epsilon^2},
 \quad 4\le M\le d,
 \label{eq:fano-main}
\end{equation}

\begin{proof}
Set $\alpha=4\epsilon$ and $\rho_P=(1-\alpha)I/d+\alpha P$.
At rank one, Eq.~\eqref{eq:rank-chi} gives
\begin{equation}
 \E_U\chi^2(p_U\|q)\le\alpha^2\frac{d-1}{d+1}.
 \label{eq:arbitrary-povm-average-kl}
\end{equation}
We keep this factor through the decoding step to obtain
the finite-$d$ constant for any $\sigma\le1/3$.

Now let $R$ be the state-independent measurement seed and include $R$
in the record.  Conditional on $R$, the observations from the preselected
POVMs are independent, so their relative entropies to the corresponding
maximally mixed laws add. Fix any $L$ rank-one projectors $P_j$
with $\Tr(P_iP_j)\le1/4$ for $i\ne j$. For the proposition take
$L=M$ orthogonal computational basis projectors. Rotate the entire
list by one independent uniform Clifford $U$, writing
$P_j(U)=UP_jU^\dagger$ and $\rho_j(U)=\rho_{P_j(U)}$.
Each marginal is a projective two-design~\cite{zhu2017}, and the
rotation preserves all overlaps. The rotated projectors need not be independent.
Write $D_N$ for the outcomes and use
$D(p\|q)\le\log(1+\chi^2(p\|q))\le\chi^2(p\|q)$.
Averaging Eq.~\eqref{eq:arbitrary-povm-average-kl} over $U$ and
$R$ and summing over copies gives
\[
 \mathbb E_U\frac1L\sum_{j=1}^L
 D\bigl(p_{R,D_N\mid\rho_j(U)}\|p_{R,D_N\mid I/d}\bigr)
 \le N\alpha^2\frac{d-1}{d+1}.
\]
For each measurement schedule (including its distribution over $R$),
fix a deterministic $U$ attaining at most this average. Thus the
list is independent of the realized measurement seed. For a uniform
label $J$, the mutual information $I(J;R,D_N)$ is bounded by the
average relative entropy for that $U$, since the mixture minimizes
the average over reference laws. Under $\rho_j(U)$ the correct
projector has an expectation gap of at least
$\alpha(1-1/4)=3\epsilon$ over every other one. On the joint
accuracy event, the largest estimate identifies $j$. Data processing
and Fano's inequality give
\begin{equation}
 (1-\sigma)\log L-\log2\le I(J;R,D_N)
 \le 16N\epsilon^2\frac{d-1}{d+1}.
 \label{eq:packing-fano}
\end{equation}
Taking $L=M$ proves Eq.~\eqref{eq:fano-design-bound}.
\end{proof}

If measurement settings depend on earlier outcomes, they may be
correlated with the encoded projector. The averaging argument above
uses the preassignment assumption. For related lower bounds in a
model allowing joint measurements, see Ref.~\cite{svetlichnyy2026}.

\subsection{Proof of Corollary~\ref{cor:query-scaling} (saturation)}
\label{app:query-scaling}

We prove the two rates in Corollary~\ref{cor:query-scaling}.
We use natural logarithms and take $n\ge2$, $M\ge4$.
For any packing of $S\ge4$ rank-one projectors of pairwise overlap
at most $1/4$, take $L=\min\{M,S\}$ and pad the list to length
$M$ by repetitions. The first $L$ answers suffice for decoding.
For $\sigma\le1/3$ the left side of Eq.~\eqref{eq:packing-fano}
is at least $(\log L)/6$. This gives a lower bound of
$\Omega(\epsilon^{-2}\min\{\log M,\log S\})$ for any class
containing all Clifford rotations of the packing.
The construction follows the packing and rotation method of
Ref.~\cite{huang2020}.

\textit{Frobenius ball.}
For $d\ge16$, draw $S=\lfloor\exp((d-1)/10)\rfloor$ independent
Haar unit vectors. For a given pair the squared overlap has the
$\mathrm{Beta}(1,d-1)$ law, as follows by normalizing a vector of
independent complex Gaussians. The probability that any pair has
squared overlap above $1/4$ is at most
$\binom{S}{2}(3/4)^{d-1}<1$. Thus a packing with $\log S=\Omega(d)$
exists. For $d=4,8$, use the $d$ computational basis states.
The lower bound for $\mathcal F$ already follows from fidelities.

For an upper bound uniform over $\mathcal F$, take a Euclidean
$1/4$-net of the complex unit sphere of size at most $9^{2d}$.
Indeed, balls of radius $1/8$ about a maximal $1/4$-separated set
are disjoint up to boundaries and fit in a ball of radius $9/8$.
Use Clifford median-of-means estimates for all net projectors to
error $\tau=\epsilon^2/8$. By Sec.~\ref{sec:block-means},
$O((d+\log(1/\sigma))/\epsilon^4)$ copies suffice. Fit a density
matrix $\widehat\rho$ minimizing the largest absolute discrepancy
with these estimates, breaking ties by minimum Frobenius norm.
On the joint success event $\rho$ is feasible at discrepancy $\tau$,
so $\Delta=\widehat\rho-\rho$ obeys
$|\langle v|\Delta|v\rangle|\le2\tau$ for all net vectors $v$.
Approximating an extremal eigenvector within $1/4$ gives
\[
 \|\Delta\|_\infty\le2\tau+\tfrac12\|\Delta\|_\infty,\qquad
 \|\Delta\|_F^2\le\|\Delta\|_1\|\Delta\|_\infty\le8\tau .
\]
Here $\|\cdot\|_1$ is the trace norm. This proves simultaneous
accuracy by duality, with no claim of efficient computation.

\textit{Stabilizer fidelities.}
Consider the quadratic phase states~\cite{arunachalam2023phase}
\[
 |\psi_{A,b}\rangle=2^{-n/2}\!
 \sum_{x\in\{0,1\}^n}(-1)^{\sum_{i<j}A_{ij}x_ix_j+b\cdot x}|x\rangle
\]
with binary coefficients. Applying controlled-$Z$ and $Z$ gates
to $|+\rangle^{\otimes n}$ prepares these stabilizer states.
If two states have the same $A$ and distinct $b$, they are orthogonal.
Otherwise fix all bits except a pair $i,j$ where the quadratic
coefficients differ. The conditional average of their phase product
is the average of $(-1)^{x_ix_j+a x_i+c x_j+e}$ over four bit
pairs, of magnitude $1/2$. Averaging over the remaining bits gives
squared overlap at most $1/4$. Hence $S=2^{n(n+1)/2}$, and the
common Clifford rotation preserves membership in $\mathcal S$.

Conversely, a stabilizer state is specified by $n$ signed Pauli
generators, so there are at most $2^{O(n^2)}$ possible targets.
A union bound gives simultaneous accuracy with
$O((n^2+\log(1/\sigma))/\epsilon^2)$ copies. Use the same blocks
for every target and compute its median only when requested.
This requires no enumeration. Each score is a stabilizer overlap
(Appendix~\ref{app:implicit}). For either class, the smaller of
its uniform bound and Theorem~\ref{thm:clifford} gives the stated
rate at fixed accuracy and confidence. For stabilizer fidelities
the latter mechanism is needed only for $\log M=O(n^2)$, so both
regimes admit polynomial arithmetic per query.

\subsection{Completion of Theorem~\ref{thm:spectrum} (fixed lists and saturation)}
\label{app:spectral-rates}

Let $2<p<\infty$ be fixed. Take $d=2^n\ge4$, $M\ge4$,
$0<\epsilon\le1/8$ and success probability $2/3$, without a
large-dimension restriction. Set $D=\min\{d,\epsilon^{-p}\}$. For either ball of
Eq.~\eqref{eq:spectral-classes}, we claim
\begin{equation}
 N_{\rm fix}=\Theta_p\!\left(
 \epsilon^{-2}D^{1-2/p}\min\{\log M,dD\}\right).
 \label{eq:finite-spectral}
\end{equation}
In particular no extra logarithms in $\epsilon$ are needed here.

For the lower bound choose
\[
 r=\min\{\lfloor d/4\rfloor,\lfloor(4\epsilon)^{-p}\rfloor\},
 \quad b=r^{-1/p},\quad \alpha=4\epsilon/b.
\]
Then $r=\Theta_p(D)$, $0<\alpha\le1$, and $bP_i$ belongs
to $\mathcal B_p$. Equation~\eqref{eq:rank-fano} gives the
claim from below since $r/\alpha^2=r^{1-2/p}/(16\epsilon^2)$.

For the upper bound take $A\in\mathcal W_p$ and retain only
eigenvalues of magnitude above $\epsilon/2$, obtaining $A'$.
The omitted operator contributes at most $\epsilon/2$ to the
true expectation. At most $L=\min\{d,\lceil(2/\epsilon)^p\rceil\}$
eigenvalues remain. Summing the powers of $k^{-1/p}$ gives
\begin{align*}
 \|A'\|_F^2&\le [p/(p-2)] L^{1-2/p},\\
 \|A'\|_1&\le [p/(p-1)] L^{1-1/p}=:T_p .
\end{align*}
Since $L=\Theta_p(D)$, ordinary medians of block means for the
fixed truncated list to accuracy $\epsilon/2$ give the first
branch of Eq.~\eqref{eq:finite-spectral}. This uses
Eq.~\eqref{eq:sharp-variance} and a union bound.

For the second branch, estimate the pure-state net of
Appendix~\ref{app:query-scaling} to $\tau=\epsilon/(8T_p)$.
From $O(d/\tau^2)$ records the fitted density matrix satisfies
$\|\widehat\rho-\rho\|_\infty\le4\tau$ on a common event of
probability at least $2/3$. The procedure can fix a minimizer
for every possible net estimate in advance, since the finite
Clifford archive has finite support. For \emph{every} query,
return $\Tr(\widehat\rho A')$. Its error is at most
\[
 |\Tr[(\widehat\rho-\rho) A']|+|\Tr[\rho(A'-A)]|
 \le 4\tau T_p+\epsilon/2=\epsilon.
\]
This branch costs $O_p(d\epsilon^{-2}D^{2-2/p})$ and permits
adaptive selection. Choose the less expensive sufficient archive
before the first query. This proves Eq.~\eqref{eq:finite-spectral}.

If $d\ge4\lfloor(4\epsilon)^{-p}\rfloor$ then
$D=\Theta_p(\epsilon^{-p})$. For $p\ge3$ combine the uniform
branch with Eq.~\eqref{eq:weak-upper} and use
$N_{\rm ad}\ge N_{\rm fix}$ to obtain
Eq.~\eqref{eq:spectral-rate}. This leaves the general adaptive
rate at smaller dimensions open. At $p=2$ the trace-square sum
for the weak ball is harmonic. For the strong ball $\mathcal F$,
the fixed-list calculation still works with $\|A'\|_F\le1$,
$\|A'\|_1\le\sqrt L$ and $r,b,\alpha$ as above with $p=2$.
It gives $N_{\rm fix}(\mathcal F)=
\Theta(\epsilon^{-2}\min\{\log M,d\min(d,\epsilon^{-2})\})$.

For $1\le r\le d$ and the class of all Hermitian
contractions of rank at most $r$, choose $r'=\min\{r,\lfloor d/4\rfloor\}$ in the
packing, with $b=1$ and $\alpha=4\epsilon$. Conversely
$\|A\|_F^2\le r$ and $\|A\|_1\le r$ allow the fixed-list and
net constructions without truncation. Thus
\begin{equation}
 N_{\rm fix}=\Theta\!\left(
 r\epsilon^{-2}\min\{\log M,dr\}\right).
 \label{eq:rank-fixed}
\end{equation}
The net branch again permits adaptive queries. The rank dependence
of Eq.~\eqref{eq:lowrank} is therefore tight up to logarithms
before saturation, at fixed small error. For projections of
\emph{exactly} rank $d$ the answer is always one, so this last
lower bound cannot be applied to that restricted task.

\subsection{Necessity in Theorem~\ref{thm:one-many}}
\label{app:spectral-envelope}
Appendix~\ref{app:envelope-upper} proves sufficiency. We now
derive the centered bound from the fixed-query guarantee.
For $\gamma=3$ this completes Theorem~\ref{thm:one-many}.
More generally, fix any finite $\gamma\ge3$. Assume that for
every allowed state and fixed query we can achieve error
$\epsilon$ with probability at least $2/3$ using at most
$K_0\epsilon^{-\gamma}[\log(2/\epsilon)]^{t_0}$ records, uniformly
over the dimensions and accuracies of the theorem. A single
binary test will constrain each singular value.

\textit{Necessity from a binary experiment.}
Fix $A\in\mathcal C_d$, let $b=s_k(A^\circ)>0$, and choose
$r=\lceil k/2\rceil$ eigenvectors of $A^\circ$ whose eigenvalues
have the same sign and magnitude at least $b$. At least $k$
eigenvalues meet the magnitude cutoff, and either the positive
or the negative group contains at least $r$ of them. Let
$P$ project onto the selected vectors and let $\lambda_i$
denote their centered eigenvalues. For $\rho_0=I/d$ and
$\rho_1=P/r$, the gap for the allowed query $A$ is
\[
 \begin{aligned}
 |\Tr[A(\rho_1-\rho_0)]|
 &=|\Tr(A^\circ P/r)|\\
 &=\left|\frac1r\sum_{i=1}^r\lambda_i\right|
 =\frac1r\sum_{i=1}^r|\lambda_i|\ge b .
 \end{aligned}
\]
The first equality uses $\Tr(\rho_1-\rho_0)=0$ and
$\Tr A^\circ=0$. The second line uses the common sign.
The projector $P$ enters the state preparation only.
Take $\epsilon=b/16$,
which lies in $(0,1/8]$ since $\|A^\circ\|_\infty\le2$. An
accurate answer distinguishes the two states by midpoint
thresholding. A failure symbol can be mapped to either decision.

For the specified Clifford measurements, write $\mathbb P_i$
for the law of one complete record $(V,z)$ under $\rho_i$.
Under $\rho_0$ the projector $X=V^\dagger|z\rangle\langle z|V$
forms a two-design. Under either hypothesis the basis
choice has the same probability. The outcome probability
changes from $1/d$ to $\Tr(\rho_1 X)$, so the likelihood
ratio of the full records is $d\Tr(\rho_1 X)$. Set
$\Delta=\rho_1-\rho_0$. Subtracting one from the ratio
and squaring gives
\[
 \begin{aligned}
 \chi^2(\mathbb P_1\|\mathbb P_0)
 &=d^2\E_0[\Tr(\Delta X)^2]\\
 &=\frac d{d+1}\big[(\Tr\Delta)^2+\Tr(\Delta^2)\big]\\
 &=\frac d{d+1}\left(\frac1r-\frac1d\right)\le\frac1r .
 \end{aligned}
\]
In the second line the identity in Eq.~\eqref{eq:design-two}
gives the squared trace and the swap gives the trace of
the square. The last line uses $\Tr\Delta=0$ and
$\Tr(\rho_1^2)=1/r$.

Let $\mathbb P_i^{N}$ denote the law of $N$ records.
The event that the decoder selects $\rho_1$ has probability
at least $2/3$ for $\rho_1$ and at most $1/3$ for $\rho_0$.
Data processing therefore gives total variation at least
$1/3$ for the record laws, even with randomized decoding.
By Pinsker's inequality, independence and $D_{\rm KL}\le\chi^2$,
\[
 \frac{2}{9}\le D_{\rm KL}(\mathbb P_1^N\|\mathbb P_0^N)
 =N D_{\rm KL}(\mathbb P_1\|\mathbb P_0)\le\frac Nr .
\]
Using $r\ge k/2$ yields
\begin{equation}
 N/r\ge 2/9,\qquad N\ge k/9.
 \label{eq:one-query-lower}
\end{equation}

For general preassigned measurements and a Clifford-invariant
class, use the same binary experiment with a common independent
Clifford $U$, rotating both the query and the two states.
The query stays in the class. Conditional on $U$ its expectation
gap is unchanged. Equation~\eqref{eq:rank-chi} with $\alpha=1$
bounds the KL divergence of the joint laws of $(U,R,Z)$
by $N/r$, giving Eq.~\eqref{eq:one-query-lower} again. The
rotation is independent of the measurement seed. In either
case it is enough to succeed on each fixed query and each state.

Applying the hypothesized single-query upper bound at $b/16$
shows $kb^\gamma\le C_1[\log(32/b)]^{t_0}$. If
$b\le k^{-1/\gamma}$, the left side is already at most one.
Otherwise $\log(32/b)\le\log 32+\gamma^{-1}\log k$.
The case $b=0$ is immediate. This proves the centered spectral
condition, including a dimension-independent constant.

\textit{A diagnostic family.}
Take $A=r^{-1/p}P$ for a rank-$r$ projection $P$ with $d\ge4r$.
This lies in the strong ball. Since $s_r(A^\circ)\ge
(3/4)r^{-1/p}$, we have
\[
 r\,s_r(A^\circ)^3\ge (27/64)\,r^{1-3/p}.
\]
For $p>3$ the right side outgrows every power of $\log(2r)$.
Thus even one post-acquisition question on the strong ball
obstructs a uniform cubic bound. The packing proof above supplies
the additional dependence on $M$.

\textit{Scope.}
Both qualifications in the statement matter. Without subtracting
the identity part, the family $\{I_d\}$ violates the spectral
condition despite its constant answer. If the measurement can
be chosen for an arbitrary known class, take the family
$\{tZ_1:|t|\le1\}$ with $Z_1$ a fixed single-qubit Pauli acting
on the first qubit. Its centered singular values at $t=1$ are
all one. Measuring $Z_1$ on every copy and reusing a single
estimate requires only $O(\epsilon^{-2})$ copies at constant
confidence for every budget. This class lacks Clifford invariance.

\subsection{A confidence lower bound allowing collective measurements}
\label{app:confidence-lower}

Here the list has only one observable. Two states give expectations
far enough apart that an accurate answer identifies the state. Their
distinguishability after $N$ copies bounds the attainable confidence,
even for a joint measurement of all copies.

\begin{proposition}[Confidence dependence for one query]
\label{prop:confidence-lower}
Let $d\ge2$, $0<\epsilon\le1/4$, and $0<\sigma<1/2$.
Even for one unit-Frobenius observable, worst-case
$\epsilon$-accurate estimation with failure at most $\sigma$ requires
\begin{equation}
 N\ge\frac{3}{32\epsilon^2}
 (1-2\sigma)\log\frac{1-\sigma}{\sigma}.
 \label{eq:confidence-lower-bound}
\end{equation}
This bound permits arbitrary collective quantum measurements.  In
particular it is $\Omega(\epsilon^{-2}\log(1/\sigma))$ for
$0<\sigma\le1/4$.
\end{proposition}

\begin{proof}
In a two-dimensional subspace, let
\[
 \rho_\pm=\frac{I_2\pm rZ}{2},\qquad
 r=2\epsilon,\qquad O=\frac{Z}{\sqrt2},
\]
with zeros outside this subspace.  The true answers are
$\pm\sqrt2\epsilon$.  An $\epsilon$-accurate answer identifies their
sign, giving a binary test with both error probabilities at most
$\sigma$.  Since these states commute,
\begin{align*}
 D(\rho_+\|\rho_-)
 &=r\log\frac{1+r}{1-r}
 \le\frac{2r^2}{1-r^2}
 \le\frac{32}{3}\epsilon^2.
\end{align*}
Relative entropy is additive on tensor products and decreases under any
quantum measurement and classical processing.  Applying data processing
again to the binary test event gives
\begin{align*}
 \frac{32}{3}N\epsilon^2
 &\ge D(\rho_+^{\otimes N}\|\rho_-^{\otimes N})
 \ge \operatorname{kl}(1-\sigma,\sigma)\\
 &=(1-2\sigma)\log\frac{1-\sigma}{\sigma},
\end{align*}
where $\operatorname{kl}$ denotes binary relative entropy.  Rearrangement gives
Eq.~\eqref{eq:confidence-lower-bound}.
\end{proof}

\subsection{Uniform public prediction and full-state reconstruction}
\label{app:uniform-public}

A uniform public synopsis has a stronger guarantee than a finite
protected interaction.  Here it means a random public
output $Z$ with an evaluator $a_Z(O)$ that is deterministic conditional
on $Z$, and a \emph{single event} of probability at least $1-\sigma$ on
which
\begin{equation}
 \sup_{O=O^\dagger,\,\|O\|_F\le1}
 |a_Z(O)-\operatorname{Tr}(\rho O)|\le\epsilon.
 \label{eq:uniform-public-definition}
\end{equation}
All evaluator randomization intended to be shared between future queries
must be included in $Z$.  A sequence of guarantees for separate queries,
or private fresh randomization with no common uniform event, is not
Eq.~\eqref{eq:uniform-public-definition}.

For a linear evaluator $a_Z(O)=\operatorname{Tr}(\widehat H_ZO)$,
Hilbert-space duality gives exactly
\begin{equation}
 \sup_{O=O^\dagger,\,\|O\|_F\le1}
 |\operatorname{Tr}[O(\widehat H_Z-\rho)]|
 =\|\widehat H_Z-\rho\|_F.
 \label{eq:frobenius-duality}
\end{equation}
The estimator $\widehat H_Z$ need not be positive semidefinite for this
identity or for the following lower bound.

\begin{proposition}[Frobenius reconstruction lower bound]
\label{prop:frobenius-tomography-lower}
Let $d\ge2$ and $0<\eta\le1/8$.  Suppose an arbitrary quantum
measurement on $N$ copies, including a collective measurement, produces
a Hermitian estimate $\widehat H$ satisfying
\[
 \Pr_\rho\{\|\widehat H-\rho\|_F\le\eta\}\ge2/3
\]
for every state.  Then
\begin{equation}
 N>\frac{d-1}{1024\eta^2}.
 \label{eq:frobenius-lower}
\end{equation}
\end{proposition}

\begin{proof}
We encode $d-1$ binary signs in small amplitudes around a common
reference vector. An accurate Frobenius reconstruction must recover
most of these signs, whereas states differing in only one sign are
hard to distinguish with few copies. Comparing the two requirements
gives the lower bound. Write $k=d-1$, $t=4\eta\le1/2$, and for
$s\in\{-1,+1\}^k$ define
\[
 |\psi_s\rangle=\sqrt{1-t^2}|0\rangle
 +\frac{t}{\sqrt k}\sum_{j=1}^k s_j|j\rangle,
 \qquad \rho_s=|\psi_s\rangle\langle\psi_s|.
\]
The Hermitian matrices
$X_j=(|0\rangle\langle j|+|j\rangle\langle0|)/\sqrt2$
are Frobenius-orthonormal and satisfy
\[
 \operatorname{Tr}(X_j\rho_s)
 =\frac{\sqrt2t\sqrt{1-t^2}}{\sqrt k}s_j.
\]
Estimate each sign from $\operatorname{Tr}(X_j\widehat H)$, resolving
zeros by a fixed rule, and let $N_{\rm err}$ denote the number of erroneous signs.
By Frobenius orthonormality,
$\sum_j|\operatorname{Tr}[X_j(\widehat H-\rho_s)]|^2
\leq\|\widehat H-\rho_s\|_F^2$.
For a wrong sign the corresponding discrepancy is at least the
magnitude of the true coefficient, so every wrong sign contributes
at least $2t^2(1-t^2)/k$ to this lower bound on the squared error.  On the reconstruction-success event,
\[
 N_{\rm err}\le\frac{k\eta^2}{2t^2(1-t^2)}\le\frac{k}{24}.
\]
As $N_{\rm err}\le k$ always, averaging over a uniform $s$ and all measurement
randomness gives
\begin{equation}
 \mathbb E N_{\rm err}\le\frac23\frac{k}{24}+\frac13k
 =\frac{13k}{36}.
 \label{eq:assouad-success-upper}
\end{equation}

Two sign strings differing in exactly coordinate $j$ have single-copy
state-vector overlap $1-2t^2/k$.  Their $N$-copy trace distance is
\[
 \Delta_N=\sqrt{1-(1-2t^2/k)^{2N}}
 \le2t\sqrt{N/k}.
\]
No measurement can increase this distance.  Pairing all strings that
differ in coordinate $j$, every sign decoder has average error at least
$(1-\Delta_N)/2$ on that coordinate.  Summing over the $k$ coordinates gives
\begin{equation}
 \mathbb E N_{\rm err}\ge\frac{k(1-\Delta_N)}{2}.
 \label{eq:assouad-pair-lower}
\end{equation}
If $N\le k/(64t^2)$, then $\Delta_N\le1/4$, so this lower bound is
$3k/8>13k/36$, contradicting Eq.~\eqref{eq:assouad-success-upper}.
Since $t=4\eta$, Eq.~\eqref{eq:frobenius-lower} follows.
\end{proof}

A nonlinear evaluator satisfying
Eq.~\eqref{eq:uniform-public-definition} also determines a Frobenius
estimate, up to a constant factor, without any continuity assumption
on $O\mapsto a_Z(O)$.  Fix a finite $1/2$-net $\mathcal N$ of the
Hermitian unit sphere.  Given $Z$, choose a density matrix minimizing
\begin{equation}
 \max_{O\in\mathcal N}|a_Z(O)-\operatorname{Tr}(O\tau)|
 \quad\text{over density matrices }\tau,
 \label{eq:nonlinear-synopsis-reconstruction}
\end{equation}
using a fixed measurable tie-breaking rule.  This is a finite continuous
optimization over a compact set.  On the uniform-success event the
true state has objective at most $\epsilon$, so the chosen $\widehat\rho$
satisfies
\[
 \max_{O\in\mathcal N}|\operatorname{Tr}[O(\widehat\rho-\rho)]|
 \le2\epsilon.
\]
To see how the finite list controls the full norm, set
$E=\widehat\rho-\rho$. If $E\neq0$, choose $O\in\mathcal N$ with
$\bigl\|O-E/\|E\|_F\bigr\|_F\leq1/2$. Then
\[
 \|E\|_F\leq|\operatorname{Tr}(OE)|+\tfrac12\|E\|_F
 \leq2\epsilon+\tfrac12\|E\|_F.
\]
Thus $\|\widehat\rho-\rho\|_F\le4\epsilon$, also trivially when $E=0$.
Applying Proposition~\ref{prop:frobenius-tomography-lower} with
$\eta=4\epsilon$ proves the explicit bound
\begin{equation}
 N>\frac{d-1}{16384\epsilon^2}
 \quad(0<\epsilon\le1/32,\ \sigma\le1/3)
 \label{eq:nonlinear-uniform-lower}
\end{equation}
for arbitrary nonlinear uniform public synopses.  This reduction is information-theoretic; it makes no efficiency
assumption on the reconstruction.

%% file: appendix_coherence.tex
\section{Coherence search and numerical experiments}
\label{app:selection}
\proofroute
{We first examine what an analyst can infer from answers alone and what changes with access to the records (Sec.~\ref{sec:archive-access}).}
{For a diagonal state, the empirical coherences give the error vector itself. Its squared length and the variances in Appendix~\ref{app:quantum-moments} determine the curves in Fig.~\ref{fig:coherence}(a).}

\subsection{Ten answers and a signed follow-up}
\label{app:aligned-errors}
Take ten Frobenius-orthonormal coherence observables $O_i$
whose expectations all vanish, as for a diagonal state.
For illustration, take their empirical means on the same
records to be $\widehat\mu_i=\pm0.04$, within tolerance $0.1$.
Set $s_i=\operatorname{sign}(\widehat\mu_i)$ and ask for the
expectation of
\[
 O_*=\frac{1}{\sqrt{10}}\sum_{i=1}^{10}s_i O_i.
\]
Orthogonality removes the cross terms, so
$\|O_*\|_F^2=\sum_i s_i^2/10=1$. Its expectation is zero.
Once the signs are chosen, linearity gives its empirical mean
without another look at the records,
\[
 \widehat\mu_*=\frac{1}{\sqrt{10}}\sum_i s_i\widehat\mu_i
 =\frac{1}{\sqrt{10}}\sum_i|\widehat\mu_i|
 =0.04\sqrt{10}>0.1 .
\]
The signs align the errors. A fixed list can protect this
choice by including all $2^{10}$ signed sums alongside the
ten components. Only eleven observables are queried in
any one run.
Even if $0.04$ is rounded, magnitudes in $[0.035,0.045]$
give an error of at least $0.035\sqrt{10}>0.1$.

\textit{A possible Clifford archive.}
For a concrete realization take $\rho=I/16$ and ten distinct
unordered pairs $(x_i,y_i)$ of computational basis states.
Use the real coherences of Eq.~\eqref{eq:coherence}. Among
300 records take one projector onto each of
\[
 |\psi_i\rangle=(|x_i\rangle+s_i|y_i\rangle)/\sqrt2,
 \qquad s_i\in\{-1,1\},
\]
and 290 computational basis projectors. Each $|\psi_i\rangle$
is a stabilizer state. Starting at $|0\rangle^{\otimes4}$, apply
a Hadamard on one bit where $x_i,y_i$ differ, insert the sign
with a possible $Z$, and copy that bit by controlled-NOTs to
the other differing positions. Flipping the bits of $x_i$ then
gives the stated pair. Every such record has positive probability
for the maximally mixed state.

A computational basis projector has zero coherence. Each
$|\psi_i\rangle$ contributes only to its own pair, with
$\langle\psi_i|O_i|\psi_i\rangle=s_i/\sqrt2$.
Since $\Tr O_i=0$, Eq.~\eqref{eq:score} gives
\[
 \widehat\mu_i=\frac{17s_i}{300\sqrt2},\qquad
 \widehat\mu_*=\frac{17\sqrt{10}}{300\sqrt2}>0.1 .
\]
Each original magnitude is about $0.0401$.

\subsection{A query selected from the raw records}
\label{app:raw-selection}
The ten signs above are determined by the answers alone. With direct access to the snapshots, an analyst can force every individual score to err in the same direction.
\hypertarget{raw-data-overfit}{}
{For $\rho=I/d$, every $r$-dimensional subspace has population
$r/d$. An analyst with the raw records can pick one containing
every observed direction. For $1\le N<d$, let $\Pi_D$ project
onto the span of the observed stabilizer states $|\psi_i\rangle$,
with $P_i=|\psi_i\rangle\langle\psi_i|$ and $1\le r=\operatorname{rank}\Pi_D\le N$. The analyst chooses}
\[
 O_D=\frac{\Pi_D-(r/d)I}{\sqrt{r-r^2/d}}.
\]

The numerator has trace $r-(r/d)d=0$ and squared norm
$r-2r^2/d+r^2/d=r-r^2/d$. Thus $\|O_D\|_F=1$ and
$\Tr(\rho O_D)=0$. Every observed vector is in the span,
so $\Tr(\Pi_D P_i)=1$. Substituting
$\Tr(O_D P_i)=(1-r/d)/\sqrt{r-r^2/d}$ into
Eq.~\eqref{eq:score} gives
\[
 z_{O_D}(P_i)=(d+1)\sqrt{\frac{d-r}{dr}}
 \ge \frac{d+1}{\sqrt{d(d-1)}}>1.
\]
The empirical mean and every median of nonempty block means inherit
this error. Clipping either estimate to $[-1,1]$ still leaves error one.

\subsection{Exact error along the selected direction}
\label{app:contrast-errors}
We return to the analyst in Sec.~\ref{sec:numerics}, who
sees only the answers. We first compute the error on a given
archive and then average its square over independent archives.

\textit{What the answers reveal.}
Fix the records and let $\bar S=N^{-1}\sum_{\ell=1}^N S_\ell$
be their mean snapshot [Eq.~\eqref{eq:snapshot}]. Consider
$L$ Hermitian observables with $\Tr(O_iO_j)=\delta_{ij}$.
Write $\mu_i=\Tr(\rho O_i)$, $\widehat\mu_i=\Tr(\bar S O_i)$
and $e_i=\widehat\mu_i-\mu_i$. For real coefficients $w_i$
let $O(w)=\sum_i w_iO_i$. Expanding the square gives
\[
 \|O(w)\|_F^2=\sum_{i,j} w_iw_j\Tr(O_iO_j)=\sum_i w_i^2 .
\]
Using the same snapshots to answer the follow-up gives
\[
 \begin{aligned}
 \widehat\mu(O(w))-\mu(O(w))
 &=\Tr[(\bar S-\rho)O(w)]\\
 &=\sum_i w_i\Tr[(\bar S-\rho)O_i]=w^\top e .
 \end{aligned}
\]
Both identities hold on each realized archive, even when
$w$ is chosen from its answers. No independence of the
coordinate errors enters this calculation.

\textit{What coordinate accuracy leaves open.}
Accuracy of the original list bounds $\|e\|_\infty$.
Cauchy--Schwarz gives the largest error over unit directions,
\[
 \sup_{\|w\|_2=1}|w^\top e|=\|e\|_2
 \le\sqrt L\,\|e\|_\infty .
\]
For $e\ne0$ equality in the first step is attained at
$w=e/\|e\|_2$. Usually an analyst cannot compute $e$.
When all true means vanish, the rule
$w=\widehat\mu/\|\widehat\mu\|_2$ finds this direction
using only answers. If they all vanish too, any unit
direction gives zero error.

\textit{Mean-square error of the two contrasts.}
On the diagonal state in Fig.~\ref{fig:coherence}(a), the
population of $|0\rangle$ is $1/2$ and each of the other
$d-1$ populations is $1/[2(d-1)]$, with $d=16$.
Use both real and imaginary components for every unordered
pair, with the first real component on $(0,1)$.
Let $\widehat p$ and $a$ be the empirical population and the
vector of $L=240$ empirical coherences on the same $N$ records.
Here each true coherence vanishes. The rule in
Eq.~\eqref{eq:contrast} gives $w^\top a=\|a\|_2$, including
when $a=0$ and $W=B_1$. Thus the errors of the two contrasts
are
\[
 e_\pm=\frac{(\widehat p-1/2)\pm\|a\|_2}{\sqrt2}.
\]
A population error may cancel part of the coherence error in
one contrast. It then reinforces it in the other. Squaring
and averaging eliminates the cross term on every archive,
\[
 \tfrac12(e_+^2+e_-^2)
 =\tfrac12\big[(\widehat p-1/2)^2+\|a\|_2^2\big].
\]
A fixed choice $W=B_1$ replaces $\|a\|_2^2$ by $a_1^2$.
With $V_0=\Var z_{P_0}$ and $V_j=\Var z_{B_j}$, independence
across records gives $\E(\widehat p-1/2)^2=V_0/N$ and
$\E\|a\|_2^2=\sum_j\E a_j^2=\sum_j V_j/N$.
Correlations among scores on the same record need not vanish.
For either coherence between $x$ and $y$,
Eq.~\eqref{eq:sharp-variance} gives
$V_j=c_d(1+\rho_{xx}+\rho_{yy})$.
Each population occurs $2(d-1)$ times, so
$\sum_{j=1}^L V_j=c_d(d-1)(d+2)=d^2-1$. Consequently,
\begin{align}
 \mathrm{RMS}_{\rm fixed}^2&=\frac{V_0+V_1}{2N},\notag\\
 \mathrm{RMS}_{\rm selected}^2&=\frac{V_0+d^2-1}{2N}.
 \label{eq:pair-exact}
\end{align}
Here $V_0=55/36$ and $V_1=(17/18)(3/2+1/30)$.
At $N=4224$ these give RMS errors of $0.019$ and $0.174$
to three decimals. This calculation uses linearity on the
same archive. A median or a verified answer to $O(w)$ need
not equal the weighted sum of the earlier answers.

\subsection{Four-qubit simulation and controls}
\label{app:numerics}
The diagonal state checks Eq.~\eqref{eq:pair-exact}. The coherent
states separate accuracy from the signal found by the search.
Each method receives the same records and selects its own direction.

\textit{State, records and analyst.}
Index the computational basis from $0$ to $d-1$, with $d=16$.
Write $\tau=(I-P_0)/(d-1)$ and
$|u_s\rangle=s^{-1/2}\sum_{a=1}^s|a\rangle$. We simulate
\begin{equation}
 \rho_{\lambda,s}=\tfrac12 P_0+(\tfrac12-\lambda)\tau+
       \lambda |u_s\rangle\langle u_s| .
 \label{eq:simulation-state}
\end{equation}
Figure~\ref{fig:coherence}(a) uses $\lambda=0$ and panels (b,c)
use $(\lambda,s)=(0.2,2)$. The traceless coherence observables
for $0\le x<y<d$ are
\[
 \frac{E_{xy}+E_{yx}}{\sqrt2},\qquad
 \frac{-iE_{xy}+iE_{yx}}{\sqrt2},\qquad
 E_{xy}=|x\rangle\langle y|.
\]
We order the pairs lexicographically, real part first. These
$L=d(d-1)$ operators and $P_0$ form an orthonormal set.
Only the $\binom{s}{2}$ real coherences within the support
of $|u_s\rangle$ can be nonzero. Each equals $\sqrt2\lambda/s$.
The largest true expectation over unit directions is therefore
\[
 \left[\binom{s}{2}\frac{2\lambda^2}{s^2}\right]^{1/2}
 =\lambda\sqrt{1-1/s}.
\]
The analyst chooses the direction from the reported vector,
without access to these true coherences.

We enumerate the Clifford orbit of $|0\rangle$ under Hadamard,
phase and controlled-NOT gates, identifying state vectors that
differ by a global phase. The resulting set contains $36\,720$
projectors. By Eq.~\eqref{eq:likelihood-quantum} each independent
record equals $P$ with probability $d\Tr(\rho_{\lambda,s}P)/36\,720$.
Enumeration checks normalization and all $L+1$ mean scores against
the known state. We compute each block's scores once. Its two final
scores follow by linearity from Eq.~\eqref{eq:contrast}, using
the same $w$ in every block for that method. The median baseline
takes the median \emph{after} forming the projected block scores.

\textit{Controls and sensitivity.}
A pilot with 150 trials per setting was followed by 1000 trials
with a separate seed. We use $m=33$ blocks and
$t\in\{32,48,64,96,128,192,256,384,512\}$, with the same archive
for all methods in a trial. The population and every coherence
begin with zero prediction by orthogonality. After the prefix, the
two predictions are $(a_0\pm\|a\|_2)/\sqrt2$, where $a_0$ is the
reported population. Updating the first contrast leaves the second
unchanged. We use $K=401$ and $Q=2(M+K)$, retaining the shared
threshold until a positive comparison. An abort counts as failure.
No run aborted. We report the fraction of trials with maximum error at most
$\epsilon$ and the RMS error over both final answers and all trials. Intervals in
Fig.~\ref{fig:coherence}(b) are marginal across trials, without
a simultaneous coverage claim.

The split controls use empirical means on the first half or
three quarters of each block for the prefix, and only the
remaining records for both final queries. Both queries are fixed
before either final answer. These controls exploit knowledge of
the selection round. The threshold control replaces any empirical
answer of magnitude at most $3\epsilon/4$ by zero. The ordinary
median baseline has no privacy step and differs from the stable
median of Sec.~\ref{sec:tradeoffs}.

\begin{table}[t]
\caption{Percentage of 1000 trials accurate throughout at $N=4224$.
All columns use the same selection rule. Split reserves half the
records. Threshold sets means of magnitude at most $3\epsilon/4$ to zero.}
\label{tab:coherence-controls}
\begin{ruledtabular}
\setlength{\tabcolsep}{2pt}
\begin{tabular*}{\columnwidth}{@{\extracolsep{\fill}}ccrrrrr@{}}
$\lambda$ & $s$ & Mean & Median & Split & Threshold & Verifier\\ \hline
0  & 2 & 0.0 & 0.0 & 99.5 & 100.0 & 97.3\\
0.20 & 2 & 0.0 & 0.7 & 99.4 & 100.0 & 99.3\\
0.25 & 2 & 0.0 & 2.0 & 99.1 & 100.0 & 97.0\\
0.30 & 2 & 0.0 & 5.2 & 99.3 & 100.0 & 92.5\\
0.50 & 2 & 24.1 & 44.6 & 99.3 & 92.2 & 86.8\\
0.50 & 4 & 63.7 & 67.6 & 99.5 & 100.0 & 88.7\\
0.50 & 8 & 74.1 & 74.3 & 99.4 & 99.7 & 99.1
\end{tabular*}
\end{ruledtabular}
\end{table}

At $N=4224$ the verifier uses $B_1$ as a fallback in 754 of
1000 trials for the diagonal state and only twice for
$(\lambda,s)=(0.2,2)$. In the latter case the three-quarter
split succeeds in $99.5\%$ of trials. Setting $e_0$ to $2$, $4$,
or $8$ gives $91.6\%$, $99.3\%$, or $100\%$ success, respectively.
Suppressing both noise sources gives $100\%$. Table~\ref{tab:coherence-controls}
shows how the results change with the strength and support of
the coherence. These data offer no evidence that noise itself
improves accuracy on this analyst. The proof uses noise to
control the influence of a block for arbitrary analysts.

\subsection{Reusing corrections in the selected plane}
\label{app:reuse-scan}
To isolate the effect of retaining a correction, we fix the
selected plane across all three runs in Fig.~\ref{fig:coherence}(c).

For $k=0,\ldots,16$, let $\theta_k=\pi/4+k\pi/34$.
Ask the two questions
\[
 \begin{pmatrix}
 \cos\theta_k&\sin\theta_k\\
 \sin\theta_k&-\cos\theta_k
 \end{pmatrix}
 \begin{pmatrix}P_0\\W\end{pmatrix}
\]
in row order, starting with Eq.~\eqref{eq:contrast}. This scan has
one adaptive selection and $M=275$ queries in total. The three
versions share the original verifier transcript through query
241, the selected $W$, and the tester state at that point. Only
$H$ is cleared in the reset controls. We track its two components
in the selected plane, applying each signed update along the
corresponding row. The cumulative count excludes the shared
prefix. Clearing $H$ forfeits the potential argument across resets.

For the three settings of Fig.~\ref{fig:coherence}(c), in order of
increasing reset frequency, standard errors of the mean final counts
are $0.022$, $0.026$ and $0.290$. An independent repeat of this
extension with 1000 new archives gave mean counts $0.91$, $13.18$
and $190.74$, with joint success rates $94.4\%$, $77.3\%$ and
$42.5\%$, respectively. These counts measure predictor updates.
Each version uses the same $N$, and the work per verification
also depends on the score representation.

\subsection{A coherent sum after 240 zero answers}
\label{app:collective-coherence}

Consider the analyst of Eq.~\eqref{eq:contrast} with room
for a further query, so $M\ge244$. Use the linear predictor
of Algorithm~\ref{alg:prediction} with $\epsilon=0.1$.
The following argument is conditional on the simultaneous
guarantees in Eq.~\eqref{eq:direction}, which hold with
probability at least $1-\sigma$ under the calibration of
Theorem~\ref{thm:clifford}. It is an analytic example and
uses no empirical success rates from Fig.~\ref{fig:coherence}.

In the notation of Eq.~\eqref{eq:simulation-state}, take
\[
 \rho_0=\tfrac12(P_0+\tau),\qquad
 \rho_1=\tfrac12(P_0+|u_{15}\rangle\langle u_{15}|).
\]
The states agree on every computational basis population.
For $\rho_0$ all coherence components vanish. For $\rho_1$
the only nonzero components are the $\binom{15}{2}=105$
real ones with $1\le x<y\le15$. Each equals
$\sqrt{2}/30<\epsilon/2$.

After the first question, $H$ is a multiple of $P_0$.
Each coherence component is orthogonal to $P_0$, so its
initial prediction is zero. Since the true gap is less
than $\epsilon/2$, neither sign in Eq.~\eqref{eq:direction}
is possible. The check accepts zero and leaves $H$
unchanged. Induction gives $a=0$ for the full vector of
240 answers under either preparation. The selection rule
then takes $W=B_1=O_{01}$. Both final contrasts have true
expectation $1/(2\sqrt2)$ for both states.

The normalized sum in Sec.~\ref{sec:limits} satisfies
\[
 W_*=\frac{|u_{15}\rangle\langle u_{15}|-\tau}{\sqrt{14/15}},
 \qquad \|W_*\|_F=1 .
\]
Indeed, subtracting $\tau$ cancels the diagonal and leaves
each off-diagonal entry on the fifteen levels equal to
$1/15$ before normalization. Hence
\[
 \Tr(\rho_0 W_*)=0,\quad
 \Tr(\rho_1 W_*)=\frac{\sqrt{210}}{30}
 =\frac12\sqrt{\frac{14}{15}}>2\epsilon .
\]
Even after the two contrasts, $H$ lies in the span of
$P_0$ and $O_{01}$ and predicts zero for $W_*$. On
$\rho_1$ a new check must correct this prediction before
release. The two allowed answer intervals are disjoint.
This illustrates a limitation of choosing a direction
from the reported components alone. The joint guarantee
covers an explicit query for $W_*$ whether or not those
components suggest it.

%% file: main.bbl
\begin{thebibliography}{49}%
\makeatletter
\providecommand \@ifxundefined [1]{%
 \@ifx{#1\undefined}
}%
\providecommand \@ifnum [1]{%
 \ifnum #1\expandafter \@firstoftwo
 \else \expandafter \@secondoftwo
 \fi
}%
\providecommand \@ifx [1]{%
 \ifx #1\expandafter \@firstoftwo
 \else \expandafter \@secondoftwo
 \fi
}%
\providecommand \natexlab [1]{#1}%
\providecommand \enquote  [1]{``#1''}%
\providecommand \bibnamefont  [1]{#1}%
\providecommand \bibfnamefont [1]{#1}%
\providecommand \citenamefont [1]{#1}%
\providecommand \href@noop [0]{\@secondoftwo}%
\providecommand \href [0]{\begingroup \@sanitize@url \@href}%
\providecommand \@href[1]{\@@startlink{#1}\@@href}%
\providecommand \@@href[1]{\endgroup#1\@@endlink}%
\providecommand \@sanitize@url [0]{\catcode `\\12\catcode `\$12\catcode
  `\&12\catcode `\#12\catcode `\^12\catcode `\_12\catcode `\%12\relax}%
\providecommand \@@startlink[1]{}%
\providecommand \@@endlink[0]{}%
\providecommand \url  [0]{\begingroup\@sanitize@url \@url }%
\providecommand \@url [1]{\endgroup\@href {#1}{\urlprefix }}%
\providecommand \urlprefix  [0]{URL }%
\providecommand \Eprint [0]{\href }%
\providecommand \doibase [0]{https://doi.org/}%
\providecommand \selectlanguage [0]{\@gobble}%
\providecommand \bibinfo  [0]{\@secondoftwo}%
\providecommand \bibfield  [0]{\@secondoftwo}%
\providecommand \translation [1]{[#1]}%
\providecommand \BibitemOpen [0]{}%
\providecommand \bibitemStop [0]{}%
\providecommand \bibitemNoStop [0]{.\EOS\space}%
\providecommand \EOS [0]{\spacefactor3000\relax}%
\providecommand \BibitemShut  [1]{\csname bibitem#1\endcsname}%
\let\auto@bib@innerbib\@empty
%</preamble>
\bibitem [{\citenamefont {Lorimer}\ \emph {et~al.}(2007)\citenamefont
  {Lorimer}, \citenamefont {Bailes}, \citenamefont {McLaughlin}, \citenamefont
  {Narkevic},\ and\ \citenamefont {Crawford}}]{lorimer2007burst}%
  \BibitemOpen
  \bibfield  {author} {\bibinfo {author} {\bibfnamefont {D.~R.}\ \bibnamefont
  {Lorimer}}, \bibinfo {author} {\bibfnamefont {M.}~\bibnamefont {Bailes}},
  \bibinfo {author} {\bibfnamefont {M.~A.}\ \bibnamefont {McLaughlin}},
  \bibinfo {author} {\bibfnamefont {D.~J.}\ \bibnamefont {Narkevic}},\ and\
  \bibinfo {author} {\bibfnamefont {F.}~\bibnamefont {Crawford}},\ }\bibfield
  {title} {\bibinfo {title} {A bright millisecond radio burst of extragalactic
  origin},\ }\href {https://doi.org/10.1126/science.1147532} {\bibfield
  {journal} {\bibinfo  {journal} {Science}\ }\textbf {\bibinfo {volume}
  {318}},\ \bibinfo {pages} {777} (\bibinfo {year} {2007})}\BibitemShut
  {NoStop}%
\bibitem [{\citenamefont {O'Ryan}\ and\ \citenamefont
  {G{\'o}mez}(2025)}]{oryan2025archive}%
  \BibitemOpen
  \bibfield  {author} {\bibinfo {author} {\bibfnamefont {D.}~\bibnamefont
  {O'Ryan}}\ and\ \bibinfo {author} {\bibfnamefont {P.}~\bibnamefont
  {G{\'o}mez}},\ }\bibfield  {title} {\bibinfo {title} {Identifying
  astrophysical anomalies in 99.6 million source cutouts from the {Hubble}
  legacy archive using {AnomalyMatch}},\ }\href
  {https://doi.org/10.1051/0004-6361/202555512} {\bibfield  {journal} {\bibinfo
   {journal} {Astronomy \& Astrophysics}\ }\textbf {\bibinfo {volume} {704}},\
  \bibinfo {pages} {A227} (\bibinfo {year} {2025})}\BibitemShut {NoStop}%
\bibitem [{\citenamefont {Brydges}\ \emph {et~al.}(2019)\citenamefont
  {Brydges}, \citenamefont {Elben}, \citenamefont {Jurcevic}, \citenamefont
  {Vermersch}, \citenamefont {Maier}, \citenamefont {Lanyon}, \citenamefont
  {Zoller}, \citenamefont {Blatt},\ and\ \citenamefont
  {Roos}}]{brydges2019randomized}%
  \BibitemOpen
  \bibfield  {author} {\bibinfo {author} {\bibfnamefont {T.}~\bibnamefont
  {Brydges}}, \bibinfo {author} {\bibfnamefont {A.}~\bibnamefont {Elben}},
  \bibinfo {author} {\bibfnamefont {P.}~\bibnamefont {Jurcevic}}, \bibinfo
  {author} {\bibfnamefont {B.}~\bibnamefont {Vermersch}}, \bibinfo {author}
  {\bibfnamefont {C.}~\bibnamefont {Maier}}, \bibinfo {author} {\bibfnamefont
  {B.~P.}\ \bibnamefont {Lanyon}}, \bibinfo {author} {\bibfnamefont
  {P.}~\bibnamefont {Zoller}}, \bibinfo {author} {\bibfnamefont
  {R.}~\bibnamefont {Blatt}},\ and\ \bibinfo {author} {\bibfnamefont {C.~F.}\
  \bibnamefont {Roos}},\ }\bibfield  {title} {\bibinfo {title} {Probing
  {R\'enyi} entanglement entropy via randomized measurements},\ }\href
  {https://doi.org/10.1126/science.aau4963} {\bibfield  {journal} {\bibinfo
  {journal} {Science}\ }\textbf {\bibinfo {volume} {364}},\ \bibinfo {pages}
  {260} (\bibinfo {year} {2019})}\BibitemShut {NoStop}%
\bibitem [{\citenamefont {Elben}\ \emph {et~al.}(2020)\citenamefont {Elben},
  \citenamefont {Kueng}, \citenamefont {Huang}, \citenamefont {van Bijnen},
  \citenamefont {Kokail}, \citenamefont {Dalmonte}, \citenamefont {Calabrese},
  \citenamefont {Kraus}, \citenamefont {Preskill}, \citenamefont {Zoller},\
  and\ \citenamefont {Vermersch}}]{elben2020mixed}%
  \BibitemOpen
  \bibfield  {author} {\bibinfo {author} {\bibfnamefont {A.}~\bibnamefont
  {Elben}}, \bibinfo {author} {\bibfnamefont {R.}~\bibnamefont {Kueng}},
  \bibinfo {author} {\bibfnamefont {H.-Y.}\ \bibnamefont {Huang}}, \bibinfo
  {author} {\bibfnamefont {R.}~\bibnamefont {van Bijnen}}, \bibinfo {author}
  {\bibfnamefont {C.}~\bibnamefont {Kokail}}, \bibinfo {author} {\bibfnamefont
  {M.}~\bibnamefont {Dalmonte}}, \bibinfo {author} {\bibfnamefont
  {P.}~\bibnamefont {Calabrese}}, \bibinfo {author} {\bibfnamefont
  {B.}~\bibnamefont {Kraus}}, \bibinfo {author} {\bibfnamefont
  {J.}~\bibnamefont {Preskill}}, \bibinfo {author} {\bibfnamefont
  {P.}~\bibnamefont {Zoller}},\ and\ \bibinfo {author} {\bibfnamefont
  {B.}~\bibnamefont {Vermersch}},\ }\bibfield  {title} {\bibinfo {title}
  {Mixed-state entanglement from local randomized measurements},\ }\href
  {https://doi.org/10.1103/PhysRevLett.125.200501} {\bibfield  {journal}
  {\bibinfo  {journal} {Physical Review Letters}\ }\textbf {\bibinfo {volume}
  {125}},\ \bibinfo {pages} {200501} (\bibinfo {year} {2020})}\BibitemShut
  {NoStop}%
\bibitem [{\citenamefont {H{\"a}ffner}\ \emph {et~al.}(2005)\citenamefont
  {H{\"a}ffner}, \citenamefont {H{\"a}nsel}, \citenamefont {Roos},
  \citenamefont {Benhelm}, \citenamefont {{Chek-al-kar}}, \citenamefont
  {Chwalla}, \citenamefont {K{\"o}rber}, \citenamefont {Rapol}, \citenamefont
  {Riebe}, \citenamefont {Schmidt}, \citenamefont {Becher}, \citenamefont
  {G{\"u}hne}, \citenamefont {D{\"u}r},\ and\ \citenamefont
  {Blatt}}]{haffner2005scalable}%
  \BibitemOpen
  \bibfield  {author} {\bibinfo {author} {\bibfnamefont {H.}~\bibnamefont
  {H{\"a}ffner}}, \bibinfo {author} {\bibfnamefont {W.}~\bibnamefont
  {H{\"a}nsel}}, \bibinfo {author} {\bibfnamefont {C.~F.}\ \bibnamefont
  {Roos}}, \bibinfo {author} {\bibfnamefont {J.}~\bibnamefont {Benhelm}},
  \bibinfo {author} {\bibfnamefont {D.}~\bibnamefont {{Chek-al-kar}}}, \bibinfo
  {author} {\bibfnamefont {M.}~\bibnamefont {Chwalla}}, \bibinfo {author}
  {\bibfnamefont {T.}~\bibnamefont {K{\"o}rber}}, \bibinfo {author}
  {\bibfnamefont {U.~D.}\ \bibnamefont {Rapol}}, \bibinfo {author}
  {\bibfnamefont {M.}~\bibnamefont {Riebe}}, \bibinfo {author} {\bibfnamefont
  {P.~O.}\ \bibnamefont {Schmidt}}, \bibinfo {author} {\bibfnamefont
  {C.}~\bibnamefont {Becher}}, \bibinfo {author} {\bibfnamefont
  {O.}~\bibnamefont {G{\"u}hne}}, \bibinfo {author} {\bibfnamefont
  {W.}~\bibnamefont {D{\"u}r}},\ and\ \bibinfo {author} {\bibfnamefont
  {R.}~\bibnamefont {Blatt}},\ }\bibfield  {title} {\bibinfo {title} {Scalable
  multiparticle entanglement of trapped ions},\ }\href
  {https://doi.org/10.1038/nature04279} {\bibfield  {journal} {\bibinfo
  {journal} {Nature}\ }\textbf {\bibinfo {volume} {438}},\ \bibinfo {pages}
  {643} (\bibinfo {year} {2005})}\BibitemShut {NoStop}%
\bibitem [{\citenamefont {Haah}\ \emph {et~al.}(2017)\citenamefont {Haah},
  \citenamefont {Harrow}, \citenamefont {Ji}, \citenamefont {Wu},\ and\
  \citenamefont {Yu}}]{haah2017tomography}%
  \BibitemOpen
  \bibfield  {author} {\bibinfo {author} {\bibfnamefont {J.}~\bibnamefont
  {Haah}}, \bibinfo {author} {\bibfnamefont {A.~W.}\ \bibnamefont {Harrow}},
  \bibinfo {author} {\bibfnamefont {Z.}~\bibnamefont {Ji}}, \bibinfo {author}
  {\bibfnamefont {X.}~\bibnamefont {Wu}},\ and\ \bibinfo {author}
  {\bibfnamefont {N.}~\bibnamefont {Yu}},\ }\bibfield  {title} {\bibinfo
  {title} {Sample-optimal tomography of quantum states},\ }\href
  {https://doi.org/10.1109/TIT.2017.2719044} {\bibfield  {journal} {\bibinfo
  {journal} {IEEE Transactions on Information Theory}\ }\textbf {\bibinfo
  {volume} {63}},\ \bibinfo {pages} {5628} (\bibinfo {year} {2017})},\ \Eprint
  {https://arxiv.org/abs/1508.01797} {arXiv:1508.01797 [quant-ph]} \BibitemShut
  {NoStop}%
\bibitem [{\citenamefont {O'Donnell}\ and\ \citenamefont
  {Wright}(2016)}]{odonnell2016tomography}%
  \BibitemOpen
  \bibfield  {author} {\bibinfo {author} {\bibfnamefont {R.}~\bibnamefont
  {O'Donnell}}\ and\ \bibinfo {author} {\bibfnamefont {J.}~\bibnamefont
  {Wright}},\ }\bibfield  {title} {\bibinfo {title} {Efficient quantum
  tomography},\ }in\ \href {https://doi.org/10.1145/2897518.2897544} {\emph
  {\bibinfo {booktitle} {Proceedings of the Forty-Eighth Annual ACM Symposium
  on Theory of Computing}}}\ (\bibinfo  {publisher} {ACM},\ \bibinfo {year}
  {2016})\ pp.\ \bibinfo {pages} {899--912},\ \Eprint
  {https://arxiv.org/abs/1508.01907} {arXiv:1508.01907} \BibitemShut {NoStop}%
\bibitem [{\citenamefont {Huang}\ \emph {et~al.}(2020)\citenamefont {Huang},
  \citenamefont {Kueng},\ and\ \citenamefont {Preskill}}]{huang2020}%
  \BibitemOpen
  \bibfield  {author} {\bibinfo {author} {\bibfnamefont {H.-Y.}\ \bibnamefont
  {Huang}}, \bibinfo {author} {\bibfnamefont {R.}~\bibnamefont {Kueng}},\ and\
  \bibinfo {author} {\bibfnamefont {J.}~\bibnamefont {Preskill}},\ }\bibfield
  {title} {\bibinfo {title} {Predicting many properties of a quantum system
  from very few measurements},\ }\href
  {https://doi.org/10.1038/s41567-020-0932-7} {\bibfield  {journal} {\bibinfo
  {journal} {Nature Physics}\ }\textbf {\bibinfo {volume} {16}},\ \bibinfo
  {pages} {1050} (\bibinfo {year} {2020})},\ \Eprint
  {https://arxiv.org/abs/2002.08953} {arXiv:2002.08953} \BibitemShut {NoStop}%
\bibitem [{\citenamefont {Elben}\ \emph {et~al.}(2023)\citenamefont {Elben},
  \citenamefont {Flammia}, \citenamefont {Huang}, \citenamefont {Kueng},
  \citenamefont {Preskill}, \citenamefont {Vermersch},\ and\ \citenamefont
  {Zoller}}]{elben2023toolbox}%
  \BibitemOpen
  \bibfield  {author} {\bibinfo {author} {\bibfnamefont {A.}~\bibnamefont
  {Elben}}, \bibinfo {author} {\bibfnamefont {S.~T.}\ \bibnamefont {Flammia}},
  \bibinfo {author} {\bibfnamefont {H.-Y.}\ \bibnamefont {Huang}}, \bibinfo
  {author} {\bibfnamefont {R.}~\bibnamefont {Kueng}}, \bibinfo {author}
  {\bibfnamefont {J.}~\bibnamefont {Preskill}}, \bibinfo {author}
  {\bibfnamefont {B.}~\bibnamefont {Vermersch}},\ and\ \bibinfo {author}
  {\bibfnamefont {P.}~\bibnamefont {Zoller}},\ }\bibfield  {title} {\bibinfo
  {title} {The randomized measurement toolbox},\ }\href
  {https://doi.org/10.1038/s42254-022-00535-2} {\bibfield  {journal} {\bibinfo
  {journal} {Nature Reviews Physics}\ }\textbf {\bibinfo {volume} {5}},\
  \bibinfo {pages} {9} (\bibinfo {year} {2023})}\BibitemShut {NoStop}%
\bibitem [{\citenamefont {Struchalin}\ \emph {et~al.}(2021)\citenamefont
  {Struchalin}, \citenamefont {Zagorovskii}, \citenamefont {Kovlakov},
  \citenamefont {Straupe},\ and\ \citenamefont
  {Kulik}}]{struchalin2021experimental}%
  \BibitemOpen
  \bibfield  {author} {\bibinfo {author} {\bibfnamefont {G.~I.}\ \bibnamefont
  {Struchalin}}, \bibinfo {author} {\bibfnamefont {{\relax Ya}.~A.}\
  \bibnamefont {Zagorovskii}}, \bibinfo {author} {\bibfnamefont {E.~V.}\
  \bibnamefont {Kovlakov}}, \bibinfo {author} {\bibfnamefont {S.~S.}\
  \bibnamefont {Straupe}},\ and\ \bibinfo {author} {\bibfnamefont {S.~P.}\
  \bibnamefont {Kulik}},\ }\bibfield  {title} {\bibinfo {title} {Experimental
  estimation of quantum state properties from classical shadows},\ }\href
  {https://doi.org/10.1103/PRXQuantum.2.010307} {\bibfield  {journal} {\bibinfo
   {journal} {PRX Quantum}\ }\textbf {\bibinfo {volume} {2}},\ \bibinfo {pages}
  {010307} (\bibinfo {year} {2021})}\BibitemShut {NoStop}%
\bibitem [{\citenamefont {Zhang}\ \emph {et~al.}(2021)\citenamefont {Zhang},
  \citenamefont {Sun}, \citenamefont {Fang}, \citenamefont {Zhang},
  \citenamefont {Yuan},\ and\ \citenamefont {Lu}}]{zhang2021experimental}%
  \BibitemOpen
  \bibfield  {author} {\bibinfo {author} {\bibfnamefont {T.}~\bibnamefont
  {Zhang}}, \bibinfo {author} {\bibfnamefont {J.}~\bibnamefont {Sun}}, \bibinfo
  {author} {\bibfnamefont {X.-X.}\ \bibnamefont {Fang}}, \bibinfo {author}
  {\bibfnamefont {X.-M.}\ \bibnamefont {Zhang}}, \bibinfo {author}
  {\bibfnamefont {X.}~\bibnamefont {Yuan}},\ and\ \bibinfo {author}
  {\bibfnamefont {H.}~\bibnamefont {Lu}},\ }\bibfield  {title} {\bibinfo
  {title} {Experimental quantum state measurement with classical shadows},\
  }\href {https://doi.org/10.1103/PhysRevLett.127.200501} {\bibfield  {journal}
  {\bibinfo  {journal} {Physical Review Letters}\ }\textbf {\bibinfo {volume}
  {127}},\ \bibinfo {pages} {200501} (\bibinfo {year} {2021})}\BibitemShut
  {NoStop}%
\bibitem [{\citenamefont {Fischer}\ \emph {et~al.}(2026)\citenamefont
  {Fischer}, \citenamefont {Bultrini}, \citenamefont {Dao}, \citenamefont
  {Tavernelli},\ and\ \citenamefont {Tacchino}}]{fischer2026qse}%
  \BibitemOpen
  \bibfield  {author} {\bibinfo {author} {\bibfnamefont {L.~E.}\ \bibnamefont
  {Fischer}}, \bibinfo {author} {\bibfnamefont {D.}~\bibnamefont {Bultrini}},
  \bibinfo {author} {\bibfnamefont {T.}~\bibnamefont {Dao}}, \bibinfo {author}
  {\bibfnamefont {I.}~\bibnamefont {Tavernelli}},\ and\ \bibinfo {author}
  {\bibfnamefont {F.}~\bibnamefont {Tacchino}},\ }\bibfield  {title} {\bibinfo
  {title} {Large-scale implementation of quantum subspace expansion with
  classical shadows},\ }\href {https://doi.org/10.1103/2w21-qs38} {\bibfield
  {journal} {\bibinfo  {journal} {Physical Review Letters}\ }\textbf {\bibinfo
  {volume} {137}},\ \bibinfo {pages} {160602} (\bibinfo {year}
  {2026})}\BibitemShut {NoStop}%
\bibitem [{\citenamefont {Dwork}\ \emph
  {et~al.}(2015{\natexlab{a}})\citenamefont {Dwork}, \citenamefont {Feldman},
  \citenamefont {Hardt}, \citenamefont {Pitassi}, \citenamefont {Reingold},\
  and\ \citenamefont {Roth}}]{dwork2015holdout}%
  \BibitemOpen
  \bibfield  {author} {\bibinfo {author} {\bibfnamefont {C.}~\bibnamefont
  {Dwork}}, \bibinfo {author} {\bibfnamefont {V.}~\bibnamefont {Feldman}},
  \bibinfo {author} {\bibfnamefont {M.}~\bibnamefont {Hardt}}, \bibinfo
  {author} {\bibfnamefont {T.}~\bibnamefont {Pitassi}}, \bibinfo {author}
  {\bibfnamefont {O.}~\bibnamefont {Reingold}},\ and\ \bibinfo {author}
  {\bibfnamefont {A.}~\bibnamefont {Roth}},\ }\bibfield  {title} {\bibinfo
  {title} {The reusable holdout: Preserving validity in adaptive data
  analysis},\ }\href {https://doi.org/10.1126/science.aaa9375} {\bibfield
  {journal} {\bibinfo  {journal} {Science}\ }\textbf {\bibinfo {volume}
  {349}},\ \bibinfo {pages} {636} (\bibinfo {year}
  {2015}{\natexlab{a}})}\BibitemShut {NoStop}%
\bibitem [{\citenamefont {Russo}\ and\ \citenamefont
  {Zou}(2020)}]{russo2020overfit}%
  \BibitemOpen
  \bibfield  {author} {\bibinfo {author} {\bibfnamefont {D.}~\bibnamefont
  {Russo}}\ and\ \bibinfo {author} {\bibfnamefont {J.}~\bibnamefont {Zou}},\
  }\bibfield  {title} {\bibinfo {title} {How much does your data exploration
  overfit? {Controlling} bias via information usage},\ }\href
  {https://doi.org/10.1109/TIT.2019.2945779} {\bibfield  {journal} {\bibinfo
  {journal} {IEEE Transactions on Information Theory}\ }\textbf {\bibinfo
  {volume} {66}},\ \bibinfo {pages} {302} (\bibinfo {year} {2020})}\BibitemShut
  {NoStop}%
\bibitem [{\citenamefont {Huang}\ \emph {et~al.}(2026)\citenamefont {Huang},
  \citenamefont {Lewis}, \citenamefont {Huang},\ and\ \citenamefont
  {Preskill}}]{huang2026}%
  \BibitemOpen
  \bibfield  {author} {\bibinfo {author} {\bibfnamefont {J.}~\bibnamefont
  {Huang}}, \bibinfo {author} {\bibfnamefont {L.}~\bibnamefont {Lewis}},
  \bibinfo {author} {\bibfnamefont {H.-Y.}\ \bibnamefont {Huang}},\ and\
  \bibinfo {author} {\bibfnamefont {J.}~\bibnamefont {Preskill}},\ }\bibfield
  {title} {\bibinfo {title} {Predicting adaptively chosen observables in
  quantum systems},\ }\href {https://doi.org/10.1103/xhn1-vnp9} {\bibfield
  {journal} {\bibinfo  {journal} {PRX Quantum}\ }\textbf {\bibinfo {volume}
  {7}},\ \bibinfo {pages} {010347} (\bibinfo {year} {2026})},\ \Eprint
  {https://arxiv.org/abs/2410.15501} {arXiv:2410.15501 [quant-ph]} \BibitemShut
  {NoStop}%
\bibitem [{\citenamefont {Dwork}\ \emph
  {et~al.}(2015{\natexlab{b}})\citenamefont {Dwork}, \citenamefont {Feldman},
  \citenamefont {Hardt}, \citenamefont {Pitassi}, \citenamefont {Reingold},\
  and\ \citenamefont {Roth}}]{dwork2015stoc}%
  \BibitemOpen
  \bibfield  {author} {\bibinfo {author} {\bibfnamefont {C.}~\bibnamefont
  {Dwork}}, \bibinfo {author} {\bibfnamefont {V.}~\bibnamefont {Feldman}},
  \bibinfo {author} {\bibfnamefont {M.}~\bibnamefont {Hardt}}, \bibinfo
  {author} {\bibfnamefont {T.}~\bibnamefont {Pitassi}}, \bibinfo {author}
  {\bibfnamefont {O.}~\bibnamefont {Reingold}},\ and\ \bibinfo {author}
  {\bibfnamefont {A.~L.}\ \bibnamefont {Roth}},\ }\bibfield  {title} {\bibinfo
  {title} {Preserving statistical validity in adaptive data analysis},\ }in\
  \href {https://doi.org/10.1145/2746539.2746580} {\emph {\bibinfo {booktitle}
  {Proceedings of the Forty-Seventh Annual ACM Symposium on Theory of
  Computing}}}\ (\bibinfo  {publisher} {ACM},\ \bibinfo {year} {2015})\ pp.\
  \bibinfo {pages} {117--126}\BibitemShut {NoStop}%
\bibitem [{\citenamefont {Bassily}\ \emph {et~al.}(2021)\citenamefont
  {Bassily}, \citenamefont {Nissim}, \citenamefont {Smith}, \citenamefont
  {Steinke}, \citenamefont {Stemmer},\ and\ \citenamefont
  {Ullman}}]{bassily2021stability}%
  \BibitemOpen
  \bibfield  {author} {\bibinfo {author} {\bibfnamefont {R.}~\bibnamefont
  {Bassily}}, \bibinfo {author} {\bibfnamefont {K.}~\bibnamefont {Nissim}},
  \bibinfo {author} {\bibfnamefont {A.}~\bibnamefont {Smith}}, \bibinfo
  {author} {\bibfnamefont {T.}~\bibnamefont {Steinke}}, \bibinfo {author}
  {\bibfnamefont {U.}~\bibnamefont {Stemmer}},\ and\ \bibinfo {author}
  {\bibfnamefont {J.}~\bibnamefont {Ullman}},\ }\bibfield  {title} {\bibinfo
  {title} {Algorithmic stability for adaptive data analysis},\ }\href
  {https://doi.org/10.1137/16M1103646} {\bibfield  {journal} {\bibinfo
  {journal} {SIAM Journal on Computing}\ }\textbf {\bibinfo {volume} {50}},\
  \bibinfo {pages} {STOC16{\textendash}377} (\bibinfo {year}
  {2021})}\BibitemShut {NoStop}%
\bibitem [{\citenamefont {Feldman}\ and\ \citenamefont
  {Steinke}(2017)}]{feldman2017}%
  \BibitemOpen
  \bibfield  {author} {\bibinfo {author} {\bibfnamefont {V.}~\bibnamefont
  {Feldman}}\ and\ \bibinfo {author} {\bibfnamefont {T.}~\bibnamefont
  {Steinke}},\ }\bibfield  {title} {\bibinfo {title} {Generalization for
  adaptively-chosen estimators via stable median},\ }in\ \href
  {https://proceedings.mlr.press/v65/feldman17a.html} {\emph {\bibinfo
  {booktitle} {Proceedings of the 2017 Conference on Learning Theory}}},\
  \bibinfo {series} {Proceedings of Machine Learning Research}, Vol.~\bibinfo
  {volume} {65}\ (\bibinfo {year} {2017})\ pp.\ \bibinfo {pages}
  {728--757}\BibitemShut {NoStop}%
\bibitem [{\citenamefont {Feldman}\ and\ \citenamefont
  {Steinke}(2018)}]{feldman2018}%
  \BibitemOpen
  \bibfield  {author} {\bibinfo {author} {\bibfnamefont {V.}~\bibnamefont
  {Feldman}}\ and\ \bibinfo {author} {\bibfnamefont {T.}~\bibnamefont
  {Steinke}},\ }\bibfield  {title} {\bibinfo {title} {Calibrating noise to
  variance in adaptive data analysis},\ }in\ \href
  {https://proceedings.mlr.press/v75/feldman18a.html} {\emph {\bibinfo
  {booktitle} {Proceedings of the 31st Conference on Learning Theory}}},\
  \bibinfo {series} {Proceedings of Machine Learning Research}, Vol.~\bibinfo
  {volume} {75}\ (\bibinfo {year} {2018})\ pp.\ \bibinfo {pages}
  {535--544}\BibitemShut {NoStop}%
\bibitem [{\citenamefont {Aaronson}\ \emph {et~al.}(2018)\citenamefont
  {Aaronson}, \citenamefont {Chen}, \citenamefont {Hazan}, \citenamefont
  {Kale},\ and\ \citenamefont {Nayak}}]{aaronson2018online}%
  \BibitemOpen
  \bibfield  {author} {\bibinfo {author} {\bibfnamefont {S.}~\bibnamefont
  {Aaronson}}, \bibinfo {author} {\bibfnamefont {X.}~\bibnamefont {Chen}},
  \bibinfo {author} {\bibfnamefont {E.}~\bibnamefont {Hazan}}, \bibinfo
  {author} {\bibfnamefont {S.}~\bibnamefont {Kale}},\ and\ \bibinfo {author}
  {\bibfnamefont {A.}~\bibnamefont {Nayak}},\ }\bibfield  {title} {\bibinfo
  {title} {Online learning of quantum states},\ }in\ \href
  {https://proceedings.neurips.cc/paper_files/paper/2018/hash/c1a3d34711ab5d85335331ca0e57f067-Abstract.html}
  {\emph {\bibinfo {booktitle} {Advances in Neural Information Processing
  Systems}}},\ Vol.~\bibinfo {volume} {31}\ (\bibinfo  {publisher} {Curran
  Associates, Inc.},\ \bibinfo {year} {2018})\ pp.\ \bibinfo {pages}
  {8962--8972}\BibitemShut {NoStop}%
\bibitem [{\citenamefont {Yang}\ \emph {et~al.}(2020)\citenamefont {Yang},
  \citenamefont {Jiang}, \citenamefont {Zhang},\ and\ \citenamefont
  {Sun}}]{yang2020online}%
  \BibitemOpen
  \bibfield  {author} {\bibinfo {author} {\bibfnamefont {F.}~\bibnamefont
  {Yang}}, \bibinfo {author} {\bibfnamefont {J.}~\bibnamefont {Jiang}},
  \bibinfo {author} {\bibfnamefont {J.}~\bibnamefont {Zhang}},\ and\ \bibinfo
  {author} {\bibfnamefont {X.}~\bibnamefont {Sun}},\ }\bibfield  {title}
  {\bibinfo {title} {Revisiting online quantum state learning},\ }\href
  {https://doi.org/10.1609/aaai.v34i04.6136} {\bibfield  {journal} {\bibinfo
  {journal} {Proceedings of the AAAI Conference on Artificial Intelligence}\
  }\textbf {\bibinfo {volume} {34}},\ \bibinfo {pages} {6607} (\bibinfo {year}
  {2020})}\BibitemShut {NoStop}%
\bibitem [{\citenamefont {Huh}(2026)}]{huh2026}%
  \BibitemOpen
  \bibfield  {author} {\bibinfo {author} {\bibfnamefont {J.~S.}\ \bibnamefont
  {Huh}},\ }\href {https://arxiv.org/abs/2602.07732v3} {\bibinfo {title}
  {Efficient adaptive data analysis over dense data distributions}} (\bibinfo
  {year} {2026}),\ \bibinfo {note} {accepted at NeurIPS 2026; camera-ready
  version, arXiv v3, 22 November 2026},\ \Eprint
  {https://arxiv.org/abs/2602.07732} {arXiv:2602.07732 [cs.LG]} \BibitemShut
  {NoStop}%
\bibitem [{\citenamefont {Dwork}\ and\ \citenamefont {Roth}(2014)}]{dwork2014}%
  \BibitemOpen
  \bibfield  {author} {\bibinfo {author} {\bibfnamefont {C.}~\bibnamefont
  {Dwork}}\ and\ \bibinfo {author} {\bibfnamefont {A.}~\bibnamefont {Roth}},\
  }\bibfield  {title} {\bibinfo {title} {The algorithmic foundations of
  differential privacy},\ }\href {https://doi.org/10.1561/0400000042}
  {\bibfield  {journal} {\bibinfo  {journal} {Foundations and Trends in
  Theoretical Computer Science}\ }\textbf {\bibinfo {volume} {9}},\ \bibinfo
  {pages} {211} (\bibinfo {year} {2014})}\BibitemShut {NoStop}%
\bibitem [{\citenamefont {Chen}\ \emph {et~al.}(2025)\citenamefont {Chen},
  \citenamefont {Zeng}, \citenamefont {Zhao}, \citenamefont {Ma},\ and\
  \citenamefont {Zhou}}]{chen2025subspace}%
  \BibitemOpen
  \bibfield  {author} {\bibinfo {author} {\bibfnamefont {J.}~\bibnamefont
  {Chen}}, \bibinfo {author} {\bibfnamefont {P.}~\bibnamefont {Zeng}}, \bibinfo
  {author} {\bibfnamefont {Q.}~\bibnamefont {Zhao}}, \bibinfo {author}
  {\bibfnamefont {X.}~\bibnamefont {Ma}},\ and\ \bibinfo {author}
  {\bibfnamefont {Y.}~\bibnamefont {Zhou}},\ }\bibfield  {title} {\bibinfo
  {title} {Quantum subspace verification for error correction codes},\ }\href
  {https://doi.org/10.1103/fyw6-lq1l} {\bibfield  {journal} {\bibinfo
  {journal} {PRX Quantum}\ }\textbf {\bibinfo {volume} {6}},\ \bibinfo {pages}
  {040353} (\bibinfo {year} {2025})}\BibitemShut {NoStop}%
\bibitem [{\citenamefont {Ippoliti}\ \emph {et~al.}(2023)\citenamefont
  {Ippoliti}, \citenamefont {Li}, \citenamefont {Rakovszky},\ and\
  \citenamefont {Khemani}}]{ippoliti2023depth}%
  \BibitemOpen
  \bibfield  {author} {\bibinfo {author} {\bibfnamefont {M.}~\bibnamefont
  {Ippoliti}}, \bibinfo {author} {\bibfnamefont {Y.}~\bibnamefont {Li}},
  \bibinfo {author} {\bibfnamefont {T.}~\bibnamefont {Rakovszky}},\ and\
  \bibinfo {author} {\bibfnamefont {V.}~\bibnamefont {Khemani}},\ }\bibfield
  {title} {\bibinfo {title} {Operator relaxation and the optimal depth of
  classical shadows},\ }\href {https://doi.org/10.1103/PhysRevLett.130.230403}
  {\bibfield  {journal} {\bibinfo  {journal} {Physical Review Letters}\
  }\textbf {\bibinfo {volume} {130}},\ \bibinfo {pages} {230403} (\bibinfo
  {year} {2023})}\BibitemShut {NoStop}%
\bibitem [{\citenamefont {Wang}\ and\ \citenamefont {Cui}(2024)}]{wang2024mub}%
  \BibitemOpen
  \bibfield  {author} {\bibinfo {author} {\bibfnamefont {Y.}~\bibnamefont
  {Wang}}\ and\ \bibinfo {author} {\bibfnamefont {W.}~\bibnamefont {Cui}},\
  }\bibfield  {title} {\bibinfo {title} {Classical shadow tomography with
  mutually unbiased bases},\ }\href
  {https://doi.org/10.1103/PhysRevA.109.062406} {\bibfield  {journal} {\bibinfo
   {journal} {Physical Review A}\ }\textbf {\bibinfo {volume} {109}},\ \bibinfo
  {pages} {062406} (\bibinfo {year} {2024})}\BibitemShut {NoStop}%
\bibitem [{\citenamefont {Zhang}\ \emph {et~al.}(2024)\citenamefont {Zhang},
  \citenamefont {Liu},\ and\ \citenamefont {Zhou}}]{zhang2024minimal}%
  \BibitemOpen
  \bibfield  {author} {\bibinfo {author} {\bibfnamefont {Q.}~\bibnamefont
  {Zhang}}, \bibinfo {author} {\bibfnamefont {Q.}~\bibnamefont {Liu}},\ and\
  \bibinfo {author} {\bibfnamefont {Y.}~\bibnamefont {Zhou}},\ }\bibfield
  {title} {\bibinfo {title} {Minimal-{Clifford} shadow estimation by mutually
  unbiased bases},\ }\href {https://doi.org/10.1103/PhysRevApplied.21.064001}
  {\bibfield  {journal} {\bibinfo  {journal} {Physical Review Applied}\
  }\textbf {\bibinfo {volume} {21}},\ \bibinfo {pages} {064001} (\bibinfo
  {year} {2024})}\BibitemShut {NoStop}%
\bibitem [{\citenamefont {Innocenti}\ \emph {et~al.}(2023)\citenamefont
  {Innocenti}, \citenamefont {Lorenzo}, \citenamefont {Palmisano},
  \citenamefont {Albarelli}, \citenamefont {Ferraro}, \citenamefont
  {Paternostro},\ and\ \citenamefont {Palma}}]{innocenti2023frames}%
  \BibitemOpen
  \bibfield  {author} {\bibinfo {author} {\bibfnamefont {L.}~\bibnamefont
  {Innocenti}}, \bibinfo {author} {\bibfnamefont {S.}~\bibnamefont {Lorenzo}},
  \bibinfo {author} {\bibfnamefont {I.}~\bibnamefont {Palmisano}}, \bibinfo
  {author} {\bibfnamefont {F.}~\bibnamefont {Albarelli}}, \bibinfo {author}
  {\bibfnamefont {A.}~\bibnamefont {Ferraro}}, \bibinfo {author} {\bibfnamefont
  {M.}~\bibnamefont {Paternostro}},\ and\ \bibinfo {author} {\bibfnamefont
  {G.~M.}\ \bibnamefont {Palma}},\ }\bibfield  {title} {\bibinfo {title}
  {Shadow tomography on general measurement frames},\ }\href
  {https://doi.org/10.1103/PRXQuantum.4.040328} {\bibfield  {journal} {\bibinfo
   {journal} {PRX Quantum}\ }\textbf {\bibinfo {volume} {4}},\ \bibinfo {pages}
  {040328} (\bibinfo {year} {2023})}\BibitemShut {NoStop}%
\bibitem [{\citenamefont {Bertoni}\ \emph {et~al.}(2024)\citenamefont
  {Bertoni}, \citenamefont {Haferkamp}, \citenamefont {Hinsche}, \citenamefont
  {Ioannou}, \citenamefont {Eisert},\ and\ \citenamefont
  {Pashayan}}]{bertoni2024shallow}%
  \BibitemOpen
  \bibfield  {author} {\bibinfo {author} {\bibfnamefont {C.}~\bibnamefont
  {Bertoni}}, \bibinfo {author} {\bibfnamefont {J.}~\bibnamefont {Haferkamp}},
  \bibinfo {author} {\bibfnamefont {M.}~\bibnamefont {Hinsche}}, \bibinfo
  {author} {\bibfnamefont {M.}~\bibnamefont {Ioannou}}, \bibinfo {author}
  {\bibfnamefont {J.}~\bibnamefont {Eisert}},\ and\ \bibinfo {author}
  {\bibfnamefont {H.}~\bibnamefont {Pashayan}},\ }\bibfield  {title} {\bibinfo
  {title} {Shallow shadows: Expectation estimation using low-depth random
  {Clifford} circuits},\ }\href
  {https://doi.org/10.1103/PhysRevLett.133.020602} {\bibfield  {journal}
  {\bibinfo  {journal} {Physical Review Letters}\ }\textbf {\bibinfo {volume}
  {133}},\ \bibinfo {pages} {020602} (\bibinfo {year} {2024})}\BibitemShut
  {NoStop}%
\bibitem [{\citenamefont {Hearth}\ \emph {et~al.}(2024)\citenamefont {Hearth},
  \citenamefont {Flynn}, \citenamefont {Chandran},\ and\ \citenamefont
  {Laumann}}]{hearth2024number}%
  \BibitemOpen
  \bibfield  {author} {\bibinfo {author} {\bibfnamefont {S.~N.}\ \bibnamefont
  {Hearth}}, \bibinfo {author} {\bibfnamefont {M.~O.}\ \bibnamefont {Flynn}},
  \bibinfo {author} {\bibfnamefont {A.}~\bibnamefont {Chandran}},\ and\
  \bibinfo {author} {\bibfnamefont {C.~R.}\ \bibnamefont {Laumann}},\
  }\bibfield  {title} {\bibinfo {title} {Efficient local classical shadow
  tomography with number conservation},\ }\href
  {https://doi.org/10.1103/PhysRevLett.133.060802} {\bibfield  {journal}
  {\bibinfo  {journal} {Physical Review Letters}\ }\textbf {\bibinfo {volume}
  {133}},\ \bibinfo {pages} {060802} (\bibinfo {year} {2024})}\BibitemShut
  {NoStop}%
\bibitem [{\citenamefont {Wang}(2025{\natexlab{a}})}]{wang2025qudit}%
  \BibitemOpen
  \bibfield  {author} {\bibinfo {author} {\bibfnamefont {Y.}~\bibnamefont
  {Wang}},\ }\bibfield  {title} {\bibinfo {title} {Quantum advantage via
  efficient postprocessing on qudit classical shadow tomography},\ }\href
  {https://doi.org/10.1103/92ky-ln8f} {\bibfield  {journal} {\bibinfo
  {journal} {Physical Review Letters}\ }\textbf {\bibinfo {volume} {135}},\
  \bibinfo {pages} {200601} (\bibinfo {year} {2025}{\natexlab{a}})}\BibitemShut
  {NoStop}%
\bibitem [{\citenamefont {King}\ \emph {et~al.}(2025)\citenamefont {King},
  \citenamefont {Gosset}, \citenamefont {Kothari},\ and\ \citenamefont
  {Babbush}}]{king2025triply}%
  \BibitemOpen
  \bibfield  {author} {\bibinfo {author} {\bibfnamefont {R.}~\bibnamefont
  {King}}, \bibinfo {author} {\bibfnamefont {D.}~\bibnamefont {Gosset}},
  \bibinfo {author} {\bibfnamefont {R.}~\bibnamefont {Kothari}},\ and\ \bibinfo
  {author} {\bibfnamefont {R.}~\bibnamefont {Babbush}},\ }\bibfield  {title}
  {\bibinfo {title} {Triply efficient shadow tomography},\ }\href
  {https://doi.org/10.1103/PRXQuantum.6.010336} {\bibfield  {journal} {\bibinfo
   {journal} {PRX Quantum}\ }\textbf {\bibinfo {volume} {6}},\ \bibinfo {pages}
  {010336} (\bibinfo {year} {2025})}\BibitemShut {NoStop}%
\bibitem [{\citenamefont {Wang}(2025{\natexlab{b}})}]{wang2025direct}%
  \BibitemOpen
  \bibfield  {author} {\bibinfo {author} {\bibfnamefont {Y.}~\bibnamefont
  {Wang}},\ }\href {https://arxiv.org/abs/2505.15243} {\bibinfo {title} {Direct
  reconstruction of the quantum density matrix elements with classical shadow
  tomography}} (\bibinfo {year} {2025}{\natexlab{b}}),\ \Eprint
  {https://arxiv.org/abs/2505.15243} {arXiv:2505.15243 [quant-ph]} \BibitemShut
  {NoStop}%
\bibitem [{\citenamefont {Aaronson}(2020)}]{aaronson2018shadow}%
  \BibitemOpen
  \bibfield  {author} {\bibinfo {author} {\bibfnamefont {S.}~\bibnamefont
  {Aaronson}},\ }\bibfield  {title} {\bibinfo {title} {Shadow tomography of
  quantum states},\ }\href {https://doi.org/10.1137/18M120275X} {\bibfield
  {journal} {\bibinfo  {journal} {SIAM Journal on Computing}\ }\textbf
  {\bibinfo {volume} {49}},\ \bibinfo {pages} {STOC18{\textendash}368}
  (\bibinfo {year} {2020})}\BibitemShut {NoStop}%
\bibitem [{\citenamefont {Chen}\ \emph {et~al.}(2023)\citenamefont {Chen},
  \citenamefont {Huang}, \citenamefont {Li}, \citenamefont {Liu},\ and\
  \citenamefont {Sellke}}]{chen2023adaptivity}%
  \BibitemOpen
  \bibfield  {author} {\bibinfo {author} {\bibfnamefont {S.}~\bibnamefont
  {Chen}}, \bibinfo {author} {\bibfnamefont {B.}~\bibnamefont {Huang}},
  \bibinfo {author} {\bibfnamefont {J.}~\bibnamefont {Li}}, \bibinfo {author}
  {\bibfnamefont {A.}~\bibnamefont {Liu}},\ and\ \bibinfo {author}
  {\bibfnamefont {M.}~\bibnamefont {Sellke}},\ }\bibfield  {title} {\bibinfo
  {title} {When does adaptivity help for quantum state learning?},\ }in\ \href
  {https://doi.org/10.1109/FOCS57990.2023.00029} {\emph {\bibinfo {booktitle}
  {2023 IEEE 64th Annual Symposium on Foundations of Computer Science
  (FOCS)}}}\ (\bibinfo  {publisher} {IEEE},\ \bibinfo {year} {2023})\ pp.\
  \bibinfo {pages} {391--404},\ \Eprint {https://arxiv.org/abs/2206.05265}
  {arXiv:2206.05265} \BibitemShut {NoStop}%
\bibitem [{\citenamefont {Scharnhorst}\ \emph {et~al.}(2025)\citenamefont
  {Scharnhorst}, \citenamefont {Spilecki},\ and\ \citenamefont
  {Wright}}]{scharnhorst2025tomography}%
  \BibitemOpen
  \bibfield  {author} {\bibinfo {author} {\bibfnamefont {T.}~\bibnamefont
  {Scharnhorst}}, \bibinfo {author} {\bibfnamefont {J.}~\bibnamefont
  {Spilecki}},\ and\ \bibinfo {author} {\bibfnamefont {J.}~\bibnamefont
  {Wright}},\ }\href {https://doi.org/10.48550/arXiv.2510.07699} {\bibinfo
  {title} {Optimal lower bounds for quantum state tomography}} (\bibinfo {year}
  {2025}),\ \Eprint {https://arxiv.org/abs/2510.07699} {arXiv:2510.07699
  [quant-ph]} \BibitemShut {NoStop}%
\bibitem [{\citenamefont {Zhu}(2017)}]{zhu2017}%
  \BibitemOpen
  \bibfield  {author} {\bibinfo {author} {\bibfnamefont {H.}~\bibnamefont
  {Zhu}},\ }\bibfield  {title} {\bibinfo {title} {Multiqubit {Clifford} groups
  are unitary 3-designs},\ }\href {https://doi.org/10.1103/PhysRevA.96.062336}
  {\bibfield  {journal} {\bibinfo  {journal} {Physical Review A}\ }\textbf
  {\bibinfo {volume} {96}},\ \bibinfo {pages} {062336} (\bibinfo {year}
  {2017})},\ \Eprint {https://arxiv.org/abs/1510.02619} {arXiv:1510.02619}
  \BibitemShut {NoStop}%
\bibitem [{\citenamefont {Flammia}\ and\ \citenamefont
  {Liu}(2011)}]{flammia2011direct}%
  \BibitemOpen
  \bibfield  {author} {\bibinfo {author} {\bibfnamefont {S.~T.}\ \bibnamefont
  {Flammia}}\ and\ \bibinfo {author} {\bibfnamefont {Y.-K.}\ \bibnamefont
  {Liu}},\ }\bibfield  {title} {\bibinfo {title} {Direct fidelity estimation
  from few {Pauli} measurements},\ }\href
  {https://doi.org/10.1103/PhysRevLett.106.230501} {\bibfield  {journal}
  {\bibinfo  {journal} {Physical Review Letters}\ }\textbf {\bibinfo {volume}
  {106}},\ \bibinfo {pages} {230501} (\bibinfo {year} {2011})}\BibitemShut
  {NoStop}%
\bibitem [{\citenamefont {da~Silva}\ \emph {et~al.}(2011)\citenamefont
  {da~Silva}, \citenamefont {Landon-Cardinal},\ and\ \citenamefont
  {Poulin}}]{dasilva2011practical}%
  \BibitemOpen
  \bibfield  {author} {\bibinfo {author} {\bibfnamefont {M.~P.}\ \bibnamefont
  {da~Silva}}, \bibinfo {author} {\bibfnamefont {O.}~\bibnamefont
  {Landon-Cardinal}},\ and\ \bibinfo {author} {\bibfnamefont {D.}~\bibnamefont
  {Poulin}},\ }\bibfield  {title} {\bibinfo {title} {Practical characterization
  of quantum devices without tomography},\ }\href
  {https://doi.org/10.1103/PhysRevLett.107.210404} {\bibfield  {journal}
  {\bibinfo  {journal} {Physical Review Letters}\ }\textbf {\bibinfo {volume}
  {107}},\ \bibinfo {pages} {210404} (\bibinfo {year} {2011})}\BibitemShut
  {NoStop}%
\bibitem [{\citenamefont {Jeronimo}\ \emph {et~al.}(2026)\citenamefont
  {Jeronimo}, \citenamefont {Huang},\ and\ \citenamefont {Liu}}]{jeronimo2026}%
  \BibitemOpen
  \bibfield  {author} {\bibinfo {author} {\bibfnamefont {F.~G.}\ \bibnamefont
  {Jeronimo}}, \bibinfo {author} {\bibfnamefont {Q.}~\bibnamefont {Huang}},\
  and\ \bibinfo {author} {\bibfnamefont {L.}~\bibnamefont {Liu}},\ }\href
  {https://arxiv.org/abs/2608.06345v3} {\bibinfo {title} {Dimension-free
  polylogarithmic quantum shadow tomography}} (\bibinfo {year} {2026}),\
  \bibinfo {note} {version 3, 30 September 2026},\ \Eprint
  {https://arxiv.org/abs/2608.06345} {arXiv:2608.06345 [quant-ph]} \BibitemShut
  {NoStop}%
\bibitem [{\citenamefont {Grewal}\ \emph {et~al.}(2026)\citenamefont {Grewal},
  \citenamefont {Pelecanos}, \citenamefont {Spilecki}, \citenamefont {Tang},\
  and\ \citenamefont {Wright}}]{grewal2026shadow}%
  \BibitemOpen
  \bibfield  {author} {\bibinfo {author} {\bibfnamefont {S.}~\bibnamefont
  {Grewal}}, \bibinfo {author} {\bibfnamefont {A.}~\bibnamefont {Pelecanos}},
  \bibinfo {author} {\bibfnamefont {J.}~\bibnamefont {Spilecki}}, \bibinfo
  {author} {\bibfnamefont {E.}~\bibnamefont {Tang}},\ and\ \bibinfo {author}
  {\bibfnamefont {J.}~\bibnamefont {Wright}},\ }\href
  {https://arxiv.org/abs/2610.06781v1} {\bibinfo {title} {Pretty good shadow
  tomography}} (\bibinfo {year} {2026}),\ \bibinfo {note} {version 1, 5 October
  2026},\ \Eprint {https://arxiv.org/abs/2610.06781} {arXiv:2610.06781
  [quant-ph]} \BibitemShut {NoStop}%
\bibitem [{\citenamefont {Chen}\ \emph
  {et~al.}(2026{\natexlab{a}})\citenamefont {Chen}, \citenamefont {O'Donnell},
  \citenamefont {Pelecanos},\ and\ \citenamefont {Wright}}]{chenonline2026}%
  \BibitemOpen
  \bibfield  {author} {\bibinfo {author} {\bibfnamefont {S.}~\bibnamefont
  {Chen}}, \bibinfo {author} {\bibfnamefont {R.}~\bibnamefont {O'Donnell}},
  \bibinfo {author} {\bibfnamefont {A.}~\bibnamefont {Pelecanos}},\ and\
  \bibinfo {author} {\bibfnamefont {J.}~\bibnamefont {Wright}},\ }\href
  {https://arxiv.org/abs/2607.29686v2} {\bibinfo {title} {Online shadow
  tomography matching the classical bounds}} (\bibinfo {year}
  {2026}{\natexlab{a}}),\ \bibinfo {note} {version 2, 6 August 2026},\ \Eprint
  {https://arxiv.org/abs/2607.29686} {arXiv:2607.29686 [quant-ph]} \BibitemShut
  {NoStop}%
\bibitem [{\citenamefont {Chen}\ \emph
  {et~al.}(2026{\natexlab{b}})\citenamefont {Chen}, \citenamefont {Gong},\ and\
  \citenamefont {Zhou}}]{chengongzhou2026}%
  \BibitemOpen
  \bibfield  {author} {\bibinfo {author} {\bibfnamefont {S.}~\bibnamefont
  {Chen}}, \bibinfo {author} {\bibfnamefont {W.}~\bibnamefont {Gong}},\ and\
  \bibinfo {author} {\bibfnamefont {S.}~\bibnamefont {Zhou}},\ }\bibfield
  {title} {\bibinfo {title} {Instance-optimal high-precision shadow tomography
  with few-copy measurements: A metrological approach},\ }in\ \href
  {https://arxiv.org/abs/2602.04952v3} {\emph {\bibinfo {booktitle}
  {Proceedings of the 39th Annual Conference on Learning Theory}}},\ \bibinfo
  {series} {Proceedings of Machine Learning Research}, Vol.\ \bibinfo {volume}
  {336}\ (\bibinfo {year} {2026})\ pp.\ \bibinfo {pages} {1115--1185},\
  \bibinfo {note} {see also arXiv version 3, 24 November 2026},\ \Eprint
  {https://arxiv.org/abs/2602.04952} {arXiv:2602.04952} \BibitemShut {NoStop}%
\bibitem [{\citenamefont {Gribelyuk}\ \emph {et~al.}(2026)\citenamefont
  {Gribelyuk}, \citenamefont {Lin}, \citenamefont {Lyu}, \citenamefont {Majid},
  \citenamefont {Woodruff}, \citenamefont {Yu},\ and\ \citenamefont
  {Zhou}}]{gribelyuk2026}%
  \BibitemOpen
  \bibfield  {author} {\bibinfo {author} {\bibfnamefont {E.}~\bibnamefont
  {Gribelyuk}}, \bibinfo {author} {\bibfnamefont {H.}~\bibnamefont {Lin}},
  \bibinfo {author} {\bibfnamefont {X.}~\bibnamefont {Lyu}}, \bibinfo {author}
  {\bibfnamefont {M.}~\bibnamefont {Majid}}, \bibinfo {author} {\bibfnamefont
  {D.~P.}\ \bibnamefont {Woodruff}}, \bibinfo {author} {\bibfnamefont
  {H.}~\bibnamefont {Yu}},\ and\ \bibinfo {author} {\bibfnamefont
  {S.}~\bibnamefont {Zhou}},\ }\href {https://arxiv.org/abs/2611.08699}
  {\bibinfo {title} {Adaptive data analysis and adversarial robustness on
  insertion-deletion streams}} (\bibinfo {year} {2026}),\ \bibinfo {note}
  {version 1, 5 November 2026},\ \Eprint {https://arxiv.org/abs/2611.08699}
  {arXiv:2611.08699 [cs.DS]} \BibitemShut {NoStop}%
\bibitem [{\citenamefont {Aaronson}\ and\ \citenamefont
  {Gottesman}(2004)}]{aaronson2004}%
  \BibitemOpen
  \bibfield  {author} {\bibinfo {author} {\bibfnamefont {S.}~\bibnamefont
  {Aaronson}}\ and\ \bibinfo {author} {\bibfnamefont {D.}~\bibnamefont
  {Gottesman}},\ }\bibfield  {title} {\bibinfo {title} {Improved simulation of
  stabilizer circuits},\ }\href {https://doi.org/10.1103/PhysRevA.70.052328}
  {\bibfield  {journal} {\bibinfo  {journal} {Physical Review A}\ }\textbf
  {\bibinfo {volume} {70}},\ \bibinfo {pages} {052328} (\bibinfo {year}
  {2004})},\ \Eprint {https://arxiv.org/abs/quant-ph/0406196}
  {arXiv:quant-ph/0406196} \BibitemShut {NoStop}%
\bibitem [{\citenamefont {Gupta}\ \emph {et~al.}(2012)\citenamefont {Gupta},
  \citenamefont {Roth},\ and\ \citenamefont {Ullman}}]{gupta2012}%
  \BibitemOpen
  \bibfield  {author} {\bibinfo {author} {\bibfnamefont {A.}~\bibnamefont
  {Gupta}}, \bibinfo {author} {\bibfnamefont {A.}~\bibnamefont {Roth}},\ and\
  \bibinfo {author} {\bibfnamefont {J.}~\bibnamefont {Ullman}},\ }\bibfield
  {title} {\bibinfo {title} {Iterative constructions and private data
  release},\ }in\ \href {https://doi.org/10.1007/978-3-642-28914-9_19} {\emph
  {\bibinfo {booktitle} {Theory of Cryptography (TCC 2012)}}},\ \bibinfo
  {series} {Lecture Notes in Computer Science}, Vol.\ \bibinfo {volume} {7194}\
  (\bibinfo {year} {2012})\ pp.\ \bibinfo {pages} {339--356},\ \Eprint
  {https://arxiv.org/abs/1107.3731} {arXiv:1107.3731} \BibitemShut {NoStop}%
\bibitem [{\citenamefont {Kakade}\ \emph {et~al.}(2012)\citenamefont {Kakade},
  \citenamefont {Shalev-Shwartz},\ and\ \citenamefont {Tewari}}]{kakade2012}%
  \BibitemOpen
  \bibfield  {author} {\bibinfo {author} {\bibfnamefont {S.~M.}\ \bibnamefont
  {Kakade}}, \bibinfo {author} {\bibfnamefont {S.}~\bibnamefont
  {Shalev-Shwartz}},\ and\ \bibinfo {author} {\bibfnamefont {A.}~\bibnamefont
  {Tewari}},\ }\bibfield  {title} {\bibinfo {title} {Regularization techniques
  for learning with matrices},\ }\href
  {https://jmlr.org/papers/v13/kakade12a.html} {\bibfield  {journal} {\bibinfo
  {journal} {Journal of Machine Learning Research}\ }\textbf {\bibinfo {volume}
  {13}},\ \bibinfo {pages} {1865} (\bibinfo {year} {2012})}\BibitemShut
  {NoStop}%
\bibitem [{\citenamefont {Svetlichnyy}(2026)}]{svetlichnyy2026}%
  \BibitemOpen
  \bibfield  {author} {\bibinfo {author} {\bibfnamefont {P.}~\bibnamefont
  {Svetlichnyy}},\ }\href {https://arxiv.org/abs/2610.18031} {\bibinfo {title}
  {Optimal lower bound on the sample complexity of coherent classical shadows
  for mixed states}} (\bibinfo {year} {2026}),\ \Eprint
  {https://arxiv.org/abs/2610.18031} {arXiv:2610.18031 [quant-ph]} \BibitemShut
  {NoStop}%
\bibitem [{\citenamefont {Arunachalam}\ \emph {et~al.}(2023)\citenamefont
  {Arunachalam}, \citenamefont {Bravyi}, \citenamefont {Dutt},\ and\
  \citenamefont {Yoder}}]{arunachalam2023phase}%
  \BibitemOpen
  \bibfield  {author} {\bibinfo {author} {\bibfnamefont {S.}~\bibnamefont
  {Arunachalam}}, \bibinfo {author} {\bibfnamefont {S.}~\bibnamefont {Bravyi}},
  \bibinfo {author} {\bibfnamefont {A.}~\bibnamefont {Dutt}},\ and\ \bibinfo
  {author} {\bibfnamefont {T.~J.}\ \bibnamefont {Yoder}},\ }\bibfield  {title}
  {\bibinfo {title} {Optimal algorithms for learning quantum phase states},\
  }in\ \href {https://doi.org/10.4230/LIPIcs.TQC.2023.3} {\emph {\bibinfo
  {booktitle} {18th Conference on the Theory of Quantum Computation,
  Communication and Cryptography (TQC 2023)}}},\ \bibinfo {series} {LIPIcs},
  Vol.\ \bibinfo {volume} {266}\ (\bibinfo  {publisher} {Schloss Dagstuhl --
  Leibniz-Zentrum f{\"u}r Informatik},\ \bibinfo {year} {2023})\ pp.\ \bibinfo
  {pages} {3:1--3:24}\BibitemShut {NoStop}%
\end{thebibliography}%
